\pdfoutput=1
\documentclass[11pt,a4paper]{article}
\usepackage[utf8]{inputenc}
\usepackage[T1]{fontenc}
\usepackage[american]{babel}
\usepackage{lmodern}
\usepackage{microtype}
\usepackage{amsmath,amssymb,amsthm,mathtools}
\usepackage[margin=2.5cm]{geometry}
\usepackage{booktabs,enumitem,array,tabularx,multirow}
\usepackage[section]{placeins}
\usepackage{xcolor}
\usepackage{graphicx}
\usepackage{tikz}
\usetikzlibrary{arrows.meta,patterns,positioning,decorations.pathreplacing}
\usepackage[round,authoryear]{natbib}
\usepackage{setspace}
\usepackage[font=small,labelfont=bf]{caption}
\usepackage[colorlinks=true,linkcolor=blue!50!black,citecolor=blue!50!black,urlcolor=blue!50!black]{hyperref}
\usepackage{xurl}
\theoremstyle{plain}
\newtheorem{lemma}{Lemma}[section]
\newtheorem{corollary}[lemma]{Corollary}
\newtheorem*{iklres}{Result from IKL}
\newtheorem*{thmone}{Theorem 1$'$}
\newtheorem*{lemone}{Lemma 1$'$}
\newtheorem*{lemA0}{Lemma A0}
\newtheorem*{propA}{Proposition A}
\newtheorem*{lemP}{Lemma P}
\newtheorem*{thmB}{Theorem B}
\newtheorem*{propBp}{Proposition B$'$}
\newtheorem*{propBpp}{Proposition B$''$}
\newtheorem*{lemC1}{Lemma D1}
\newtheorem*{propC}{Proposition C}
\newtheorem*{propD}{Proposition D}
\newtheorem*{propR}{Proposition R}
\newtheorem*{propM}{Proposition M}
\newtheorem*{propK}{Proposition K}
\newtheorem*{lemCoord}{Coordination Benchmark Lemma}
\newtheorem*{lemR}{Lemma R}
\newtheorem*{corP}{Corollary (The Human Baseline Paradox)}
\theoremstyle{definition}
\newtheorem{definition}[lemma]{Definition}
\newtheorem{assumption}{Assumption}
\newtheorem{example}[lemma]{Example}
\theoremstyle{remark}
\newtheorem{remark}[lemma]{Remark}

\newcommand{\R}{\mathbb{R}}
\newcommand{\cF}{\mathcal{F}}
\newcommand{\cY}{\mathcal{Y}}
\newcommand{\wb}{\underline{w}}

\newcommand{\Lb}{\bar{L}_H}
\newcommand{\Zb}{\bar{Z}_H}
\newcommand{\cmin}{c_{\min}}
\newcommand{\eps}{\varepsilon}
\newcommand{\ind}{\mathbf{1}}
\DeclareMathOperator*{\argmax}{arg\,max}

\DeclareMathOperator{\supp}{supp}

\title{Measuring Intelligence in Markets: The Human Baseline Paradox}
\author{Juan Aparicio$^{1,2,*}$ \quad José L. Zofío$^{3,4}$\\[4pt]
\small $^1$Research Institute for Mathematics, Data Science and Artificial Intelligence (i-MInD)\\
\small Miguel Hernández University of Elche, Avda.\ de la Universidad s/n, 03202 Elche (Alicante), Spain\\[2pt]
\small $^2$Joint Research Unit, Valencian Graduate School and Research Network\\ \small of Artificial Intelligence (ValgrAI), Camino de Vera s/n, 46022 Valencia, Spain\\[2pt]
\small $^3$Department of Economics, Universidad Autónoma de Madrid, Madrid, Spain\\[2pt]
\small $^4$Rotterdam School of Management, Erasmus University, Rotterdam, The Netherlands}

\date{December 2026}

\begin{document}
\maketitle
\thispagestyle{empty}

\begin{abstract}
How will we know when artificial general intelligence (AGI) has arrived? If artificial intelligence (AI) reaches human capabilities, its effects should be visible in firm organization, employment, and wages. In \emph{Organizing Intelligence}, Imas, Koh, and Legg (2026) formalize this idea: humans and replicable AI agents differ in task competence and coordination and organize endogenously into firms. Comparison with human capabilities defines four regimes: minimal AGI, supercompetent AI, supercooperative AI, and artificial superintelligence (ASI). Transitions between regimes can transform firms abruptly. We study which observable indicators identify each regime. Our main result, the \emph{human baseline paradox}, is that identification hinges on measuring human capabilities. Existing benchmarks assess AI performance, and official statistics track adoption, but neither establishes how deployed AI compares with the average person in a country. Market data can reveal AI capabilities while leaving the human baseline unidentified, so economies in different regimes can generate identical equilibria. In more than 60,000 simulated equilibria, three benchmarks suffice to identify the regime at 2\% measurement error: AI performance relative to the best and average humans, and AI-team coordination relative to human teams. At 5\% error, this set no longer identifies the supercooperative or ASI regimes. Market signals can replace some of these measurements, but human capabilities still have to be measured directly. We apply the framework to U.S. markets and other settings to assess what can be inferred about their current regimes.
\end{abstract}



\noindent\rule{\linewidth}{0.4pt}

{\fontsize{10}{12}\selectfont

\noindent *Corresponding author: Juan Aparicio: \href{mailto:j.aparicio@umh.es}{j.aparicio@umh.es}; José L. Zofío: jose.zofio@uam.es, jzofio@rsm.nl.

\noindent Note: Various AI systems were used for assisting with mathematical arguments as well as proofreading for consistency and clarity.
}
\bigskip

%======================================================================
\newpage

\begin{flushright}
\textit{“Man is the measure of all things.”}\\
--- Protagoras of Abdera (Greek philosopher, c. 490--c. 420 BC)
\end{flushright}

\section{Introduction}\label{sec:intro}
%======================================================================

How will we know when artificial general intelligence (AGI) has arrived? Will the first evidence appear in unemployment, firm productivity, or a record benchmark score? Statistical agencies already track artificial intelligence (AI). Eurostat estimates that 20\% of European Union (EU) firms with at least 10 employees used AI in 2025 \citep{Eurostat2025ai}, and the U.S. Census Bureau asks firms about AI use every two weeks \citep{Census2026btos}. These statistics track adoption. Assessing capability requires knowing whether AI performs tasks better than people do. That comparison matters for employment, wages, and firm organization, and for the institutions that monitor these outcomes at both the microeconomic and aggregate levels.

The question is difficult in part because we are observing the transition as it unfolds. Had we seen, a decade ago, what today's generative AI systems can do---hold conversations on almost any topic, write and debug software, or assist a mathematician working toward a proof of the Riemann hypothesis \citep{TechCrunch2026riemann}---many of us might already have called it AGI. As successive advances arrive at an accelerating pace, even a consequential threshold crossing can look like another incremental improvement. A benchmark score establishes what a model can do on a given test. To establish whether AI has transformed the economy, we need evidence on how firms organize production, how large they become, and whom they employ. Extensive  theoretical research has examined AI-driven task reallocation and growth, capability accumulation, possible transition paths toward AGI, and the organization of production and firms \citep{Chen2023capability,Acemoglu2024simple,KorinekSuh2024,IdeTalamas2025,IKL}. Yet empirical assessment of these theoretical possibilities has lagged behind because existing statistics do not identify the regime generating the observed data: adoption, employment, wages, output, and concentration may be consistent with distinct configurations of AI competence, coordination, and costs. We ask which market indicators and benchmarks can locate an economy objectively along this transition. Market outcomes reveal much about deployed AI, but they leave open where human capabilities lie. That comparison is essential to determining whether an economy has reached AGI.

Our starting point is \emph{Organizing Intelligence} \citep{IKL}, by researchers at Google DeepMind, henceforth IKL. We extend their framework to study measurement. A relevant feature of the model proposed by these authors is that it generalizes prior  proposals such as \cite{AcemogluRestrepo2018}. In IKL's model, human and AI agents have multidimensional capabilities: competence at each task and an ability to coordinate with other agents. They sort endogenously into competing firms. Task competence determines the level of firm productivity, while coordination determines how productivity varies with firm size. AI differs from human labor in two respects. Its expertise can be replicated by copying it, whereas human expertise is scarce. AI teams may also escape the coordination constraints that human teams face. These distinctions generate several results. Even when AI outperforms the average human, human teams can outperform it through what IKL call mosaic intelligence. By combining workers with complementary skill profiles within a firm, a team achieves greater competence than any of its members individually. A programmer and a writer, each proficient only in their own task, form a team that is nearly three times as competent as either working alone. More competent AI changes workforce composition and can reduce firm size. Better coordination can break what IKL call the Coasean ceiling, the limit internal organization costs impose on firm size \citep{Coase1937}, and give rise to large, concentrated, AI-intensive firms. Human displacement is gradual within mixed firms and abrupt when AI firms displace human firms. The wage effect decomposes into a technology effect and a reorganization effect, with the latter potentially reversing the former. IKL distinguish four regimes according to how AI compares with the human population: minimal AGI, when AI matches the average human; supercompetent AI, when AI surpasses the best human at every task; supercooperative AI, when AI coordination sustains increasing returns at any scale; and artificial superintelligence (ASI), when both of the latter conditions hold. We treat pre-AGI as a fifth regime, covering the earlier stage in which AI has yet to match the average human in competence or coordination. IKL's weak AI, which falls below the least capable person at every task and in coordination, covers only the initial part of pre-AGI. Each regime has distinct implications for firm size, concentration, wages, and human employment. A transition can be abrupt, producing a phase transition toward large, concentrated AI firms or a sudden loss of human jobs. A one-year publication lag can place detection well after the transition.

Classifying an economy requires answering two questions. First, how does AI compare with humans? Matching the average human in task competence and coordination marks the transition from pre-AGI to minimal AGI. Surpassing the best human at every task establishes supercompetence. Second, does output per copy rise as an AI team grows, with no upper bound on team size? No human organization achieves this. If AI does, it is supercooperative. If it is also supercompetent, the economy is in the ASI regime. The model therefore has two kinds of regime boundaries. The \emph{competence frontiers} depend on the human population and require comparisons between AI and people. The \emph{coordination frontier} depends on AI alone and can be assessed by observing how per-copy productivity changes as copies are added. This distinction determines what must be measured and gives rise to our main result.

 We ask whether a government, central bank, or statistical office such as the E.U. Eurostat or the U.S. Census Bureau can determine its economy's AI regime from the data it currently collects, and which additional measurements would make that possible. This is an identification problem in the classical sense \citep{KoopmansReiersol1950,Rothenberg1971,Lewbel2019}: do the observables determine the regime uniquely, or can economies in distinct regimes generate identical data? This is, in our view, the most pressing empirical question raised by the transition to AGI.

We call the answer the \emph{human baseline paradox}. AI capability is extensively benchmarked, yet the underlying human reference point needed to interpret those benchmarks is rarely measured. The term \emph{human baseline} comes from AI evaluation. In IKL, the human population defines the regimes, with these authors proposing to define levels of AGI relative to percentiles of skilled adults \citep{Morris2024}. Yet once AI is adopted, market data can reveal its capabilities, including its coordination, while failing to reveal the human baseline that fixes the competence frontiers. Representative samples of the human population rarely supply that baseline. Before adoption, AI itself is invisible in market outcomes. Even after AI displaces human workers, displacement does not establish that it performs better, since substitution depends on relative costs. The title reflects the distinction between IKL's question of how firms organize intelligence and our question of how official statistics can measure it in markets.

Our first contribution, \textit{metrics}, is to determine what must be measured to identify each regime, and with what precision in the presence of measurement error. This contribution connects human-referenced approaches to AI evaluation with the econometric question of which observations are necessary and sufficient for regime classification \citep{HernandezOrallo2017,Morris2024,OECD2025ai}. We extensively simulate the economy's equilibrium and use gradient boosted trees \citep{Friedman2001} to analyze 15 families of market indicators and AI and human benchmarks (KPIs) necessary to replicate the theoretical model. We search for the smallest set capable of identifying a regime as reliably as the complete set. Following the coverage-based logic of conformal prediction \citep{Vovk2005,Romano2020,AngelopoulosBates2023}, we declare a regime only above a threshold calibrated so that at least 95\% of declarations are correct. Realized reliability outside the calibration sample ranges from 94\% to 97\%. Three benchmark indicators suffice across the five regimes when measurement error is at most 2\%: AI relative to the best human, AI relative to the average human, and a scaling experiment that measures AI coordination in the form of scale economies. At that precision, they identify the regime in nearly every economy located more than 1\% from its frontiers. At 5\% error, the three benchmarks match the full set only for the supercompetent regime and do not identify the supercooperative or ASI regimes. At that error level, precision rather than the number of indicators is the binding constraint, so both the choice of indicators and their precision matter. A direct head-to-head comparison is unnecessary if AI and humans can be evaluated separately on the same tasks. The number of AI agents per firm, the scale elasticity, and the price of AI can partly substitute for the scaling experiment, except in the ASI regime. A human-side measure appears in every minimum set found by the search, regardless of regime, error level, or availability of the scaling experiment.

Our second contribution is a \textit{theory of identification} that explains this asymmetry. We use identification in its classical sense: whether the observables uniquely determine the underlying economic structure or whether distinct structures can generate identical observations \citep{KoopmansReiersol1950,Rothenberg1971,Lewbel2019}. When AI coordination yields increasing returns, the price of AI and concentration among AI firms reveal it, except within an ambiguity band that narrows as the market grows. This ambiguity band constitutes a partial-identification result around the coordination frontier \citep{Manski2003,Tamer2010}. The competence frontiers, by contrast, remain unidentified from market data. To prove this result, we construct economies in different regimes with identical equilibria. The result persists when humans have been displaced, when AI has yet to be adopted, when AI agents are counted firm by firm, and when the economies are not exactly symmetric. Market outcomes reveal average skills within groups of interchangeable workers but not how skills are distributed across individuals. The latter determines both the average-human and the best-human baseline. Measuring humans restores identification, and an explicit bound links measurement error in the human baseline to classification error. A scaling experiment identifies coordination without the ambiguity band. We extend the analysis to economies with market-specific tasks, where markets can cross frontiers at different times, and to trajectories with absorbing thresholds, meaning that once a regime-defining threshold is crossed, the crossing is irreversible.

Our third contribution is to quantify the \textit{human baseline paradox}. The paradox concerns the gap between extensive AI benchmarking and the human-referenced measurements needed to interpret capability thresholds, a central issue in proposals to evaluate humans and machines on common scales and to define AGI relative to human performance \citep{HernandezOrallo2017,Morris2024,OECD2025ai}. Starting with market data alone, we add: a) human measurement, b) an AI benchmark using the tasks administered to humans, and c) the remaining benchmarks, in that order. We vary measurement error separately by source. With all market indicators, including AI-agent counts, AI prices, and scale elasticity, only pre-AGI can be declared. Reducing the measurement error of market data from 5\% to 1\% does not change this result. Human measurement is necessary, and the comparison also requires locating AI on the same scale. If the same task battery is administered separately to AI as an absolute benchmark and to a representative adult sample as a skills assessment---an approach closely related to the OECD's work on adult skills and AI performance \citep{OECD2023race,OECD2024piaac}---market data with 1\% error identify all five regimes without a coordination benchmark or a head-to-head AI--human experiment. Comparability comes from the two independent assessments on common tasks, consistently with the logic of test linking and equating \citep{KolenBrennan2014}, while coordination comes from the market. The resulting gray zones nevertheless widen to as much as 9\%. Thus, sufficiently precise market statistics can substitute for a coordination benchmark, and separate assessments on common tasks can substitute for a joint experiment. The human assessment remains indispensable. Neither the use of common tasks nor market measurement at 1\% error is standard practice today.

Our fourth contribution is the \textit{numerical evidence}. Building directly on IKL's framework \citep{IKL}, we implement a solver for the model with arbitrary numbers of tasks, human types, and markets. It reproduces the numerical example in IKL exactly and generates 67,286 equilibria across 11 scenarios. The scenarios relax the simplifications of that example by allowing for asymmetric populations, uneven AI competence across tasks, four human types, a large but finite market, alternative functional forms, and market-specific tasks. The simulation checks that the theory applies beyond stylized cases. Economies constructed to have identical equilibria in different regimes are also observationally equivalent numerically. In 43\% of simulated economies, no human remains employed, so full displacement is quantitatively important in the design and connects the numerical exercise to task-based models of human--machine substitution \citep{AcemogluRestrepo2018}. We then evaluate gradient-boosted classifiers out of sample using noisy indicators \citep{Friedman2001} and estimate how far an economy must lie from a frontier for its regime to be declared. With market-specific tasks, 16\% of simulated economies have markets in different regimes.

Our fifth contribution is to show that regime transitions have an \textit{arrow of time}: under the absorbing-threshold assumption, crossing a threshold is irreversible. Each step up (leaving pre-AGI, AI surpassing the best human at every task, or AI attaining supercoordination) is permanent: the economy can advance to a higher regime, possibly skipping intermediate ones, but cannot return to an earlier regime or switch directly between supercompetence and supercooperation. The economic intuition is an asymmetry in how capabilities accumulate and diffuse. AI expertise can be replicated and deployed rapidly, whereas human skills adjust more slowly; once AI crosses a human-referenced competence frontier \citep{Morris2024,OECD2025ai}, capability- and cost-based substitution can durably displace human labor, although workers may remain in niche activities where they retain a comparative advantage or complement AI \citep{AcemogluRestrepo2018,IKL}. Because identification carries forward, later measurement can focus on thresholds not yet crossed, and timely statistics are valuable: policy may delay a crossing but cannot reverse it once it has occurred.

Finally, we apply the framework to available data for Spain, the United States, Finland, and the Organisation for Economic Co-operation and Development (OECD). Current official data do not identify a national regime, even in the United States, where firms are surveyed about AI every two weeks. The missing ingredient is the human baseline. Proxies yield conditional bounds. The U.S. economy is neither supercompetent nor in the ASI regime because AI falls well short of the best human at physical tasks. A national pre-AGI classification and the absence of supercompetent, supercooperative, or ASI markets are consistent with the proxies under assumptions about the weight of tasks at which AI is weak and about AI coordination. In markets intensive in cognitive tasks, the evidence leaves pre-AGI and minimal AGI unresolved. The deciding measurements concern long-horizon and judgment-intensive tasks and AI coordination relative to human teams. Even when AI is globally available, the regime is national because the reference population is country-specific. With the same AI, Spain crosses the average-human frontier before Finland because average measured skills are lower in Spain. The OECD could provide a common comparison by administering to AI the same tasks it already uses to assess adults. We use these findings to propose a measurement protocol for statistical offices, including benchmarks produced within the official statistical system and quarterly preliminary regime releases. A publication lag of one or two years could place the official classification after the transition it was meant to anticipate.

The paper relates to three strands of research. The first is the economics of organization and automation. Since \citet{Coase1937}, theories of firm size have emphasized the costs of coordinating production internally. Models of knowledge hierarchies \citep{Garicano2000,GaricanoRossiHansberg2006} and span of control \citep{Lucas1978} connect firm size and wages to the combination of capabilities. Task-based models explain displacement in terms of relative costs \citep{AcemogluRestrepo2018}. IKL extend this logic to firms that combine humans and AI. Empirical studies have measured occupational exposure \citep{Felten2021,Eloundou2024}, examined productivity effects \citep{Brynjolfsson2025}, and documented the difficulty of measuring intangible investment \citep{Brynjolfsson2021}. Official surveys track adoption \citep{Eurostat2025ai,Census2026btos}. The distance to the human baseline remains unmeasured across these approaches.

The second strand evaluates AI capability. \citet{LeggHutter2007} define intelligence as the ability to achieve goals across environments, and \citet{HernandezOrallo2017} argues for common scales for evaluating humans and machines. \citet{Morris2024} define levels of AGI in relation to percentiles of skilled adults. The OECD's AI capability indicators use five-level scales grounded in human abilities \citep{OECD2025ai}. The OECD has also asked experts which items from its adult skills assessment AI could solve \citep{OECD2023race}, and \citet{GDPval2025} compare models with professionals on tasks from 44 occupations. Other work studies benchmark saturation \citep{Ott2022}, construct validity \citep{Raji2021}, and the case for publishing item-level outcomes \citep{Burnell2023}, and applies item response theory to AI systems \citep{MartinezPlumed2019}. We provide a formal rationale for measuring human and AI capabilities together by establishing which measurements are required on each side and which can be recovered from market data.

The third strand concerns identification and official measurement. In addition to point identification, we use partial identification \citep{Manski2003,Tamer2010} to characterize the ambiguity band around the coordination frontier. We use conformal prediction \citep{Vovk2005,Romano2020,AngelopoulosBates2023} to construct regime sets with coverage guarantees. The measurement protocol draws on the principles of European official statistics \citep{CodePractice2017}.

Section~\ref{sec:marco} introduces the IKL model and defines regimes, frontiers, observables, and market-specific regimes. Section~\ref{sec:teoria} presents the identification results and their implications for measurement. Section~\ref{sec:sim} determines what to measure for each regime and at what precision. Section~\ref{sec:paradoja} explains and quantifies the human baseline paradox, and Section~\ref{sec:benchmarks} reviews current benchmarks for AI, humans, coordination, and mixed teams, as well as IKL's discussion of benchmarking. Section~\ref{sec:espana} applies the framework to Spain, the United States, Finland, and the OECD and uses proxies to derive a provisional classification for the United States. Section~\ref{sec:protocolo} proposes a measurement protocol and an official regime release. Section~\ref{sec:concl} concludes. Appendices~\ref{ap:dem}, \ref{ap:sim}, and~\ref{ap:tablas} provide the proofs, simulation design, and complete tables, respectively.

%======================================================================
\section{Background: The \emph{Organizing Intelligence} Model}\label{sec:marco}
%======================================================================

This section reviews IKL's technology, equilibrium, regime definitions, and observables. We extend the framework by defining market-specific regimes in Section~\ref{sec:mercados}. Appendix~\ref{ap:dem} provides proofs of the IKL results used below.

\subsection{Agents, Technology, and Equilibrium}\label{sec:modelo}

A capability profile is a vector $y=(y_1,\dots,y_n,y_*)$ with $n$ task competencies and coordination $y_*$. There are $K$ human types. As in IKL, type $i$ has population mass $\mu_i$, profile $y^i$, and reservation wage $\wb$, common across types. AI has a single profile $y^M=(\theta_1,\dots,\theta_n,z_M)$ and can be rented at cost $r$ per copy, with no limit on the number of copies. A firm combines $n_i$ humans of each type with $a$ AI copies. Its size is $m=\sum_in_i+a$, and its cost is $\wb\sum_in_i+ra$. We distinguish AI-only, human-only, and mixed firms according to their input composition.

Output depends on the firm's mean task competencies $\bar y_{1:n}$ and mean coordination $\bar y_*$ through $F=L(\bar y_{1:n})\,S(m,\bar y_*)$ (IKL, Assumption~2). In the constant-elasticity-of-substitution (CES) setting used by IKL, $L$ is a power mean of order $\rho<1$, and
\begin{equation}\label{eq:S}
S(m,z)=m\,(1+m)^{z-1}e^{\phi m/(1+m)},\qquad \phi >0.
\end{equation}
Parameter $\phi >0$ measures gains from the division of labor. The factor $e^{\phi m/(1+m)}$ rises rapidly in small firms and approaches $e^{\phi }$ in large firms. The remaining term in $S$ captures coordination: workers benefit from their colleagues' contributions, but attention is spread across more people. When $z<1$, gains from specialization dominate at small scales and coordination costs dominate at large scales, yielding the preferred size $m^*$. Average product is $F/m=L\cdot a(m,z)$, where $a(m,z)=(1+m)^{z-1}e^{\phi m/(1+m)}$. If $z<1$ and $z>1-\phi $, average product is maximized at the finite size $m^*(z)=\phi /(1-z)-1$. For $z\ge1$, it increases with scale: without bound for $z>1$, and toward the finite limit $L\,e^{\phi }$ for $z=1$. An organization with $z>1$ has rising output per agent at any size. For large firms, $S(m,z)\approx e^{\phi }m^{z}$, so $z$ is the asymptotic elasticity of output with respect to firm size. At that scale, doubling team size doubles output if $z=1$, more than doubles it if $z>1$, and less than doubles it if $z<1$.

IKL call the finite preferred size $m^*(z)$ the Coasean ceiling, a limit attributed since \citet{Coase1937} to the costs of organizing production within a firm. IKL attribute the ceiling in human organizations to three frictions: finite attention and memory, tacit knowledge that is lost when summarized for others, and individual incentives that become misaligned as organizations grow. Copies of the same AI model may avoid these frictions: they share weights, can pass their full working state without translation, and pursue a common objective. If $z_M>1$, AI can therefore break the ceiling within the firm.

We take a cautious view of this possibility. A copy may transmit its full state while the recipient can use only part of it. The recipient's context window limits how much it can receive, and attention over very long contexts degrades when the relevant information lies in the middle \citep{Liu2024lost}. IKL also cite evidence that current multi-agent systems often fail because context is lost when information passes between agents. Frictionless coordination among copies would require improvements in how agents receive and attend to information as well as how they transmit it. We therefore treat $z_M>1$ as an empirical condition. The Coordination Benchmark Lemma (Section~\ref{sec:restaura}) shows how a scaling experiment can estimate it. IKL likewise treat the timing of any crossing of $z=1$ as an empirical question.

Firms sell in $M$ product markets with demand curves $P_k$. IKL's example consists of a deep, large-scale market and a niche market. An equilibrium pairs an efficient, surplus-maximizing industry with supporting prices $(p,w)$. At those prices, no recipe makes a positive profit, active recipes incur no losses, and only scarce human types earn strictly more than $\wb$ (IKL, Theorem~1, extended to $M$ markets by Theorem~1$'$ in Appendix~\ref{ap:dem}). The price $p_k$ is the internal price of output in market $k$ and need not equal the price on the demand curve.

\subsection{Three Conditions Define the Regimes}\label{sec:regimenes}

Following IKL, let $\Lb=\sum_i\mu_iL(y^i)/\sum_i\mu_i$ denote mean individual competence in the human population. Competencies are first aggregated across tasks for each individual and then averaged across people. Because $L$ is nonlinear, the result differs from the competence of the mean profile. Estimating it requires each individual's full task profile rather than separate means by task. Let $\Zb$ denote mean population coordination, $b_d=\max_iy^i_d$ the \textit{b}est-human competence on task $d$, and $L_M=L(\theta)$ aggregate AI competence.

\begin{definition}[Regimes. Based on IKL, Section~2.3.]\label{def:reg}
Let $J_C:=\ind\{\theta_d>b_d\ \forall d\}$ indicate that AI outperforms the best human in competence (\textit{C}) at every task, let $J_S:=\ind\{z_M>1\}$ indicate supercoordination (\textit{S}), and define $A:=\ind\{L_M\ge\Lb,\ \Zb\le z_M\}$. The economy is in ASI if $J_C=J_S=1$, in the supercooperative regime if $J_S=1$ and $J_C=0$, in the supercompetent regime if $J_C=1$ and $J_S=0$, and in minimal AGI if $A=1$, $J_C=J_S=0$, and $z_M<1$. It is in pre-AGI otherwise.
\end{definition}

The first four regimes follow IKL (Sec.~2.3). We call the remaining case pre-AGI. In that regime, AI falls short of the average human in competence or coordination, fails to surpass the best human at every task, and does not supercoordinate. The boundary case $z_M=1$ is also assigned to pre-AGI when neither dominance condition holds. In their general formulation (Sec.~4.3), IKL use the convex hull of human capabilities and call AI weak when it is dominated by the hull, in the sense specified there as falling below the human minimum on every task and in coordination. Weak AI is a subset of pre-AGI because $L$ is increasing and human coordination is below one. The interval between that minimum and the average human also falls in pre-AGI under our definition, although it can be minimal AGI under the general formulation. We follow Section~2.3 of IKL, which governs their example, Figure~3, and calculations. The Section~4.3 formulation leaves some AI profiles unclassified and permits categories to overlap. For instance, AI with coordination below one that exceeds the best human on one task and falls below the least capable human on another is outside the hull, neither dominates nor is dominated by it, and is neither supercompetent nor supercooperative. The superintelligent and supercompetent categories can also overlap. Identification requires a unique classification for every economy, which Definition~\ref{def:reg} provides by making pre-AGI the residual category. The definition also has a measurement advantage: a representative sample can estimate average-human competence precisely, whereas the hull depends on extremes of the human distribution that a sample estimates imprecisely.

Three frontiers delimit the five regimes. The average-human frontier is crossed when AI matches the average human in both competence and coordination. The best-human frontier is crossed when AI outperforms the best human at every task. The coordination frontier is crossed when AI coordination, the output elasticity for large teams, exceeds one, so that doubling a large team of copies more than doubles output. Pre-AGI is the initial state, before any of these frontiers has been crossed. For economic policy, the relevant question is when each crossing occurs. If AI capabilities only improve, some crossings have a fixed order. Outperforming the best human at every task implies outperforming the average human in competence, and because mean human coordination is below one, AI reaches it before crossing the coordination frontier. Minimal AGI requires meeting both average-human conditions simultaneously. The economy can therefore move directly from pre-AGI to the supercompetent regime if coordination lags behind competence, or to the supercooperative regime if AI coordinates without limit before matching average-human competence. From minimal AGI, the route to ASI can pass through either regime or cross both frontiers at once.

The two competence thresholds refer to the entire working-age population, aged 16 to 65, which is the population covered by adult skills assessments, and not to those who work in a given market or occupation, nor to the labor force, whose composition also changes with AI. The average human is the population mean, and the best human is its maximum on each task. When defining the regime of each market as it is done below, both are calculated on the tasks of that market, but always over the same population. In a programming market, therefore, minimal AGI compares AI with the average adult in the population, whether or not that adult works in programming, and not with the average programmer; the best human, by contrast, is in practice the best programmer. This benchmarking scheme considered by IKL has a substantive reason. In the model nobody has a given occupation: each agent chooses where to work in equilibrium, so the average worker in a market is endogenous and depends on AI itself. If AI displaces the less competent programmers, the average programmer improves, and a threshold defined over that programmer would move with the very thing it is meant to measure. The population threshold, by contrast, stays fixed and can be measured with a representative sample of adults, such as those used in adult skills assessments, without the need for a sample for each occupation. Other frameworks set the bar higher. The levels of AGI of \citet{Morris2024} are defined by percentiles of skilled adults on each task, and their ``competent'' level, the 50th percentile of skilled adults, is closer to the average professional than to the average adult. With such a threshold, the average-human frontier would move closer to the best-human frontier and would require defining who counts as skilled, but the argument of this study would not change: echoing the epigraph from Protagoras, the threshold would still be a human reference that the market does not reveal.

Taken task by task, this threshold is low for many cognitive tasks. In STEM jobs like writing code or solving mathematical exercises, AI now comfortably surpasses the average adult, and no new measurement is needed to know it.  But the average-human frontier is not crossed task by task. It compares AI's aggregate competence, $L_M$, with that of the average human, $\Lb$, over the set of tasks of the economy or the market, and the IKL aggregator---a power mean of order $\rho<1$, such as the harmonic mean in their example---penalizes dispersion across tasks: the aggregate lies below the simple average and approaches the weakest task as $\rho$ decreases, with the Leontief minimum as the limit when $\rho\to-\infty$. An AI that is far above the average adult on some tasks and clearly below on others can thus lie below the average adult in the aggregate. A programming market involves not only writing code but also understanding what a client is asking for, sustaining a project for weeks, or deciding with incomplete information, and it is on those tasks that the comparison with the population remains open and that the regime of the market is decided. Nor can the coordination condition be settled with individual tests: the condition $\Zb\le z_M$ compares AI with the mean coordination of the whole population, which can be observed only in teams formed by random draw from the same representative sample that yields the average human (Sections~\ref{sec:restaura} and~\ref{sec:experimento}). The task of the experiment need not belong to a specific occupation: a composite task within the reach of any adult of working age is enough, made up of tasks on which each participant has previously been measured. Because a team that combines different profiles is more competent than each of its members, each team's output is corrected for the competence of its members' mean profile, which is known from the individual measurement; what remains depends only on coordination, and because teams are random, its mean is the mean coordination of the population. The practical consequence is that the population need not be measured on every task, but only on those on which AI is close to the threshold. Where AI is far from it, above or below, any reasonable measurement places it on the correct side; near the threshold, measurement error decides whether the regime is identified (Section~\ref{sec:criterio}). A task battery can therefore concentrate the representative sample of adults on the tasks on which AI is weak. The tasks on which AI already comfortably surpasses the average adult are still needed, but for the comparison with the best human.

Formally, each condition defines a \emph{frontier} between regimes: the locus of AI profiles at which the condition switches from false to true and the regime changes. The \emph{coordination frontier} is $z_M=1$, where $J_S$ switches from 0 to 1. It separates the supercooperative and ASI regimes from the others. The \emph{best-human frontier} is where $J_C$ switches from 0 to 1, as AI overtakes the best human on the last task for which it has yet to do so. It separates the supercompetent and ASI regimes from the others. The \emph{average-human frontier} is where $A$ switches from 0 to 1. It separates pre-AGI from minimal AGI. We refer to the last two as \emph{competence frontiers}, or human thresholds, because both compare AI with the human population.

\begin{figure}[t]
\centering
\resizebox{.98\linewidth}{!}{%
\begin{tikzpicture}[x=1cm,y=1cm,font=\small]
  % regions
  \fill[blue!6] (0,0) rectangle (9.6,3.2);
  \fill[orange!12] (0,3.2) rectangle (6.4,5.2);
  \fill[orange!25] (6.4,3.2) rectangle (9.6,5.2);
  \fill[teal!14] (6.4,0) rectangle (9.6,3.2);
  \fill[blue!16] (3.2,1.6) rectangle (6.4,3.2);
  % axes
  \draw[-{Stealth[length=2.5mm]}] (0,0) -- (10.1,0);
  \node[anchor=north east] at (10.1,-0.45) {AI competence, $\theta$};
  \draw[-{Stealth[length=2.5mm]}] (0,0) -- (0,5.7) node[above, align=center]{AI\\coordination, $z_M$};
  % Dashed human thresholds
  \draw[thick, dashed, red!65!black] (3.2,1.6) -- (3.2,3.2);
  \draw[thick, dashed, red!65!black] (6.4,0) -- (6.4,5.2);
  \draw[thick, dashed, red!65!black] (3.2,1.6) -- (6.4,1.6);
  % Solid absolute threshold
  \draw[very thick, black] (0,3.2) -- (9.6,3.2);
  % Axis markers
  \node[below] at (3.2,0) {$\Lb$};
  \node[below] at (6.4,0) {$\max_d b_d$};
  \node[left] at (0,3.2) {$1$};
  \node[left] at (0,1.6) {$\Zb$};
  \draw[dotted] (0,1.6) -- (3.2,1.6);
  \draw[dotted] (3.2,0) -- (3.2,1.6);
  % Regime labels
  \node at (1.6,0.8) {Pre-AGI};
  \node at (4.8,2.4) {Minimal AGI};
  \node at (8.0,1.6) {Supercompetent};
  \node at (3.2,4.2) {Supercooperative};
  \node at (8.0,4.2) {ASI};
  % Legend
  \draw[very thick] (10.4,4.6) -- (11.0,4.6) node[right, align=left, font=\footnotesize]{Absolute threshold:\\observable from markets};
  \draw[thick, dashed, red!65!black] (10.4,3.2) -- (11.0,3.2) node[right, align=left, font=\footnotesize, text=black]{Human thresholds:\\require human data};
\end{tikzpicture}%
}
\caption{The five regimes for AI with uniform task competence ($\theta_d=\theta$). The solid line is the sole absolute threshold, $z_M=1$. The dashed lines depend on the human population: average-human competence $\Lb$, average coordination $\Zb$, and best-human competence $b_d$. Section~\ref{sec:teoria} shows that market data reveal the vertical position, whereas determining the horizontal position relative to the human thresholds requires human data.}
\label{fig:regimenes}
\end{figure}
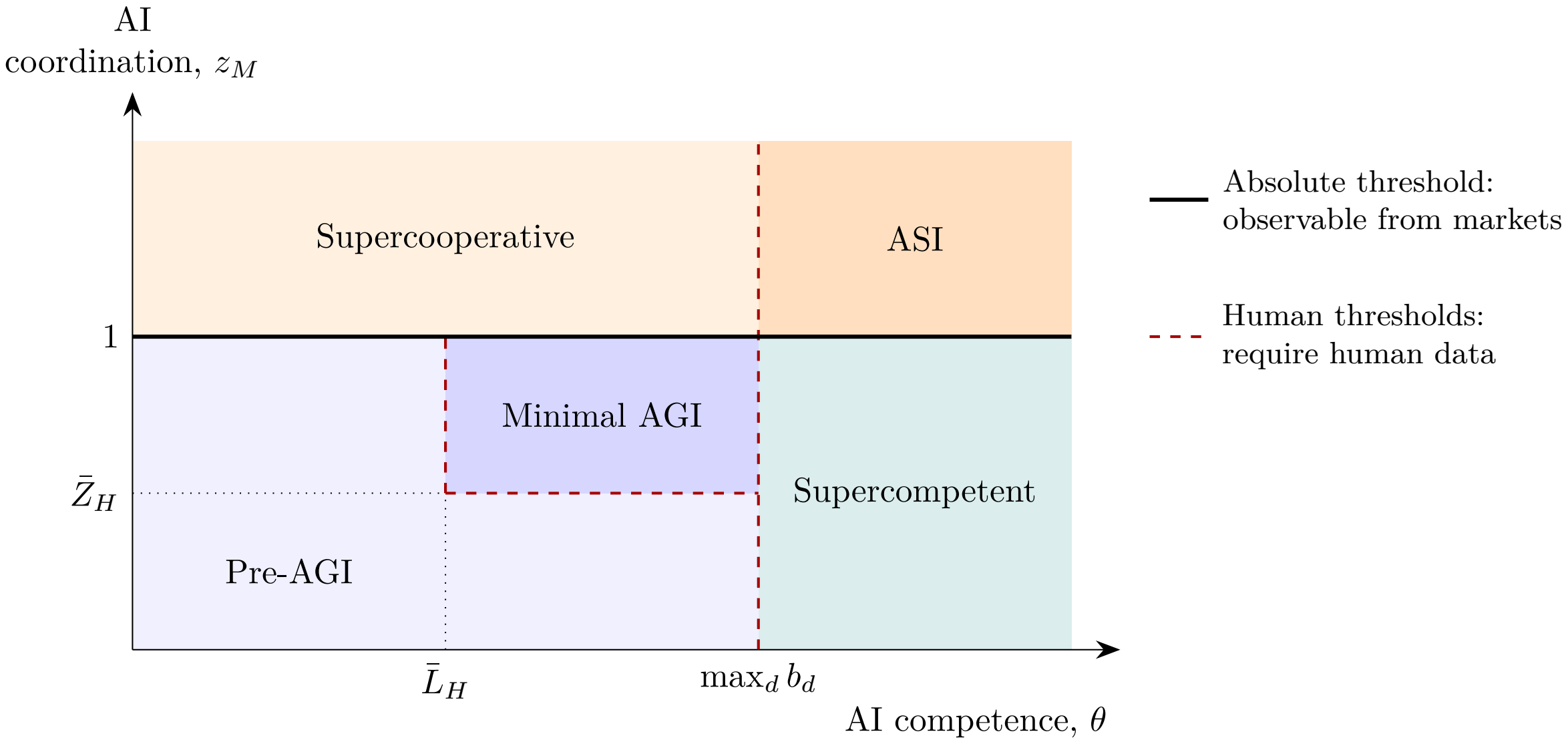

These conditions are asymmetric. Supercoordination has an absolute threshold, $z_M>1$. The supercompetence and minimal AGI conditions are defined relative to the human population, with task-specific comparisons to the best human and an aggregate comparison to the average human. Figure~\ref{fig:regimenes} illustrates the distinction for AI with uniform task competence.

\subsection{Observables and Indicators}\label{sec:datos}

\begin{definition}[Observables, indicators, and identification]\label{def:obs}
The \emph{observable outcome} of an equilibrium is the tuple containing the industry---the market, weight, human labor by occupation, AI copies, and output of each active recipe---together with internal prices $p$ and wages $w$. Occupation labels are observable, but occupation-specific skills $y^i$ are latent. A \emph{key performance indicator} (KPI) is any measurable function of this tuple. Two economies are \emph{observationally equivalent} if they share an equilibrium. A regime is \emph{identified} within a class of economies if any two observationally equivalent economies in that class belong to the same regime.
\end{definition}

The definition deliberately grants the statistician or researcher access to the entire industry, firm by firm, including prices and wages. This gives the non-identification results in Section~\ref{sec:teoria} their scope. If two economies in distinct regimes share an equilibrium, every indicator constructed from market data takes the same value, including the 36 indicators used in the simulation. Firm-level scale elasticity is instead a technological property. Measuring it requires observing the output response to changes in size.

A statistical office typically observes only part of the tuple. The simulation groups the indicators in two ways. The information sets in Table~\ref{tab:conjuntos} range from currently published statistics to purpose-built benchmarks and quantify how much each source identifies. To find a minimum set, we also group the same indicators into 15 families, ten from markets and five from benchmarks (Table~\ref{tab:familias}). Each family contains indicators that could be produced by a single statistical program. A set of families therefore gives a statistical office a list of programs to implement. Market families can draw on business surveys and registers, with new survey questions where needed. Benchmark families require new assessments. Two relative benchmarks compare AI and humans on a common task battery, using an expert subsample for the best human on each task and a representative sample of adults for the average human. An absolute benchmark assesses AI alone on that battery, as labs already do, and a separate human assessment measures the human side. Together they recover the comparison if the two assessments use the same scale. The coordination benchmark is the scaling experiment described in Sections~\ref{sec:restaura} and~\ref{sec:experimento}, using AI teams and human teams of at least three sizes.

\begin{table}[!htbp]
\centering
\caption{The 15 indicator families containing the required indicator. Abbreviations are as in Table~\ref{tab:central}. ``New assessment'' identifies a measure currently absent from official statistics. Sources are described generically because most countries have equivalent statistical programs.}
\label{tab:familias}
\footnotesize
\setlength{\tabcolsep}{3pt}
\begin{tabularx}{\linewidth}{@{}>{\raggedright\arraybackslash}p{4.5cm} >{\raggedright\arraybackslash}X >{\raggedright\arraybackslash}p{5.1cm}@{}}
\toprule
Family (abbreviation) & Indicators & Proposed measurement \\
\midrule
\multicolumn{3}{@{}l}{\emph{Market indicators}}\\
\hline
(M.1) AI agents (Agents) & Number and share of AI agents, by firm and by market & Business surveys on digital technology use \\
(M.2) AI price (Price) & Price per physical unit of AI service & Price index for a standardized unit of AI work \\
(M.3) Concentration (Conc.) & Herfindahl index of output & Business statistics or economic census microdata \\
(M.4) Scale elasticity (Elast.) & Firm-level scale elasticity & Linked firm panel measuring the output response to changes in agent counts \\
(M.5) Revenue per worker & Output divided by human headcount & Business statistics or economic censuses \\
(M.6) AI cost & AI share of total costs, by firm and market & Business technology-use survey with disaggregated expenditure, linked to business statistics \\
(M.7) Market structure & Output shares of AI-only, human-only, and mixed firms; share of firms using AI & Business technology-use survey linked to business statistics \\
(M.8) Workforce (Staff) & Human workers per firm & Business statistics or economic censuses \\
(M.9) Wages and employment & Employment rate, wage premia, and mean wage & Employment and earnings surveys or administrative records \\
(M.10) Coexistence & Observable terms of the coexistence identity in Proposition~C & Agents, wages, and sizes of AI-only and human-only firms in the same market \\
\addlinespace
\hline
\multicolumn{3}{@{}l}{\emph{Benchmarks}}\\
\hline
(B.1) AI vs.\ best human (Best) & $\min_d\log(\theta_d/b_d)$ & New assessment: common task battery for deployed AI and an expert subsample \\
(B.2) AI vs.\ average human (Avg.) & $\log(L_M/\Lb)$ & New assessment: same battery administered to a representative adult sample \\
(B.3) Coordination (Coord.) & $\log z_M$ and $\log(z_M/\Zb)$ & New assessment: scaling experiment with AI and human teams of at least three sizes \\
(B.4) Absolute AI benchmark (Abs.) & $\log\theta_d$, minimum and maximum & AI evaluation on the task battery, as already conducted by labs and public agencies \\
(B.5) Human measurement (Human) & $\log\Lb$, $\log b_d$ (minimum and maximum), and $\log\Zb$ & Adult skills assessment on the battery, supplemented by expert and human-team assessments \\
\bottomrule
\end{tabularx}
\end{table}

\begin{table}[!htbp]
\centering
\small
\caption{Information sets used in the simulation. Indicators are assumed to be measured with 5\% error (Appendix~\ref{ap:sim}).}
\label{tab:conjuntos}
\begin{tabularx}{\linewidth}{@{}l X@{}}
\toprule
Set & Content \\
\midrule
Official & AI share of costs, share of firms using AI, workforce per firm, labor cost relative to the reservation wage, and employment rate, aggregated by market as in official surveys of technology use in firms and structural business statistics \\
(i) Current market data & Computed from firm microdata: the above plus concentration, output shares of AI-only, human-only, and mixed firms, maximum and minimum wage premia, revenue per worker, and indicators of the absence of humans or of AI \\
(i) + elasticity & (i) plus the scale elasticity of firms \\
(ii) + count & (i) plus the number of AI agents: size in agents, AI share by headcount, and observable components of the coexistence identity (Proposition~C) \\
(iii) + price & (ii) plus the internal price per physical unit of service \\
Absolute benchmark & AI competencies by task: $\log\theta_d$ (minimum and maximum) \\
Human measurement & $\log\Lb$, $\log b_d$ (minimum and maximum), and $\log\Zb$ \\
Relative benchmark & $\min_d\log(\theta_d/b_d)$ and $\log(L_M/\Lb)$: AI relative to the best human and to the average human, with the same test \\
\bottomrule
\end{tabularx}
\end{table}

\subsection{Market-Specific Regimes}\label{sec:mercados}

Definition~\ref{def:reg} uses all tasks. In practice, each product market uses a subset of tasks, and AI can outperform the best human on every task in one market while falling short in another. Let $T_k$ be the task set of market $k$, whose technology depends only on competence on those tasks. Its regime $R_k$ follows Definition~\ref{def:reg} with thresholds computed over $T_k$: best-human competence on each task in $T_k$, and average-human and AI competence aggregated over $T_k$ (Appendix Definition~\ref{ap:def:regk}). The reference population remains the entire human population, irrespective of who works in market~$k$. Coordination is common across markets. IKL's regime applies to a market that uses all tasks. We call it the \emph{economy-wide regime}.

Let $H_k$ denote employment in market $k$, and let $H=\sum_kH_k$. We summarize the economy with two measures (Definition~\ref{ap:def:resumen}): the \emph{distribution of employment by regime}, $E(r)=H^{-1}\sum_kH_k\ind\{R_k=r\}$, and the \emph{competence indicator} $\Gamma=H^{-1}\sum_kH_kC^k$, where $C^k=1$ if AI outperforms the best human on every task in $T_k$. The latter measures the share of employment in transformed markets. The base-period fixed-weight counterpart, $\Gamma^L=\sum_k\omega_kC^k$, is a Laspeyres index. Proposition~M and Section~\ref{sec:sim_mercados} explain how the two versions differ.

%======================================================================
\section{Identification from Market Data}\label{sec:teoria}
%======================================================================

This section examines the three conditions of Definition~\ref{def:reg}. Each result is stated in abbreviated form, with a reference to the full statement in Appendix~\ref{ap:dem}, and is followed by an explanation of its mechanism, of what the simulation confirms, and of what it implies for measurement.

\subsection{Identification of the Coordination Frontier}\label{sec:coord}

\begin{propA}[Identification of Coordination. See Appendix~\ref{ap:sec:A} for the full statement]
In the CES setting, suppose $z_M>1-\phi$.
\begin{enumerate}[label=(A\arabic*)]
\item Suppose AI-only firms are viable in a market: their minimum cost per unit of output, $c_M$, is below willingness to pay for the first unit, $P_k(0)$. As the market grows without bound, the internal price converges to a positive value if $z_M\le1$ and to zero if $z_M>1$. Concentration converges to zero if $z_M<1$ and to one if $z_M>1$.
\item AI-only firms operate at the smaller of two sizes: their preferred size $m^*(z_M)$, which minimizes unit cost, and the size that exhausts the market, that is, at $\min\{m^*(z_M),m_{\mathrm{fit}}(Q)\}$. Market-capped firms, with scale elasticity above one, therefore already appear in a band $z_c(Q)<z_M<1$, whose width behaves like $\phi e^{\phi}L_M/Q$ as output $Q$ grows.
\item Observing the scale elasticity $e$ of an AI-only firm of size $m$ and knowing the parameter $\phi$ identifies $z_M=1+(1+m)\big[(e-1)/m-\phi/(1+m)^2\big]$.
\end{enumerate}
\end{propA}

Proposition~A says that coordination leaves traces in the market that can be read without measuring anyone. The intuition lies in the scale function. If AI coordination is below one, AI firms have a preferred size: beyond it, each additional copy adds less, just as a growing human team loses effectiveness. The market is then shared among many firms of that size, concentration tends to zero, and the price of output settles at the unit cost of a firm of preferred size. If coordination exceeds one, there is no preferred size: the larger the firm, the lower its unit cost, so a single AI firm tends to capture the whole market and the price falls toward zero as the market grows. Concentration and the price of AI output are therefore signals of the coordination frontier that market statistics can collect.

The signal has a false positive. In a small market, an AI firm can grow until it exhausts demand before reaching its preferred size, and it then looks like a firm with increasing returns without being one: this is the band $z_c(Q)<z_M<1$ in part~(A2). The band narrows as market output grows, and in the simulation its median width falls from 0.13 in the smallest markets to 0.001 in the largest (Table~\ref{tab:contrastes}). Within the band, concentration is not enough, and the scale elasticity of AI firms is needed, which, with $\phi$ known, yields $z_M$ directly by part~(A3), but which no statistic measures today. In one case it can be deduced from market data: if a single AI-only firm serves the market and demand is known, the elasticity is the ratio between the internal price and the demand price (Remark~\ref{ap:rem:price}). The coordination frontier is, in sum, the only one that the market can reveal on its own, and it does so better the larger the market.

\subsection{Non-identification of the Competence Frontiers}\label{sec:comp}

The central non-identification result of competence frontiers uses symmetries between tasks. The idea can be seen with two tasks, programming and editing. A coder with competencies $(9,1)$ and a writer with $(1,9)$ have the same profile with the tasks swapped. We call an \emph{orbit} the set of types obtained from one another by permuting tasks, and the \emph{orbit mean} the mean of their profiles, here $(5,5)$. In general, let $G$ be a group of permutations of tasks: the orbit of a type is the set of types obtained by applying the permutations in $G$ to it, and a population is $G$-symmetric if all the types in each orbit are present with the same coordination and the same mass.

\begin{thmB}[Non-identification of competence. See Appendix~\ref{ap:sec:B} for the full statement]
Consider two $G$-symmetric populations with the same orbits, masses, coordination parameters, and orbit means, but possibly different individual profiles. Both economies have the same AI, whose competencies are equal within each task orbit. The economies share a complete equilibrium---the same industry, prices, and wages---at which every KPI takes the same value.
\end{thmB}

\begin{corollary}[Two tasks]\label{cor:dos}
Suppose coders $(h,l)$ and writers $(l,h)$ have equal mass and coordination, coordinators have profile $(c,c)$, and AI satisfies $\theta_1=\theta_2$. Two populations with the same sum $h+l$ are observationally equivalent. In the CES setting, increasing specialization $h-l$ at a fixed sum weakly lowers average-human competence and weakly raises best-human competence, with no change in the market observables.
\end{corollary}

\begin{example}[Two tasks with IKL population]\label{ex:dos}
With $L$ the harmonic mean ($\rho=-1$) and population of the IKL example (Sec. 2.1 and its Table~1), six coders, six writers and two coordinators with skills $(1,1)$, each specialist is worth $1.8$ in the first economy, with $(9,1)$, and $3.2$ in the second economy, with $(8,2)$. The average human is thus $59/35\approx1.69$ versus $101/35\approx2.89$, and the best human, $9$ versus $8$. If the coordination of AI is between the average human and one and $59/35\le\theta<101/35$, the first economy is at minimal AGI and the second at pre-AGI; if $z_M\le1$ and $8<\theta\le9$, the second is supercompetent and the first is not. In both cases market data are identical.
\end{example}

Theorem~B is the central result of this study, and its mechanism is simple.  The market observes firms, not people, and a firm combines workers. When tasks are symmetric---the population has coders and writers with mirror-image skills, and AI is equally good at both tasks---efficient firms combine coders and writers in the same proportion, and what matters for their output is the team's mean competence on each task. That mean depends on the sum of the skills within each group of interchangeable tasks, not on how those skills are distributed across people.

Example~\ref{ex:dos} illustrates this with numbers. In one economy the specialists are extreme, with 9 in their own task and 1 in the other; in the other they are more balanced, with 8 and 2. The teams formed in each economy have the same mean competence, produce the same output, earn the same wages, and sell at the same price, so no market data distinguish the two economies. But the two populations are not in the same position relative to AI. With the harmonic mean used by IKL, an extreme specialist is worth little alone, because the weak task drags the aggregate down, so the average human is lower in the first economy (1.69 versus 2.89), while its best human is higher (9 versus 8). The same AI can thus be above the average human in the first economy and below it in the second, or above the best human in the second and below it in the first. Corollary~\ref{cor:dos} establishes this in general, and Corollary~\ref{ap:cor:B2} in the Appendix extends it to any number of tasks.

The lesson for measurement is direct: competence boundaries depend on how skills are distributed among people, and that distribution is known only by measuring people. The simulation confirms that the result is not an algebraic curiosity. Among 552 pairs of populations constructed this way and assigned to different regimes, prices and wages agree to the sixth decimal place in 542. The remaining differences are on the order of the optimization solver's numerical tolerance.

There are three other cases where competence is invisible.

\begin{propBp}[Displaced humans. See Appendix~\ref{ap:sec:Bp}.]
Consider two economies with the same AI and distinct human populations. If no efficient industry in either economy employs humans, their equilibrium sets coincide, wages equal the reservation wage, and prices are the same. Any human-relative frontier separating the economies remains unidentified. The result requires no symmetry.
\end{propBp}

Proposition~B$'$ separates two ideas that public debate tends to conflate: that AI displaces humans and that AI is better than them. In the model, a firm employs humans if they are cheaper per unit of output than AI copies, and that depends on the wage, the cost of renting AI, and coordination, not only on competence. A mediocre but very cheap, or very well coordinated, AI can drive humans more competent than itself out of the market. When displacement is complete, moreover, the market loses the information about humans: all active firms are AI firms, wages fall to the reservation wage, and two very different human populations, one with experts who outperform AI and one without them, leave exactly the same trace. Unlike Theorem~B, this result requires no symmetry.

This is common in the simulations: no human remains employed in 43\% of all economies, in 97\% of ASI economies, and in 70\% of those within 10\% of the best-human frontier, that is, those in which, on the task where AI is furthest from the best human, the gap between the two is less than 10\%, above or below. It occurs almost as often before crossing it as after: in 67\% of the economies that have not yet crossed it and in 72\% of those that have just crossed it. These are shares over the parameter space explored, not probabilities of what will happen, but they indicate that complete displacement is not exceptional but the norm near that frontier. Precisely near the frontier, where it matters most whether AI has already surpassed the best human, humans have left the firms, and market data contain nothing about them: there are no firms with humans and no wages above the reservation wage. No market indicator can then say whether AI outperforms them (Proposition~B$'$), and the comparison can only be made by measuring them directly, with tests outside the market.

\begin{propBpp}[AI prior to adoption. See Appendix~\ref{ap:sec:Bpp}]
If no efficient industry uses AI and the supporting prices in the economy without AI are unique, economies with distinct AI profiles share the equilibrium.
\end{propBpp}

Proposition~B$''$ is the mirror image of the previous one. If AI exists but no firm uses it, because renting it costs more than it contributes, the market contains no information about it: two economies with AI systems of very different capabilities, neither of them adopted, have the same equilibrium. This is the only situation in which an AI-only benchmark, without comparison with humans, is indispensable, because nothing in the data allows its level to be inferred. Once AI is adopted, output per copy, the price, and the size of the firms that use it reveal its aggregate productivity and, together with scale elasticity and $\phi$, its coordination; the stand-alone benchmark then ceases to add to what the market already provides, except for revealing AI's task-level profile. The situation is relevant in the early stages of diffusion, or in sectors where AI does not yet pay off, but in the simulation it is marginal: AI is not adopted in only 2.6\% of economies.

\begin{propR}[Robustness. See Appendix~\ref{ap:sec:R}]
Consider two economies away from all thresholds that share an equilibrium but belong to distinct regimes. Suppose a continuous KPI vector takes a unique value across equilibria in each economy. For any $\eps>0$, there are open neighborhoods of the two economies in which the regimes remain constant, asymmetric economies are present, and the KPI vectors differ by less than $\eps$. If the KPIs are observed with noise of density $g$, every classification rule has error probability at least $\min\{\pi,\pi'\}\big(1-\tau(\eps)\big)$, where $\pi$ and $\pi'$ are the prior probabilities of those neighborhoods and $\tau(\eps)\to0$ as $\eps\to0$.
\end{propR}

One might think that Theorem~B depends on an exact coincidence---perfectly symmetric populations, and AI exactly as good at interchangeable tasks---and that in a real economy, where nothing is exactly symmetric, the data would distinguish the regimes. Proposition~R rules this out. If two economies in different regimes share an equilibrium, the economies close to each of them, now without any symmetry, remain in the same regime as their neighbor and produce indicators almost equal to those of the other economy. With indicators measured with error, as they always are, that small difference is buried in noise, and no classification rule can push its error probability below a bound that depends on the weight of those economies. Non-identification thus ceases to be an isolated point and becomes a region of economies with positive probability. The simulation illustrates the result: when 250 equivalent pairs are perturbed in 13 directions, price and wage differences grow in proportion to the perturbation, the clouds of indicators in the two neighborhoods overlap, and nearest-neighbor classification assigns the wrong regime half the time.

\subsection{Physical Units and Relative Benchmarks}\label{sec:unidades}

Real data measure production in monetary units. That changes what can be identified.

\begin{propC}[Physical units. See Appendix~\ref{ap:sec:C}] \;\;\;\;\
\begin{enumerate}[label=(C\arabic*)] 
\item Scaling all human and AI competencies by $\lambda>0$ and rescaling demand accordingly leaves monetary observables, firm sizes, and the regime unchanged. Therefore, monetary data identify neither the level of AI competence nor the price of a physical unit of AI service. The regime depends only on coordination and ratios such as $L_M/\Lb$ and $\theta_d/b_d$.
\item When AI-only and human-only firms coexist in a market and AI agents are counted, the ratio of AI competence to the aggregate competence of the human-only firms' average profile follows from wages, firm sizes, and coordination:
\[
\frac{L_M}{L(\bar y_H)}=\frac{r}{\bar w_H}\cdot\frac{a(m_H,z_H)}{a(m_M,z_M)} .
\]
\item Once humans are displaced, these ratios remain unidentified even with AI-agent counts.
\end{enumerate}
\end{propC}

Proposition~C says what monetary data can and cannot reveal. A firm with revenue of 100 euros per worker could be selling 10 units at 10 euros each or 20 units at 5 euros, and monetary data do not distinguish the two cases. Therefore, if humans and AI were all twice as productive in physical units and each unit were sold at half the price, no data in euros would change: neither wages, nor spending, nor firm sizes. Monetary data cannot reveal how much AI produces in absolute terms, nor how much a physical unit of its service costs, such as a completed task. For the regimes this is not a problem, because none depends on the absolute level of AI, but on how productive AI is relative to humans: the ratio between its competence and that of the average or the best human, which does not change if all competencies are multiplied by the same factor.

That ratio can be recovered from the market in one case. When AI-only firms and human-only firms coexist in the same market and AI agents are counted, both kinds of firms sell at the same price, so their cost per unit of output must be the same. If an AI copy costs half as much as a worker and both kinds of firms remain active, the copy produces half as much as the worker, once the effect of each firm's size has been corrected; this is what the formula in part~(C2) states. Once humans have been displaced, there are no human firms left for comparison, even if agents are counted, and the only way to recover the ratio is to measure AI and humans with the same test. This is why the benchmark that matters is relative: a model's score says something about the regime only when compared with that of people on the same test. The simulation confirms the invariance: in 520 rescaled economies, the regime does not change in any of the 1,040 comparisons, and monetary indicators differ only by the numerical error of the optimization solver, with a median of one billionth.

\subsection{Human Measurement Restores Identification}\label{sec:restaura}

\begin{propD}[Measuring human capabilities. See Appendix~\ref{ap:sec:D}] \;\;\;\;\
\begin{enumerate}[label=(D\arabic*)] 
\item Suppose size, output per copy, and scale elasticity are observed for active AI-only firms. If $\phi$ is known and the human baseline $T=(\Lb,\Zb,b_1,\dots,b_n)$ is observed, the regime is identified when AI competence is uniform across tasks. With uneven AI competence, we must also know whether AI outperforms the best human at every task.
\item Without information on humans, no rule based on market data classifies all economies correctly.
\item Suppose the human thresholds are measured with errors $\eps_j$ that are independent of the distances $D_j$ to the thresholds, and the density of each $D_j$ is bounded by $\bar f_j$. The rule that substitutes the estimated thresholds for the true thresholds satisfies
\[
P(\text{regime misclassified})\le\min\Big\{1,\ \sum_j2\bar f_j\,E|\eps_j|\Big\}.
\]
\end{enumerate}
\end{propD}

Proposition~D is the counterpart of the negative results: what is missing to identify the regime is exactly the human baseline. If the human population is measured---the average human, mean coordination, and the best human on each task---and the market reveals the AI profile through its firms, the regime is identified. Without measuring humans, by contrast, part~(D2) shows that no rule based on market data classifies all economies correctly, however sophisticated it may be.

Part~(D3) turns the recommendation into an error budget. The probability of misclassifying the regime is bounded by the sum, over thresholds, of the mean error with which each threshold is measured multiplied by the density of economies near it. If a statistical office wants to be wrong in at most one in twenty releases, it can divide that tolerance among the thresholds and deduce how precisely it must measure humans for each of them, with more precision where more economies lie near the threshold. The bound is linear: halving the error of human measurement halves the classification error that can be guaranteed. Part~(D1) also requires knowing the scale elasticity of AI firms, which is hard to measure in practice; this is why the version applied is the relative benchmark, which compares AI directly with humans and avoids that step (Section~\ref{sec:precision}).

\begin{lemCoord}[Appendix Lemma~\ref{ap:lem:bcoord}]\label{lem:bcoord}
In the CES setting, a controlled, nonmarket experiment that measures the output of teams of $m$ AI copies at three or more distinct sizes identifies $z_M$. Applying the same experiment to homogeneous human teams within each occupation identifies $\Zb$. The experiment thus identifies $z_M-1$ and $z_M-\Zb$ even within the band in Proposition~A2. The error bound in Proposition~D3 applies to its measurement errors.
\end{lemCoord}

The lemma changes how AI coordination can be identified. Until now, AI coordination has been inferred from firms' observed market behavior, subject to the ambiguity band established in Proposition~A. The lemma shows that coordination can instead be measured directly, much as competence is assessed through standardized tests. Specifically, the experiment assembles teams of identical AI copies at three or more distinct sizes, assigns them the same composite task, and records output per team member. In the CES setting, the logarithm of output per member is linear in the coordination parameter $z_M-1$ and the division-of-labor parameter $\phi$, with regressors determined solely by team size. Consequently, observations at three distinct team sizes are sufficient to identify both parameters. With human teams drawn at random from the population, and after netting out the competence of each team, which is known from the individual measurement of its members, the same experiment yields mean human coordination (Remark~\ref{ap:rem:aleatorios}) and, with it, the comparison required by minimal AGI. Identification from three sizes rests on IKL's functional form: $z_M$ describes the behavior of large teams, and the experiment infers it from the sizes measured. It is therefore advisable to measure more than three sizes, including large teams, and to test the fit (Section~\ref{sec:experimento}).

The experiment does not depend on whether the market is large or whether there are active AI firms, and that is why it has no band of confusion. It is also the most informative benchmark in the simulation: at 2\% measurement error, it appears in every minimum indicator combination for all five regimes (Section~\ref{sec:sim}). And it is the measure that would resolve the doubt raised in Section~\ref{sec:modelo}: whether copies of AI can be coordinated without the frictions imposed by the context window and attention to long contexts.

\subsection{Market-Specific Task Sets and Regimes}\label{sec:teo_mercados}

When markets use distinct task sets, Theorem~1$'$ applies with market-specific technology (Appendix Lemma~\ref{ap:lem:mk1}), and their regimes satisfy relationships independent of the data.

\begin{propK}[Market-specific regimes. See Appendix~\ref{ap:sec:mk}] \;\;\;\;\
\begin{enumerate}[label=(K\arabic*)] 
\item If $T_k\subseteq T_j$ and AI outperforms the best human on every task in $T_j$, it does so on every task in $T_k$. In particular, supercompetence or ASI at the economy level implies the same regime in every market. Coordination is common across markets. Without supercoordination, market regimes are pre-AGI, minimal AGI, or supercompetent. With supercoordination, they are supercooperative or ASI. Regime differences across markets thus arise from competence.
\item Supercoordination is identified in every market satisfying the conditions of Proposition~A.
\item Market data do not identify a market's regime if the market has interchangeable tasks (Theorem~B), or if humans have been displaced in that market and the two economies differ in tasks exclusive to it (Proposition~B$'$). In the latter case, identification fails even if other markets employ humans.
\item Measuring AI relative to the best human on each market's tasks, AI relative to the average human, and coordination identifies each market's regime. With market employment, these measurements also identify the distribution $E$ and the indicator $\Gamma$, with an employment-weighted error bound.
\end{enumerate}
\end{propK}

Proposition~K carries the regimes of the economy over to each market. AI does not advance at the same pace on all tasks, and markets use different tasks: a market that uses only literacy and numeracy tasks may already be transformed while another that depends on physical tasks remains as it was. The economy-wide regime, which uses all tasks, is the most demanding. For the economy to be supercompetent, AI must outperform the best human at every task, so the economy can remain in pre-AGI with entire markets already in minimal AGI or supercompetent. Coordination, by contrast, is common to all markets, because it is a property of AI and not of tasks, and therefore two markets in the same economy can differ only in competence.

Identification carries over market by market. Coordination can be read in any market with AI firms, and the competence of a market is invisible under the same conditions as that of the economy, even if other markets employ humans. Because wages are common to all markets, what is observed in one market depends on the whole economy. A statistical office that publishes the regime should therefore report not only the regime of the economy as a whole but also how many markets, and what share of employment, are in each regime. The difference is not small in the simulation: in 16\% of economies there are markets in different regimes, and in pre-AGI economies almost 8\% of markets are already in another regime.

\subsection{Regime Trajectories and Absorbing Thresholds}\label{sec:trayectorias}

The results above refer to a single point in time. In practice, there is a sequence of periods. The assumption we use is that the regime thresholds are absorbing: regulation, export controls, the price of compute, or human training can delay the crossing of a threshold, and before the crossing the path is free; but once a threshold has been crossed there is no turning back: crossing a threshold is, in the classical expression, crossing the Rubicon. This is an assumption about regimes, not about capabilities. Nondecreasing AI capabilities and a fixed human baseline are not necessary for it, and they suffice except in one boundary case: under the convention of Definition~\ref{def:reg}, AI coordination reaching exactly $z_M=1$ without dominance returns the economy from minimal AGI to pre-AGI.

\begin{propM}[Absorbing thresholds. See Appendix~\ref{ap:sec:M}]
Suppose that once any of the predicates in Definition~\ref{def:reg} becomes true---outperforming the best human, supercoordination, and being outside pre-AGI---it remains true.
\begin{enumerate}[label=(M\arabic*)]
\item Regimes advance along the partial order pre-AGI $\prec$ minimal AGI $\prec$ supercompetent, supercooperative $\prec$ ASI, with intermediate regimes potentially skipped. Transitions between supercompetent and supercooperative regimes, exits from ASI, and returns to an earlier regime are impossible.
\item Identification carries forward to later periods. Once supercoordination is detected, the regime is supercooperative or ASI, and competence alone distinguishes them.
\item If the conditional false-positive probability of a detection at time $s$, given the true trajectory, is at most $\alpha_s$, then accumulating detections yields probability at most $\sum_{s\le t}\alpha_s$ of any false positive by time $t$. Requiring $k$ consecutive detections that are independent conditional on the true trajectory bounds this probability by $(t-k+1)\alpha^k$.
\item With market-specific regimes, the fixed-weight competence indicator $\Gamma^L_t$ and the fixed-weight share of markets in or above each regime are nondecreasing. The current-employment-weighted indicator $\Gamma_t$ and the employment distribution $E_t$ may decline without any threshold reversal, as displaced workers move from transformed markets to other markets or leave employment.
\end{enumerate}
\end{propM}

Proposition~M adds time. If thresholds are never uncrossed, regimes can only advance, along a partial order: from pre-AGI to minimal AGI, from there to the supercompetent or the supercooperative regime, and from either of them to ASI, possibly skipping regimes but with no steps back and no sideways transitions between the supercompetent and supercooperative regimes. There are no sideways steps because each of these two regimes has crossed a threshold that the other has not: the supercompetent regime, the best-human threshold, and the supercooperative regime, the coordination threshold. Moving from one to the other would require uncrossing a threshold already crossed. If a supercompetent economy also crosses the coordination threshold, or a supercooperative economy the best-human threshold, the economy moves not to the other regime but to ASI. This has three consequences for measurement.

First, information accumulates. What is identified in one period remains valid in subsequent periods, so once supercoordination has been detected, only competence remains to be measured to determine whether the economy is supercooperative or in ASI. The risk becomes the opposite one: declaring a threshold crossed when it has not been. Part~(M3) shows how to control this risk by requiring several consecutive detections before publishing the crossing.

Second, the proposition sets the calendar. Market indicators, which monitor coordination, should be tracked as frequently as possible, whereas human measurement can be less frequent, because the human baseline changes slowly and a crossed threshold is never uncrossed. Because society can act only before a crossing, the value of this statistic lies in timely publication (Section~\ref{sec:oportunidad}).

Third, the proposition distinguishes two ways of summarizing in a single number how much of the economy has been transformed, that is, how much lies in markets where AI outperforms the best human at every task. Both add up the transformed markets with some weights and differ only in the weights. The employment-weighted indicator, $\Gamma$, uses each market's human employment at each point in time: it is the share of employed workers who are in transformed markets. The fixed-weight indicator, $\Gamma^L$, uses base-period weights, as in a Laspeyres index.

A simple example illustrates the difference. Consider three markets with 100 workers each in the base period, so that each has weight one third in $\Gamma^L$. If AI comes to outperform the best human in the first market and AI firms displace its workers, $\Gamma^L$ equals one third, because that market retains its base-period weight, but $\Gamma$ equals zero, because no human works there any longer. Whether the displaced workers find jobs in the other two markets or leave employment makes no difference: $\Gamma$ is 0 out of 300 workers in the first case and 0 out of 200 in the second. Unemployment would be captured by another indicator, the employment rate, but that indicator does not say which markets AI has entered or why. $\Gamma$ can even fall without any market moving back. If the first market was already transformed but retained its 100 workers because AI copies were still expensive, $\Gamma$ equals one third; when copies become cheaper and only 10 workers remain, $\Gamma$ falls to 10 out of 300 if the others find jobs in other markets, or to 10 out of 210 if not, that is, to about 3\% or 5\%. $\Gamma^L$, by contrast, can only rise, because markets only advance.

The root of the difference is that $\Gamma$ counts only employed human workers and does not see AI activity. Counting AI agents as well, or weighting by the value of output, does not solve the problem: an AI copy is not equivalent to a worker, and the value of output depends on prices that AI itself lowers. This is why the two indicators answer different questions: $\Gamma^L$, how much of the economy has crossed the frontier, and $\Gamma$, where people work today. The simulation shows that the difference is common. In economies that are not supercompetent as a whole but have some market in which AI already outperforms the best human, one third of the markets are transformed. In half of these economies no human employment remains in any market, so the displaced workers have not found jobs in another market, and $\Gamma$ cannot even be computed. In the other half, the transformed markets account on average for 8.9\% of employment, and in 77\% of these economies for none. A statistical office that publishes the regime should report both indicators.

The underlying assumption is a modeling choice: if a deployed capability were permanently withdrawn and the economy returned to an earlier regime, parts (M1)--(M4) would no longer hold as stated.

%======================================================================
\section{What to Measure for Each Regime}\label{sec:sim}
%======================================================================

Table~\ref{tab:central} reports our central result: for each regime, the smallest set of indicator families that identifies it as well as all 15 families together. The upper and lower panels (A and B) use 2\% and 5\% measurement error, each with and without the coordination benchmark (left and right sides). The latter is the scaling experiment of the Coordination Benchmark Lemma (Section~\ref{sec:restaura}), a measure currently unavailable in official statistics. Each cell reports the selected families, their number, and their gray zone alongside the full-set ceiling. The gray zone is the distance beyond which the regime is declared with 95\% reliability in nine out of ten economies that belong to it. A value of zero indicates that the regime is almost always recognized. A value of 0.05 indicates that economies within 5\% of a frontier can remain unclassified. The full-set ceiling is the gray zone obtained with all 15 families. With 2\% error and the coordination benchmark, the ceiling is zero for every regime: each can be declared with 95\% reliability in nine out of ten economies without excluding those close to the frontiers. At 5\% error, it remains zero in pre-AGI and the supercompetent regime and rises to 3\% in minimal AGI, 1.5\% in the supercooperative regime, and 6\% in ASI. Because the full set includes direct measurements of the quantities that define the regimes as well as all market indicators, its gray zone reflects primarily measurement error.

Market data can reveal the coordination frontier (Proposition~A). It separates pre-AGI, minimal AGI, and the supercompetent regime, with $z_M<1$, from the supercooperative and ASI regimes, with $z_M>1$. All other comparisons require human data. The average-human reference separates pre-AGI from minimal AGI, and the supercompetent and ASI regimes require AI to outperform the best human at every task. Every regime thus includes a condition that market data alone do not resolve. Sections~\ref{sec:diseno} and~\ref{sec:criterio} explain the simulation and the selection criterion. Section~\ref{sec:minimos} interprets the table.

\begin{table}[h]
\centering
\caption{Minimum indicator sets by regime. The minimum set contains the fewest indicator families ($k$) for which the gray zone is equivalent to the full-set ceiling under the criterion in Section~\ref{sec:criterio}. When several combinations qualify, we report their number and an example. When no combination of up to five families qualifies, we report the best five. GZ denotes the gray zone of the selected set, followed in parentheses by the gray zone of the full set of 15 families. Abbreviations and codes (Table~\ref{tab:familias}): Coord.\ (coordination benchmark, B.3), Best (AI relative to the best human, B.1), Avg.\ (AI relative to the average human, B.2), Abs.\ (absolute AI benchmark, B.4), Human (human measurement, B.5), Agents (AI agents per firm, M.1), Price (AI price, M.2), Elast.\ (scale elasticity, M.4), Conc.\ (concentration, M.3), and Staff (workforce, M.8).}
\label{tab:central}
\footnotesize
\setlength{\tabcolsep}{3pt}
\begin{tabularx}{\linewidth}{@{}>{\raggedright\arraybackslash}p{2.5cm} >{\raggedright\arraybackslash}X c c >{\raggedright\arraybackslash}X c c@{}}
\toprule
& \multicolumn{3}{c}{With coordination benchmark} & \multicolumn{3}{c}{Without coordination benchmark} \\
\cmidrule(lr){2-4}\cmidrule(lr){5-7}
Regime & Minimum set & $k$ & GZ & Minimum set & $k$ & GZ \\
\midrule
\multicolumn{7}{@{}l}{\emph{Panel A. 2\% measurement error}}\\
\hline
\addlinespace
Pre-AGI & Coord.\ and two more (10 combinations, e.g., Avg.\ and Best) & 3 & 0 (0) & Four, none indispensable (25 combinations, e.g., Agents, Avg., Human, and Conc.) & 4 & 0 (0) \\
Minimal AGI & Coord., Avg., and Best, or Coord., Abs., and Human & 3 & 0.005 (0) & Best five: Agents, Abs., Human, Elast., and Price & $>5$ & 0.040 (0.020) \\
Supercompetent & Coord.\ and Best & 2 & 0 (0) & Agents, Best, and Elast. & 3 & 0 (0) \\
Supercooperative & Coord.\ and Best & 2 & 0.010 (0) & Agents, Abs., Best, Elast., and Price & 5 & 0.015 (0.005) \\
ASI & Coord.\ and two more (7 combinations, e.g., Best and Human) & 3 & 0.005 (0) & Unidentified: declared in at most 60\% of ASI economies & -- & -- \\
\addlinespace
\hline
\multicolumn{7}{@{}l}{\emph{Panel B. 5\% measurement error}}\\
\hline
\addlinespace
Pre-AGI & Coord.\ and three more (12 combinations, e.g., Avg., Best, and Staff) & 4 & 0 (0) & Agents and four more (31 combinations) & 5 & 0.005 (0) \\
Minimal AGI & Best five: Coord., Avg., Best, Agents, and Conc. & $>5$ & 0.045 (0.030) & Best five: Agents, Avg., Best, Human, and Conc. & $>5$ & 0.155 (0.070) \\
Supercompetent & Coord.\ and Best & 2 & 0.010 (0) & Agents, Abs., Best, and Price & 4 & 0.025 (0.015) \\
Supercooperative & Best five: Coord., Abs., Best, Agents, and Price & $>5$ & 0.030 (0.015) & No qualifying combination of up to five & $>5$ & No (0.060) \\
ASI & Coord., Abs., Best, Elast., and Price (unique combination) & 5 & 0.070 (0.060) & Unidentified: declared in at most 21\% of ASI economies & -- & -- \\
\bottomrule
\end{tabularx}
\end{table}

\subsection{Simulation Design}\label{sec:diseno}

The solver computes equilibria of the IKL model with $n$ tasks, $K$ human types, a CES aggregator of arbitrary order, and multiple markets. It solves a linear program over recipes indexed by composition and size, with wages given by the shadow prices of human labor supply. It exactly reproduces the numerical example in IKL. Using randomized Sobol designs \citep{Owen1998}, we compute 67,286 equilibria across 11 scenarios with symmetric and asymmetric populations, uneven AI competence across tasks, four human types, a large finite market, alternative functional forms, and market-specific task sets (Appendix~\ref{ap:sim}, Table~\ref{tab:escenarios}). Two scenarios directly test Theorem~B and Proposition~R, and 24,703 additional runs check Theorem~B, Propositions~C and~R, and equilibrium selection. Shares among simulated economies describe the parameter space explored. They are not estimates of the corresponding probabilities in real economies.

The identification analysis uses the 62,398 equilibria of the seven training scenarios, after excluding the 1\% of economies whose wages violate an equilibrium condition within numerical tolerance. There are 18,803 pre-AGI economies, 11,876 in minimal AGI, 16,006 supercompetent, 10,333 supercooperative, and 5,380 ASI. In 34.6\% of them, the allocation of firms between the niche and the deep market is indeterminate: there are several optima with the same prices and wages. These economies enter with the two extreme selections, each with weight one half, so that no result depends on the solver's convention.\label{sec:robustez} When the allocation across markets is indeterminate, the indicators that distinguish markets change with the equilibrium selection, even though prices and wages do not (Remark~\ref{ap:rem:Rmerc} in the Appendix). In 3,774 economies solved with both extreme selections, wages did not change in any of them. Training with one selection and evaluating with the other costs up to 0.06 in accuracy with (ii) and (iii); training with both reduces the gap to 0.02, which is what all tables do. Relative to a single selection, the tables change by at most 0.016.

Indicators are measured with error, from 1\% to 10\% depending on the analysis. The classifiers are gradient-boosted trees \citep{Friedman2001}, evaluated out of sample with cross-validation by blocks of the Sobol design, so that neighboring economies are never split between training and testing. Appendix~\ref{ap:sim} details the design.

\label{sec:contrastes}Table~\ref{tab:contrastes} reports direct checks of the formal results. They are numerical checks under the solver's equilibrium selection, not proofs, but they confirm that the results do not depend on textbook cases.

\begin{table}[!htbp]
\centering
\small
\caption{Numerical checks of the formal results.}
\label{tab:contrastes}
\begin{tabularx}{\linewidth}{@{}l >{\raggedright\arraybackslash}p{4.2cm} >{\raggedright\arraybackslash}X@{}}
\toprule
Result & Check & Numerical result \\
\midrule
Theorem~B & 1,000 population pairs with the same sum of skills; 552 with different regimes & Equal prices and wages up to $10^{-6}$ in 542 pairs and all KPIs in 536; maximum difference $2.6\cdot10^{-4}$, of the order of the solver's tolerance \\
Proposition~A2 & 17,848 economies with AI-only firms in the niche & Firms market-capped if and only if $z_M>z_c(Q)$, except 62 cases with $z_c$ outside the design; median band width from 0.13 with $N\le3$ to 0.001 with $N>100$ \\
Proposition~C1 & 520 economies rescaled with $\lambda\in\{0.73;\,1.61\}$ & Same regime in 1,040 comparisons; median difference in monetary KPIs of $10^{-9}$ \\
Proposition~R & 250 perturbed pairs in 13 directions, $\delta$ up to 0.1 & Price and wage differences grow in proportion to $\delta$ (median 0.19 at $\delta=0.1$); the clouds of KPIs of the two neighborhoods overlap and nearest-neighbor classification errs half the time \\
Proposition~(K1) & 1,536 economies in scenario~\#11, with two niches and the deep market & No violation: no niches with and without supercoordination at once, and all niches supercompetent or ASI when the economy is \\
Proposition~B$'$ & The 62,398 economies & No humans employed in 43\% of economies: 97\% of ASI economies, 79\% of supercompetent economies, and 70\% of economies within 10\% of the best-human frontier \\
\bottomrule
\end{tabularx}
\end{table}

\subsection{Reliability, the Gray Zone, and Equivalence}\label{sec:criterio}

A minimum set of indicators must be defensible against any alternative. That is why the criterion is fixed before looking at the results and the search is exhaustive.

The first criterion is reliability. We \emph{declare} a regime only if its estimated probability exceeds a threshold calibrated so that at least 95\% of the declared economies are in that regime. The threshold is calibrated on half the Sobol blocks and evaluated on the other half, and then the roles are reversed. If no regime can be declared, the release would report that the economy lies in the gray zone.

The second criterion measures how far from a frontier an economy must be for its regime to be declared. Let $\delta$ be the distance to the region of another regime, measured by the largest simultaneous log-scale change required in the margins in Definition~\ref{def:reg} ($\log(\theta_d/b_d)$, $\log(L_M/\Lb)$, $\log z_M$, and $\log(z_M/\Zb)$). The \emph{gray zone} for a regime and an indicator set is the smallest distance beyond which the regime can be declared in at least 90\% of the economies in that regime, at every greater distance. A gray zone of 0.01 means that the regime is declared with 95\% reliability in nine out of ten economies more than 1\% from any frontier.

The third criterion establishes equivalence to the full indicator set. The \emph{ceiling} is the gray zone attained with all 15 families. A combination is \emph{equivalent} to the ceiling if its gray zone exceeds it by no more than $\max\{0.01;\,2\hat\sigma\}$, where $\hat\sigma$ is the standard error of the ceiling from a Sobol-block bootstrap. We evaluate gray zones on a distance grid with spacing 0.005 and compare them in integer grid steps, so floating-point rounding cannot decide whether a gap of exactly 0.01 satisfies the tolerance. The \emph{minimum set} is the smallest number of families for which an equivalent combination exists. We report all equivalent combinations of that size. Families appearing in every such combination are \emph{indispensable}; the remaining ones are \emph{substitutable}. If none reaches the ceiling, we report that the regime is not identifiable with the available indicators.

We evaluate every combination of one to five families under this criterion, 4,943 per error level, with 2\% and 5\% measurement error across all indicators. We check the selected sets at measurement errors from 1\% to 10\%, by predicting each scenario with a model trained on the other scenarios and by substituting logistic classification for boosted trees (Appendix~\ref{ap:sim}).

\subsection{Minimum Indicator Sets}\label{sec:minimos}

Table~\ref{tab:central} is best read starting from its most favorable corner, Panel A with the coordination benchmark. There the answer is economical: two or three families suffice to identify any regime, and the combination of the three benchmarks---AI relative to the best human (B.1), AI relative to the average human (B.2), and the coordination scaling experiment (B.3)---matches the full-set ceiling in all five regimes, with gray zones of 0, 0.005, 0, 0.01, and 0.01 for pre-AGI, minimal AGI, supercompetent, supercooperative, and ASI, respectively. The reason is that each benchmark, as identified in Table~\ref{tab:familias}, responds to one of the conditions of Definition~\ref{def:reg}: the best-human benchmark decides whether AI outperforms humans at every task, the average-human benchmark decides whether the economy has left pre-AGI, and the coordination benchmark decides whether there are increasing returns at any scale. With one measurement per condition nothing more is needed, and the supercompetent and supercooperative regimes, which depend on only two of the conditions, are identified with two measurements. In this column, moreover, coordination is the only family that appears in every set for all five regimes. Market indicators (M.1--M.10) enter only as an interchangeable third member in pre-AGI and ASI, alongside other families that play the same role: when the three benchmarks (B.1--B.3) are available, the market adds hardly any information about the regime. Its value lies elsewhere, in tracking at high frequency the adoption of AI and the reorganization of firms, which are what signal that a frontier is approaching.

The right-hand column of Panel A shows the cost of dispensing with the scaling experiment. The sets grow, and the number of AI agents per firm, the best market signal of coordination, appears in almost all of them. The supercompetent regime goes from two families to three, with agents and scale elasticity replacing the benchmark; the supercooperative regime needs five, including agents, elasticity, and the AI price; minimal AGI does not match the ceiling with any combination of five families (0.040 versus 0.020); and ASI is not identified even with all the remaining families. The reason is that AI coordination enters the definition of every regime---it decides supercoordination and also enters the condition for minimal AGI---and market data reveal it well only in large markets and outside the ambiguity band of Proposition~A. This is the quantitative version of that proposition: the market partly substitutes for the scaling experiment, at the cost of many more indicators, and does not substitute for it in the most extreme regime. Only pre-AGI can be identified with no loss. There are 25 four-family combinations equivalent to the ceiling, and no family is indispensable, because many different signals, from the market and from benchmarks, reveal an AI that falls short of the average human.

Panel B tells a different story. With 5\% error, pre-AGI and the supercompetent regime still have minimum sets of four families or fewer. ASI matches the ceiling only with a combination of five families, and at the limit of the tolerance: 0.070 versus 0.060, a difference of two steps of the distance grid. For minimal AGI and the supercooperative regime, no combination of up to five families matches the ceiling: the best falls 0.015 short of it. The ceiling itself worsens, from zero at 2\% error to 0.030, 0.015, and 0.060 in those three regimes. Comparing the two panels row by row shows where the bottleneck lies. The best sets at 5\% error contain the same core families as at 2\% and add others; what changes is that, at 5\%, the information is in the indicators but buried in noise. Economies close to the frontiers of minimal AGI, the supercooperative regime, and ASI fall within the measurement error of the benchmarks (B.1--B.3), and adding other indicators, measured with the same error, does not lift them out of it. Minimal AGI is the most affected because it is a band bounded on both sides, between the average and the best human, so a larger share of its economies lies near some frontier.

The least favorable corner of the table, 5\% error without the coordination benchmark, is the closest to what a statistical office would obtain if it started measuring today with the usual precision of benchmarks and without scaling experiments. There only pre-AGI and the supercompetent regime are identified, with five and four families, respectively, and in both cases agents per firm are indispensable; minimal AGI leaves a gray zone of 15.5\% with the best combination, the supercooperative regime is not declared with any combination of up to five families, and ASI is not identified even with all of them. A statistical office in that situation could say reliably whether the economy is still in pre-AGI or whether AI already outperforms the best human at every task, but little more.

Overall, the table conveys three messages. The first is what to measure: three benchmarks, B.1, B.2, and B.3, one per condition of the definition, with coordination as the piece that adds the most value. The second is the precision required: an error of at most 2\%, because above that level the binding constraint is noise, not the number of indicators. The third is the role of market indicators: they can partly replace the coordination benchmark, because coordination is the part of the regimes that the market sees, but they can never replace the comparison with humans.

These findings are robust. With 2\% error, the combination of the three benchmarks yields the same gray zones when each scenario is predicted with a model trained without it (0, 0.01, 0, 0.01, and 0.015). With a logistic rule, it yields 0.085 in pre-AGI, 0.01 in the supercooperative regime and ASI, and 0 in the supercompetent regime, but it does not identify minimal AGI. That the trees do identify it shows that the difficulty lies in the classifier, not in the information: minimal AGI is a band bounded on both sides, and a linear boundary can cut the space on only one side. In all cases, the realized reliability of the declared regimes is between 94\% and 97\%. The complete set of equivalent combinations is in Table~\ref{tab:equivalentes} of Appendix~\ref{ap:tablas}.

Read frontier by frontier, the results have a simple structure. The average-human frontier is the most demanding. Declaring that the economy has crossed it, that is, that it is in minimal AGI, requires the three benchmarks, with no market substitute, and without the scaling experiment no combination of up to five families matches the full set. Declaring that it has not yet crossed it is somewhat easier: besides the scaling experiment and the average-human benchmark, the third measurement can be a market signal, such as the number of AI agents per firm, the AI price, or workforce composition. The best-human and coordination frontiers are easier to monitor: the supercompetent and supercooperative regimes are identified with only two measurements, the best-human benchmark and the scaling experiment, and ASI, which requires crossing both, adds a third, which can also come from the market. Without the scaling experiment, the market substitutes for it well at the best-human frontier, with the number of agents per firm and scale elasticity; less well at the coordination frontier, which needs five families and matches the full set only at the limit of the tolerance; and not at all for ASI. Every frontier requires some measurement on the human side.

\subsection{Indicators by Regime}\label{sec:receta}

Table~\ref{tab:central} says how many families are needed; Table~\ref{tab:receta} translates that result into measurement instructions. For each regime, it gives what must be measured, the combinations that match the full set at 2\% error, what can replace the scaling experiment when it is unavailable, and what can be achieved at 5\% error. Families are named as in Table~\ref{tab:familias}, and all the combinations cited come from the exhaustive search.

\begin{table}[!htbp]
\centering
\caption{Measurement and substitution by regime. The ceiling is the gray zone achieved with all 15 families (Section~\ref{sec:criterio}). ``Ceiling not reached'' indicates that no combination of up to five families matches the ceiling. We report the best combination and its gray zone alongside the ceiling. Abbreviations and codes are as in Table~\ref{tab:familias}.}
\label{tab:receta}
\footnotesize
\setlength{\tabcolsep}{3pt}
\begin{tabularx}{\linewidth}{@{}>{\raggedright\arraybackslash}p{2.45cm} >{\raggedright\arraybackslash}p{2.5cm} >{\raggedright\arraybackslash}X >{\raggedright\arraybackslash}X >{\raggedright\arraybackslash}X@{}}
\toprule
Regime & What to measure & 2\% error, with scaling experiment & 2\% error, no scaling experiment & 5\% error, with scaling experiment \\
\midrule
Pre-AGI & Coordination (B.3) and position relative to the average human (B.2) & Coord.\  and Avg., plus one of eight families (Best, Human, Abs., Agents, Price, Staff, Wages and Employment or Structure); or Coord.\  and Human, plus Abs.\  or Best & Four families: Agents\ (in 24 of 25 combinations), Avg. or Human, and two more & Four families: Coord., Avg. or Human, and two more (12 combinations) \\
\addlinespace
Minimal AGI & Coordination (B.3) and position relative to the average human (B.2) and relative to the best human (B.1) & Coord., Avg. and Best; or Coord., Abs.\ and Human & Not reached; best: Agents, Abs., Human, Elast.\  and Price (0.040 versus 0.020) & Not reached; best: Coord., Avg., Best, Agents\ and Conc.\ (0.045 versus 0.030) \\
\addlinespace
Supercompetent & Coordination (B.3) and position relative to the best human (B.1) & Coord.\ and Best & Agents, Best and Elast. & Coord.\ and Best \\
\addlinespace
Supercooperative & Coordination (B.3) and position relative to the best human (B.1) & Coord.\ and Best & Agents, Abs., Best, Elast.\ and Price & Not reached; best: Coord., Best, Abs., Agents\  and Price (0.030 versus 0.015) \\
\addlinespace
ASI & Coordination (B.3) and position relative to the best human (B.1) & Coord.\  and Best, plus one of six (Human, Agents, Avg., Elast., Price or Wages and Employment); or Coord., Abs.\ and Human & Not identifiable & Coord., Best, Abs., Elast.\  and Price, the only combination, at the limit of the tolerance (0.070 versus 0.060) \\
\bottomrule
\end{tabularx}
\end{table}

To know whether the economy is still in pre-AGI, two things must be measured: AI coordination (B.3) and AI's position relative to the average human (B.2). With 2\% error, the most direct route is the scaling experiment together with the benchmark comparing AI with the average human, and the third family can be almost any of eight others: the best-human benchmark (B.1), human measurement (B.5), the absolute benchmark (B.4), the number of agents (M.1), the AI price (M.2), the workforce (M.8), wages and employment (M.9), or market structure (M.7). If the relative benchmark against the average human (B.2) is unavailable, the comparison can be reconstructed by measuring separately: the scaling experiment (B.3), human measurement (B.5), and the absolute (B.4) or best-human (B.1) benchmark. Without the scaling experiment, pre-AGI is still identified with four families, in 25 different combinations; almost all include the number of agents (M.1), which takes the place of coordination (B.3), and all include a measure of the average human (B.2). It is the easiest regime to recognize and the one that admits the most substitutions.

For minimal AGI there are no shortcuts. Coordination must be measured, and AI must be compared with both the average and the best human, because the regime is the band between the two. Only two combinations of three families succeed: the scaling experiment with the two relative benchmarks, or the scaling experiment with the absolute benchmark and human measurement, which reconstruct the comparison. Without the scaling experiment, no combination of up to five families matches the ceiling: the best one, with agents, the absolute benchmark, human measurement, elasticity, and the AI price, leaves a gray zone of 4\%, twice the ceiling. At 5\% error, none does either: the best leaves 4.5\%. It is the regime that demands the most from measurement and the most sensitive to its precision.

The supercompetent regime is the simplest to measure: the scaling experiment and the benchmark comparing AI with the best human suffice, with 2\% or 5\% error. Without the scaling experiment, the number of agents and scale elasticity take its place at 2\% error; at 5\%, agents, the absolute benchmark, the best-human benchmark, and the AI price are needed.

The supercooperative regime needs the same as the supercompetent one, the scaling experiment and the best-human benchmark, because it differs from it precisely in coordination. Without the scaling experiment, coordination must be reconstructed from three market signals at once---agents, elasticity, and the AI price---with the absolute benchmark added. At 5\% error, no combination of up to five families matches the ceiling.

ASI requires the scaling experiment and the comparison with the best human, plus a third family that can be almost any: human measurement, agents, the average-human benchmark, elasticity, the AI price, or wages and employment. The comparison with the best human can also be reconstructed from the absolute benchmark and human measurement. Without the scaling experiment, ASI is not identified with any combination, not even with the remaining fourteen families. At 5\% error, only one five-family combination matches the ceiling, at the limit of the tolerance: the scaling experiment, the best-human benchmark, the absolute benchmark, elasticity, and the AI price. Its gray zone is 0.070, compared with 0.060 for the full set.

Table~\ref{tab:central} yields four rules that hold for every regime. The first is that the human side must always be measured. Every equivalent combination, in every regime, at both error levels, and with or without the scaling experiment, contains at least one of the three human-side measurements: the average-human benchmark, the best-human benchmark, or human measurement. No set made up only of market indicators and the absolute AI benchmark appears in the table. The second is that the comparison with humans can be organized in two ways, which are interchangeable in the table: in a single operation, with the same test administered to AI and to a sample of people, or in two separate operations on the same tasks, one measuring AI, the absolute benchmark, and another measuring humans, human measurement. In both cases AI is compared with humans; what changes is the organization. In the second, the two measurements must be placed on the same scale, and their errors add up. The third is that the scaling experiment is the piece whose absence costs the most, and that its market substitute is the number of AI agents per firm, accompanied, depending on the regime, by scale elasticity and the AI price. The fourth is that the adoption indicators that official statistics publish today---AI's weight in cost, the workforce, and the share of firms using AI---appear only as interchangeable members of pre-AGI sets and do not help identify any other regime.

For a statistical office that wants to cover all five regimes with the fewest operations, the table suggests a recipe. A single task battery, administered to the deployed AI systems, to a representative sample of adults, and to a subsample of experts, yields at once the two relative benchmarks, the absolute benchmark, and human measurement. A scaling experiment yields coordination. And a question on the number of AI agents per firm in the ICT usage survey yields the market substitute for coordination, useful while the scaling experiment is unavailable and as a cross-check once it is. Section~\ref{sec:protocolo} turns this recipe into indicator fact sheets.

\subsection{Required Measurement Precision}\label{sec:precision}

Table~\ref{tab:curva} gives the gray zones of the three-benchmark combination and of the ceiling by measurement error. With an error of up to 2\%, the three benchmarks identify all five regimes with almost no gray zone. At 3--4\%, the gray zones of minimal AGI, the supercooperative regime, and ASI rise to 3--8\%. At 5\%, the three benchmarks no longer identify the supercooperative regime and ASI, although the fifteen families together still yield 0.015 and 0.06. Without the coordination benchmark, ASI is identified only with 1\% error. The resulting recommendation is concrete: measure benchmarks with an error of at most 2\%, or accept gray zones of several percentage points. For a statistical office, this turns an open question---how much precision to require of a benchmark---into a quantified target, of the same kind as those already set for the sampling error of a survey.

\begin{table}[!htbp]
\centering
\small
\caption{Gray zones by measurement error, with the same error applied to all indicators. ``No'' indicates that the regime cannot be declared in 90\% of its economies at any distance. The three benchmarks measure AI relative to the best human (B.1), AI relative to the average human (B.2), and coordination (B.3).}
\label{tab:curva}
\setlength{\tabcolsep}{4pt}
\begin{tabular}{@{}l l ccccccc@{}}
\toprule
& & \multicolumn{7}{c}{Measurement error} \\
\cmidrule(lr){3-9}
Set & Regime & 1\% & 2\% & 3\% & 4\% & 5\% & 7.5\% & 10\% \\
\midrule
Three benchmarks: B.1, B.2, B.3 & Pre-AGI & 0 & 0 & 0 & 0.010 & 0.025 & 0.075 & 0.120 \\
 & Minimal AGI & 0 & 0.005 & 0.030 & 0.060 & 0.090 & no & no \\
 & Supercompetent & 0 & 0 & 0 & 0 & 0.010 & 0.050 & 0.105 \\
 & Supercooperative & 0 & 0.010 & 0.035 & 0.065 & no & no & no \\
 & ASI & 0 & 0.010 & 0.040 & 0.080 & no & no & no \\
\addlinespace
All fifteen families: & Minimal AGI & 0 & 0 & 0.010 & 0.020 & 0.030 & 0.070 & 0.145 \\
 M.1--M.10, B.1--B.5 (ceiling) & Supercooperative & 0 & 0 & 0 & 0.005 & 0.015 & 0.045 & 0.090 \\
 & ASI & 0 & 0 & 0.015 & 0.035 & 0.060 & no & no \\
\addlinespace
Ceiling without coordination (B.3) & ASI & 0.015 & no & no & no & no & no & no \\
\bottomrule
\end{tabular}
\end{table}

This requirement is stricter than that of Proposition~D3, which, with the simulated density of distances, allows a standard error of about 9\% per threshold (Section~\ref{sec:fichas}). The bound assumes that AI is known without error and measures the average classification error; here AI is also measured with error, each regime is declared with 95\% reliability, and the gray zone is required at every distance. Table~\ref{tab:oraculo} compares the bound with an oracle rule that knows AI exactly and measures the human thresholds with error (on the log scale for $\Lb$ and $b_d$, and in levels for $\Zb$). The actual error is about 5.5 times smaller than the bound, which is conservative mainly because of mean coordination, whose distance to the threshold has a maximum density of 2.5, compared with 0.33 for the others.

\begin{table}[!htbp]
\centering
\small
\caption{Error budget for Proposition~D3. Percentage of economies misclassified by the rule that substitutes estimated thresholds for true thresholds, by measurement error $s$. The Lemma~D1 rows estimate AI capabilities from market data in economies with active AI-only firms (78.7\%).}
\label{tab:oraculo}
\begin{tabular}{@{}l ccc@{}}
\toprule
& $s=1\,\%$ & $s=5\,\%$ & $s=10\,\%$ \\
\midrule
Known AI, human thresholds with error & 1.1 & 5.2 & 9.5 \\
\quad Bound in Proposition~D3 & 5.7 & 28.6 & 57.1 \\
AI estimated with Lemma~D1, exact elasticity & 1.4 & 6.7 & 12.3 \\
AI estimated with Lemma~D1, elasticity with error & 4.6 & 20.4 & 34.4 \\
\quad of them, error in supercoordination & 1.9 & 9.8 & 18.4 \\
\bottomrule
\end{tabular}
\end{table}

Estimating coordination from market data requires scale elasticity (M.4), which is the bottleneck of Lemma~D1: the error in estimated coordination is $\Delta e\,(1+m)/m$, so an error of 0.05 in elasticity changes the sign of $z_M-1$ in 9.8\% of economies and triples the classification error. The scaling experiment of the Coordination Benchmark Lemma avoids that step, just as the relative benchmark avoids estimating AI from monetary data.

Proposition~M sets the frequency. With today's market data and a relative benchmark, 48\% of ASI economies are classified correctly and 51\% are classified as supercompetent, an error in coordination (Table~\ref{tab:acierto}). If supercoordination is known from an earlier period, for example because the economy has passed through the supercooperative regime, part~(2) reclassifies those economies as ASI, and 99\% would be classified correctly with the same data. This bound is conditional on knowing coordination without error; with errors, the rule of $k$ consecutive detections balances delay against false alarms.

\subsection{Identification with Currently Available Data}\label{sec:fronteras}

The information sets in Table~\ref{tab:conjuntos} measure how much can be identified with existing data, at 5\% error. Table~\ref{tab:fronteras} reports the area under the receiver operating characteristic (ROC) curve, or AUC, for each frontier---0.5 corresponds to random classification and 1 to error-free classification---and balanced accuracy, the mean of the per-regime accuracies; with five regimes, chance achieves 20\%. Frontiers are evaluated overall and near the frontier (within 3\% of the coordination frontier and 10\% of the competence frontiers, in log distance).

\begin{table}[!htbp]
\centering
\small
\caption{Identification by frontier and regime. Columns report overall and near-frontier AUC, balanced accuracy across the five regimes, and mean size of the 90\% conformal prediction set, measured in number of regimes. Empirical coverage ranges from 0.90 to 0.94. The full table appears in Appendix~\ref{ap:tablas}.}
\label{tab:fronteras}
\setlength{\tabcolsep}{3.5pt}
\begin{tabular}{@{}l cc cc cc c c@{}}
\toprule
& \multicolumn{2}{c}{Coordination (B.3)} & \multicolumn{2}{c}{Avg. human (B.2)} & \multicolumn{2}{c}{Best human (B.1)} & Regime & Set \\
\cmidrule(lr){2-3}\cmidrule(lr){4-5}\cmidrule(lr){6-7}
Set & overall & near & overall & near & overall & near & Bal. acc. & Set size \\
\midrule
Official & 0.84 & 0.68 & 0.90 & 0.54 & 0.86 & 0.54 & 0.48 & 2.62 \\
(i) Current market data & 0.93 & 0.73 & 0.92 & 0.55 & 0.87 & 0.53 & 0.56 & 2.13 \\
(ii) + count & 0.95 & 0.76 & 0.96 & 0.57 & 0.94 & 0.56 & 0.65 & 1.83 \\
(iii) + price & 0.95 & 0.76 & 0.96 & 0.58 & 0.97 & 0.60 & 0.71 & 1.68 \\
\addlinespace
Absolute benchmark & 0.50 & 0.51 & 0.95 & 0.55 & 0.96 & 0.59 & 0.42 & 2.61 \\
Human measurement & 0.50 & 0.50 & 0.69 & 0.52 & 0.64 & 0.49 & 0.28 & 3.80 \\
Relative benchmark & 0.50 & 0.50 & 1.00 & 0.89 & 1.00 & 0.89 & 0.53 & 2.03 \\
\addlinespace
Official + rel. benchmark & 0.87 & 0.70 & 1.00 & 0.89 & 1.00 & 0.88 & 0.64 & 1.57 \\
(i) + rel. benchmark & 0.95 & 0.76 & 1.00 & 0.88 & 1.00 & 0.88 & 0.76 & 1.40 \\
(iii) + human measurement & 0.95 & 0.76 & 0.99 & 0.69 & 0.99 & 0.66 & 0.77 & 1.48 \\
\bottomrule
\end{tabular}
\end{table}

The tables show that market data partially identify coordination. Near the coordination frontier, AUC rises from 0.68 with official indicators to 0.76 with AI-agent counts. It falls to 0.63--0.68 in the large finite market and rises to 0.91 in IKL's economy, consistent with the finite-market band in Proposition~(A2). These benchmarks do not contain $z_M$ and do not improve identification at this frontier.

\begin{figure}[t]
\centering
\includegraphics[width=\linewidth]{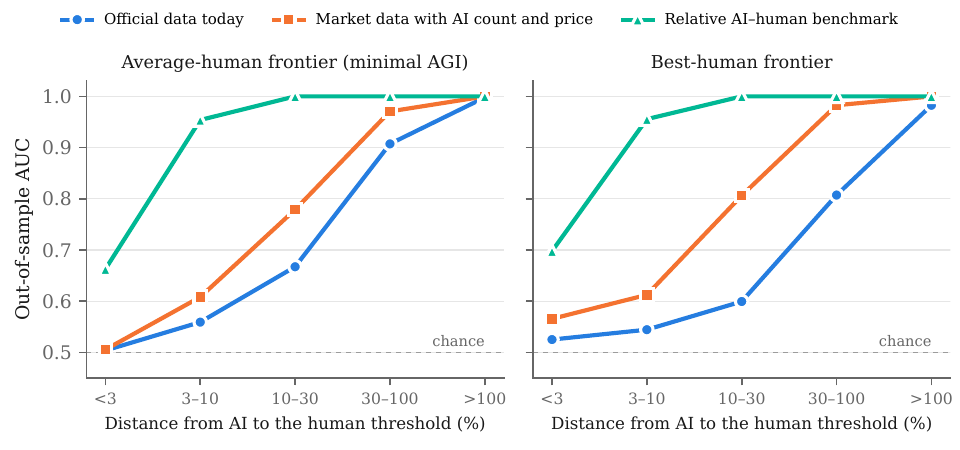}
\caption{AUC at the competence frontiers by distance from AI to the human threshold, expressed as a log difference in percent, with 5\% measurement error. Near the threshold, the relative benchmark distinguishes economies that market data cannot separate. The curves are unchanged when market data are added to the relative benchmark (Table~\ref{tab:bandas} in Appendix~\ref{ap:tablas}).}
\label{fig:auc}
\end{figure}

Close to the competence frontiers, market data are weakly informative without a human comparison. Across market data sets, near-frontier AUC ranges from 0.53 to 0.60. Figure~\ref{fig:auc} shows how AUC changes with distance. Within 3\% of the threshold, the official set attains an AUC of 0.50 at the average-human frontier, equivalent to chance. It exceeds 0.9 only when log distance exceeds 30\% at the average-human frontier or 100\% at the best-human frontier. The relative benchmark reaches 0.95 in the 3--10\% distance band.

The comparison requires measuring humans and AI on the same scale. Human measurement alone yields balanced accuracy of 0.28, and an absolute AI benchmark distinguishes economies only far from the competence frontiers. When the two assessments use common tasks, their joint performance approaches that of the relative benchmark (Table~\ref{tab:completa}). With monetary data, however, human measurement adds relatively little to market data: accuracy rises from 0.71 to 0.77 for set (iii), whereas adding the relative benchmark to set (i) raises it from 0.56 to 0.76. Proposition~C explains the difference. Monetary data do not identify the level of AI competence, and even a measured average human cannot locate the economy relative to the threshold unless AI is on the same scale.

Table~\ref{tab:acierto} gives the percentage of economies of each regime that are classified in their regime. Market data and benchmarks complement each other: the former recognize coordination, the latter recognize competence.

\begin{table}[!htbp]
\centering
\small
\caption{Percentage of economies in each regime correctly classified at 5\% measurement error. The final column reports the percentage of ASI economies erroneously classified as supercompetent.}
\label{tab:acierto}
\setlength{\tabcolsep}{3.5pt}
\begin{tabular}{@{}l ccccc c c@{}}
\toprule
& & & & & & Balanced & ASI as \\
Set & Pre-AGI & Min.\ AGI & Supercomp. & Supercoop. & ASI & accuracy & supercomp. \\
\midrule
Official & 83 & 18 & 87 & 54 & 0 & 0.48 & 96 \\
(i) Current market data & 84 & 23 & 72 & 60 & 42 & 0.56 & 47 \\
(ii) + count & 85 & 44 & 80 & 79 & 35 & 0.65 & 42 \\
(iii) + price & 87 & 54 & 78 & 83 & 52 & 0.71 & 33 \\
Relative benchmark & 74 & 94 & 98 & 0 & 0 & 0.53 & 98 \\
Official + rel. benchmark & 80 & 75 & 97 & 68 & 2 & 0.64 & 96 \\
(i) + rel. benchmark & 84 & 71 & 84 & 91 & 48 & 0.76 & 51 \\
(iii) + human measurement & 90 & 71 & 82 & 83 & 57 & 0.77 & 35 \\
\bottomrule
\end{tabular}
\end{table}

Four conclusions follow from the table. First, the relative benchmark alone recognizes 94--98\% of minimal AGI and supercompetent economies, but none with supercoordination: it classifies supercooperative economies as pre-AGI or minimal AGI, and ASI economies as supercompetent. Second, minimal AGI is the regime that depends most on the comparison with humans: with market data it is recognized in 18--54\% of cases, and with the relative benchmark in 71--94\%. Third, ASI is the hardest regime: even with market data and the relative benchmark it is recognized in 48\% of cases, and half of ASI economies are confused with supercompetent ones, because with displaced humans the coordination signal weakens. Fourth, the official set never recognizes ASI: 96\% of ASI economies are classified as supercompetent. The reason is that the official set captures adoption and AI's weight in cost, which are high in both a supercompetent and an ASI economy, but not the scale of AI within firms, which is what distinguishes the two. A statistic that looks only at adoption would see an AI superior to humans without noticing that it has also broken the Coasean ceiling and concentrates production in a few firms.

\subsection{Markets with Distinct Task Sets}\label{sec:sim_mercados}

Simulation scenario~\#11 has three tasks and two niches (Appendix~\ref{ap:sim}). The first niche uses tasks 1 and 2, the second uses tasks 2 and 3, and the deep market uses all three. AI competence varies by task. There are three specialists, each strong at one task, and coordinators. We solved 1,536 economies, with no solver failures.

The relations in Proposition~(K1) hold in every case: no economy has one niche with supercoordination and another without it, and no supercompetent or ASI economy has a niche that is not. In 15.4\% of economies the two niches are in different regimes, and in 16.1\% some niche is in a regime different from that of the economy; the second share includes the first, because if the two niches differ, at least one differs from the economy's regime. The most frequent combinations are supercompetent with minimal AGI (80 economies), minimal AGI with pre-AGI (81), pre-AGI with supercompetent (38), and supercooperative with ASI (38). In pre-AGI economies, 7.9\% of niches are already in another regime: 43 in minimal AGI and 37 supercompetent. These combinations confirm that the markets of an economy differ only in competence: since coordination is common, a supercooperative niche never coexists with a supercompetent one. They also show that the aggregate regime can hide transformed markets, precisely those that use the tasks in which AI is strongest.

The scenario illustrates part~(4) of Proposition~M. In the 156 economies that are not supercompetent but have some niche in which AI outperforms the best human at all of its tasks, one third of the markets are transformed. In half of these economies there is no human employment left in any market; in the other half, the average share of employment in the transformed markets is 8.9\%, and in 77\% of them it is zero, because AI has displaced humans from those markets. Measured with $\Gamma$, the economy looks almost intact, or the indicator cannot even be computed because no human employment is left; measured with $\Gamma^L$, one third of its markets have changed regime (Section~\ref{sec:trayectorias}).

\begin{table}[!htbp]
\centering
\small
\caption{Regime identification in scenario~\#11 (3,072 niche markets). Entries are the percentage of niches in each regime for which that regime can be declared at 95\% reliability, using own-market indicators, own-market benchmarks, or both. The benchmarks compare AI with the best human on the niche's tasks, AI with the average human, and coordination.}
\label{tab:nichos}
\setlength{\tabcolsep}{4pt}
\begin{tabular}{@{}l l ccccc@{}}
\toprule
Error & Indicators & Pre-AGI & Min.\ AGI & Supercomp. & Supercoop. & ASI \\
\midrule
5\% & Niche market data & 65 & 9 & 58 & 90 & 53 \\
 & Niche benchmarks & 78 & 46 & 87 & 43 & 27 \\
 & Market and benchmarks & 93 & 84 & 97 & 99 & 94 \\
\addlinespace
2\% & Niche market data & 66 & 8 & 54 & 88 & 55 \\
 & Niche benchmarks & 94 & 78 & 96 & 86 & 85 \\
 & Market and benchmarks & 97 & 94 & 99 & 99 & 94 \\
\bottomrule
\end{tabular}
\end{table}

Table~\ref{tab:nichos} shows that each niche's regime is identifiable from its own indicators, as Proposition~K4 predicts. With the niche's market data and benchmarks, regimes can be declared for 84\% to 99\% of niches at 95\% reliability, even with 5\% measurement error. Within a single structural scenario, market data are fairly informative except for minimal AGI, which is declared for 8--9\% of niches. This regime is defined by the average human, which market data do not reveal.

%======================================================================
\section{The Human Baseline Paradox}\label{sec:paradoja}
%======================================================================

Imagine a race in which the runner's speed, endurance, and split times are measured precisely, but nobody has measured where the finish line is. However precise the timing, it cannot establish whether the runner has finished. This is the situation of artificial intelligence today. The runner is AI, and it is measured ever more and ever better: laboratories publish benchmarks and rankings, public agencies such as the U.S. CAISI evaluate models with confidence intervals \citep{CAISI2026}, the OECD rates AI capabilities on five-level scales \citep{OECD2025ai}, and statistical offices survey firms about AI use \citep{Eurostat2025ai,Census2026btos}. The finish line, by contrast, is set by humans: AI reaches minimal AGI when it matches the average human, and it is supercompetent when it outperforms the best human at every task. Yet humans are rarely measured on the tasks used to evaluate AI. A few studies compare models with professionals or volunteers, but none uses a representative sample of a country's population (Section~\ref{sec:benchmarks}). We call this situation the \emph{human baseline paradox}: measurement effort concentrates on the runner, whereas knowing whether the runner has finished requires locating the finish line, that is, measuring ourselves. The finish line is what AI evaluation calls a benchmark's \emph{human baseline}, and the frameworks that measure progress toward AGI are defined relative to it: IKL's regimes, relative to the average and the best human, and the levels of AGI of \citet{Morris2024}, by percentiles of skilled adults. The paradox lies not in these frameworks but in what they imply for measurement: if progress is defined relative to humans, it is humans who must be measured.

Two features make this more than a gap in the statistics. First, once firms adopt AI, markets already reveal much of its capability. Output per copy, AI prices, and the size of adopting firms inform aggregate AI competence and, in large markets or when scale elasticity is observed, coordination. An additional measure of AI alone then adds relatively little. Markets do not reveal the distribution of skills across people that determines the average- and best-human baselines. Second, matching or surpassing humans is the milestone most often discussed, yet it is precisely the comparison that market data do not identify, and the benchmarks intended to detect it concentrate on the side that markets already measure. Much is measured, but in the wrong place.

The paradox has a second side, which affects the measurement of AI itself. Benchmarks concentrate on domains where AI already outperforms the population by a wide margin, such as programming and mathematics. \citet{Wang2026agents} map 72,342 tasks from 43 agent benchmarks onto the 1,016 occupations of the U.S. labor market and find that benchmark development centers on programming, far from the domains that account for most employment and economic value. The competence frontiers, however, are decided not by those tasks but by the tasks on which AI is furthest from humans. At the average-human frontier, the IKL aggregator penalizes dispersion (Section~\ref{sec:marco}), so AI's aggregate competence is driven mainly by its weakest tasks, and a further improvement in programming barely moves it. At the best-human frontier, the condition is to outperform the best human at every task, so it is decided, by definition, by the last task still outstanding, which is AI's weakest point. A statistical argument adds to this: a measurement is informative about the regime only when it can change the decision, which happens only near the threshold, so a benchmark on which AI is already far above the population carries no information about the regime, however precise it is. What is informative is to measure where AI is close to or below humans: physical tasks, social tasks, and long, judgment-based tasks, such as the complete projects of the Remote Labor Index (RLI) \citep{Mazeika2025rli}. On the AI side as well, then, measurement effort concentrates where it is least needed.

This concentration has an explanation. Programming and mathematics are verifiable domains: a unit test or an exact answer establishes, without human intervention, whether a task has been done correctly. This makes evaluation cheap and allows the same checks to serve as rewards in training, through reinforcement learning with verifiable rewards (RLVR) \citep{Lambert2024tulu}. This is the technique used to train DeepSeek-R1, whose rewards check by rule the final answer to mathematical problems with deterministic results and run code against a battery of tests \citep{Guo2025deepseek}. Such benchmarks are useful for monitoring training, but their value as regime indicators is small, for two reasons. They measure domains in which AI already outperforms the population, and they measure the very thing that was optimized, so an improvement on them says little about tasks for which the model was not trained \citep{Raji2021}. If the interest lies in the effect of AI on firms, employment, and wages, measurement must shift toward domains that carry economic weight and in which AI is furthest from humans or has not been specifically trained: team coordination, care for people, negotiation, management, physical tasks, and long projects whose quality cannot be checked automatically. It is there that the crossing of the average-human frontier is decided, and it is there that laboratories and statistical offices should concentrate their evaluation effort.

The race metaphor needs one qualification. The track has a single painted line that everyone can see: the coordination frontier, $z_M=1$, which does not depend on human capabilities and which the market reveals through concentration and AI prices (Proposition~A). The other lines, the competence frontiers, are drawn by humans, and they are not in the same place in every country. Because the reference is each country's population, the average-human finish line is closer where mean skills are lower (Section~\ref{sec:finlandia}). The same runner, running equally fast everywhere, may have finished in one country and not in another.

The following corollary combines the results of Section~\ref{sec:teoria} that establish the paradox.

\begin{corP}
In the IKL model: (a) before adoption, if the supporting prices without AI are unique, market data do not identify the AI profile (Proposition~B$''$); (b) after adoption, when AI-only firms are active and their scale elasticity (or a reason to set it to one) and $\phi$ are also known, market data identify aggregate AI competence and coordination (Lemma~D1 in Appendix~\ref{ap:sec:D} and Proposition~A), but neither the task-level AI profile nor the human baseline that sets the competence frontiers (Theorem~B); and (c) once humans have been displaced, market data do not identify whether AI outperforms them either (Propositions~B$'$ and~C). AI-only benchmarks are indispensable only in case (a), or to determine whether an AI that is uneven across tasks outperforms the best human at every task: two AI systems with the same aggregate competence and the same coordination can be in different regimes (Remark~\ref{ap:rem:Cuneq}). What no market data provide is the measurement of humans.
\end{corP}

The corollary distinguishes three stages of the race. Before AI is adopted, the runner has not yet entered the track. If renting AI costs more than it contributes, no firm uses it, and market data contain no information about it: two economies with very different AI systems, neither of them adopted, are indistinguishable. This is the only stage at which an AI-only benchmark is indispensable, because there is no other way to learn what the AI is like.

Once firms adopt AI, measuring scale elasticity alongside the market outcomes can identify aggregate AI competence and coordination. Theorem~B shows what the data still miss. Consider two countries with equal numbers of programmers and writers, differing only in how skills are distributed, and AI that is equally competent at programming and writing. In one country, specialists excel at one task and perform poorly at the other. In the second, skills are more balanced. Firms in both countries combine programmers and writers, and the teams have identical mean competencies. In a shared equilibrium they produce the same output, pay the same wages, and charge the same prices. Even a statistical office with complete firm-level data could not distinguish the countries. Yet the first has lower average-human competence, because highly specialized individuals perform poorly on their own, and higher best-human competence. With the same AI, the first may have crossed the minimal AGI threshold while the second has yet to do so. Observing the difference requires measuring people directly.

Once firms displace people, market outcomes reveal still less about the human baseline. Firms substitute AI for workers when doing so lowers costs, which depend on wages, AI prices, and coordination. Even relatively weak AI can displace workers if it is cheap. When humans leave the market, a population with experts who outperform AI can generate the same data as one without such experts. Displacement establishes a cost advantage in the market and leaves relative competence undetermined.

Across the three cases, market evidence can be informative about AI capabilities while remaining silent on whether they surpass human capabilities. Establishing that comparison requires assessing AI and humans on the same tasks. We now quantify what each source of information contributes.

\subsection{The Contribution of Each Source of Information}\label{sec:cada_lado}

Table~\ref{tab:paradoja} puts numbers on the paradox. It reproduces the exercise that a statistical office would carry out to find out what it is missing: it starts from all the market data available in the simulation and adds, in this order, human measurement, an absolute AI benchmark administered on the same tasks as the human measurement, and the remaining benchmarks. Because market data can come from official statistics and be measured more precisely than benchmarks, the table considers three scenarios: the same 5\% error for everything, and market data with 2\% or 1\% error combined with benchmarks at 5\%. Each cell is a gray zone, the distance to the frontier beyond which the regime is declared with 95\% reliability; ``no'' means that the regime is not declared at any distance.

\begin{table}[!htbp]
\centering
\small
\caption{Quantifying the human baseline paradox. Gray zone by regime (Section~\ref{sec:criterio}), available indicators, and measurement error in market data and benchmarks. ``No'' indicates that the regime cannot be declared with 95\% reliability for 90\% of its economies at any distance.}
\label{tab:paradoja}
\setlength{\tabcolsep}{4pt}
\begin{tabular}{@{}l l ccccc@{}}
\toprule
Error & & & & & & \\
(mark./bench.) & Indicators & Pre-AGI & Min.\ AGI & Supercomp. & Supercoop. & ASI \\
\midrule
5\% / 5\% & Market only & 0.240 & no & no & no & no \\
 & + human measurement & 0.030 & no & 0.145 & no & no \\
 & + absolute benchmark & 0 & 0.160 & 0.030 & 0.085 & no \\
 & All except coordination & 0 & 0.070 & 0.015 & 0.060 & no \\
 & Everything & 0 & 0.030 & 0 & 0.015 & 0.060 \\
\addlinespace
2\% / 5\% & Market only & 0.240 & no & no & no & no \\
 & + human measurement & 0.025 & no & 0.075 & no & no \\
 & + absolute benchmark & 0 & no & 0 & 0.015 & no \\
 & All except coordination & 0 & 0.055 & 0 & 0.010 & 0.090 \\
 & Everything & 0 & 0.025 & 0 & 0.005 & 0.035 \\
\addlinespace
1\% / 5\% & Market only & 0.240 & no & no & no & no \\
 & + human measurement & 0.020 & no & 0.055 & no & no \\
 & + absolute benchmark & 0 & 0.085 & 0 & 0 & 0.090 \\
 & All except coordination & 0 & 0.045 & 0 & 0 & 0.030 \\
 & Everything & 0 & 0.025 & 0 & 0 & 0.015 \\
\bottomrule
\end{tabular}
\end{table}

The table yields four conclusions. First, with market data alone, no regime other than pre-AGI is declared, however precise the data. With all market indicators, including the agent count, the AI price, and scale elasticity, only pre-AGI is declared, with a gray zone of 24\%, and the figure does not change when the error falls from 5\% to 1\%. This is the most important row of the table, because it rules out the most tempting way out, which would be to improve the market statistics that already exist: a fivefold increase in their precision does not move the figure by a single hundredth. This is Theorem~B in practice. What is missing is not precision but the human baseline.

Second, measuring humans is necessary but not sufficient. With human measurement, pre-AGI is declared from a distance of 2\% or 3\%, and the supercompetent regime becomes identifiable, but minimal AGI, the supercooperative regime, and ASI remain unidentified. Knowing where the finish line is helps little if the runner is measured with a different tape: with monetary data, the level of AI is not identified (Proposition~C), and knowing the average human without knowing AI on the same scale does not reveal on which side of the line AI stands.

Third, once AI and humans are measured with the same test, precise market data do the rest. With an absolute AI benchmark on the same tasks and market data with 1\% error, all five regimes are identified, with gray zones of at most 9\%, without a coordination benchmark and without a joint experiment on AI and humans: the comparison with humans remains, but it is computed from the two measurements, and coordination is inferred from the market (Proposition~A). This is the most encouraging result in the table, because it dispenses with the two most debated benchmarks: the coordination benchmark, which nobody currently knows how to produce as official statistics, and the joint experiment on models and people. With market data at 2\% or 5\%, by contrast, minimal AGI or ASI is lost.

Fourth, the coordination benchmark substitutes for market precision. With everything except coordination, ASI is identified with market data at 1\% or 2\% (gray zones of 0.03 and 0.09) but not at 5\%; with the coordination benchmark, ASI is identified in all three scenarios. The reason is that coordination can be learned in two ways: by measuring it with a scaling experiment, or by inferring it from concentration and the AI price, which with an error of 1\% or 2\% already separate the economies on either side of the coordination frontier. The two routes are substitutes, and which one is preferable depends on which is cheaper to measure precisely.

Read down the columns, the table says the same thing in another way. In each column, the large jumps occur when human measurement and the benchmark administered with the same test are added; improving the precision of market data barely changes anything until human measurement is present, and only then does it begin to matter. The value of precise market data is therefore conditional: it appears once the finish line has been measured.

The scenario with market-specific task sets shows the same pattern market by market (Table~\ref{tab:nichos}). With the niche's own market indicators, the supercooperative regime is declared in almost 90\% of niches, and minimal AGI in only 8--9\%. The contrast is the paradox in miniature: the supercooperative regime depends on the line painted on the track, the coordination frontier, which the market sees; minimal AGI depends on the average-human finish line, which the market does not see.

\label{sec:parece}Far from the frontiers, market data appear to see competence: with currently available data, the overall AUC of the average-human and best-human frontiers ranges from 0.86 to 0.97 (Table~\ref{tab:fronteras}). This accuracy comes from the design assumptions about human populations, not from the data. Theorem~B yields pairs of economies with the same market data and different regimes even when the distance to the thresholds is large: in the 250 pairs used for Proposition~R, the thresholds of the two populations differ by a factor of at least 1.5, and AI lies at their logarithmic midpoint, more than 20\% from each threshold. Without measuring humans, any statement about competence is only as good as the assumptions made about them. The mechanism is as follows. The simulation generates human populations within a particular family, and within that family some market features are correlated with the position of AI relative to the thresholds; the classifier learns this correlation and exploits it. But the correlation is a property of the chosen family, not of the market: another way of generating populations could weaken or reverse it, and the pairs of Theorem~B show that there are economies in which it does not exist. High accuracy far from the frontiers is therefore evidence not that the market sees competence, but that the design makes it predictable.

\subsection{Scope, Mechanisms, and Implications}\label{sec:no_dice}

The paradox lends itself to two misunderstandings that should be ruled out. The first is that AI benchmarks are superfluous. They are not. Before adoption they are the only source of information about AI, and when AI is uneven across tasks they are needed to know whether it outperforms the best human at every task. Moreover, comparing AI with humans requires measuring AI with the same test as humans, so an AI benchmark remains half of the measurement. What adds little, once AI has been adopted, is measuring it on tests that are never administered to people.

The second misunderstanding is that market data are useless. They are very useful for what they can see: the coordination frontier, which heralds large, concentrated AI firms, and the pace of adoption, which indicates when measurement is needed. What the paradox asserts is more precise: the missing piece is on the human side, and no market data, however good, can replace it.

\label{sec:por_que}The paradox is not an oversight but a result of how measurement is organized. AI capability is measured by those who develop or oversee AI, with tests designed to compare models with one another, which are renewed frequently because they saturate quickly \citep{Ott2022} and which are rarely administered to people. Human skills are measured by education statistics, through surveys such as PIAAC, whose first cycle took place in 2011--2012 and its second in 2022--2023, and which assess general skills on their own scales rather than the tasks used to evaluate AI \citep{OECD2024piaac}. The two measurements live in different institutions, with different calendars and scales, and nobody is responsible for putting them on a common scale. The OECD has come closest by asking experts to judge which PIAAC items AI would solve \citep{OECD2023race}, but an expert judgment is not a measurement of AI with the same test. The result is a race in which the stopwatch is held by one institution and the tape that measures the finish line by another, and nobody has put the two side by side.

\label{sec:implica}The paradox has three practical consequences. First, human measurement cannot be replaced by any market data and should be carried out with the same rigor and frequency as AI measurement. Second, once AI has been adopted, the most debated benchmarks, the coordination benchmark and joint experiments on AI and humans, can be replaced by precise market statistics and an absolute AI benchmark administered with the same test as humans: the comparison with humans does not disappear but is computed from two separate measurements. Third, before adoption, or when AI is uneven across tasks, AI benchmarks remain indispensable. None of the three is what is mostly done today.

The human baseline paradox fits, in sum, in a sentence: to know if the AI has reached us, we must measure ourselves.

%======================================================================
\section{Current Benchmarks and Measures}\label{sec:benchmarks}
%======================================================================

The human baseline paradox can be checked against what is measured today. This section reviews current measurements of AI and of humans and maps them to the families in Table~\ref{tab:familias}: those that measure AI alone, which correspond to the absolute benchmark; those that measure humans alone, which correspond to human measurement; those that measure AI and humans with the same test, which correspond to the relative benchmarks; those that measure coordination among AI systems; and those that measure mixed teams of humans and AI, which fall outside the definition of the regimes but indicate whether the mechanism behind IKL's mosaic intelligence, the combination of complementary skill profiles, extends to such teams. The section ends with what IKL themselves say about current benchmarks. Table~\ref{tab:benchmarks} summarizes the review.

\subsection{AI-Only Assessments}\label{sec:bench_ia}

Most measurement concentrates on AI alone, and its recent history is a succession of tests that become exhausted. MMLU, a battery of exam questions on 57 subjects, was for years the reference measure of models' general knowledge \citep{Hendrycks2021}. It soon ceased to discriminate: after GPT-4 reached 86.4\% in March 2023 there was hardly any progress, and frontier models of mid-2024 clustered between 86\% and 87\% \citep{Wang2024mmlupro}. Its successors, MMLU-Pro, with more answer choices and harder questions \citep{Wang2024mmlupro}, and Humanity's Last Exam, with about 2,500 expert-level questions \citep{Phan2025hle}, were designed to restore headroom. The same has happened in programming. SWE-bench assesses whether a model resolves real issues from code repositories \citep{Jimenez2024swebench}; its curated version, SWE-bench Verified, with 500 problems, became the headline figure of every model release until February 2026, when OpenAI stopped reporting it because the test was contaminated and some of its tests rejected correct solutions \citep{OpenAI2026swe}. The recommendation was to move to SWE-Bench Pro, with 1,865 problems from 41 repositories \citep{Deng2025swepro}. At the same time, indices have appeared that aggregate several tests into a single figure, such as the Artificial Analysis index, whose version 5.0.1 combines nine evaluations in four equally weighted blocks: knowledge work, programming, science, and general knowledge \citep{AA2026index}.

For the regimes of this paper, these tests are absolute benchmarks, and they have two limitations. First, their scale is not stable: each test lasts a few years before it saturates or becomes contaminated \citep{Ott2022}, and aggregate indices change composition between versions, so a time series of AI capability requires splicing different scales. Second, and more fundamentally, almost none is administered to people. A score of 60 on an aggregate index does not say whether AI is above or below the average human, because nobody has measured the average human on that test. By Proposition~C, such a score is useful for the regimes only if it is combined with human measurement on the same tasks, and once AI has been adopted it adds little to what the market already reveals (Section~\ref{sec:paradoja}).

\subsection{Human Assessments and Comparisons with AI}\label{sec:bench_humanos}

On the human side, the reference measurement is PIAAC, which assesses the population aged 16 to 65 in literacy, numeracy, and problem solving \citep{OECD2024piaac}: a representative sample of the working-age population, with well-constructed scales, which is exactly what the average human requires. PISA, which assesses 15-year-old students \citep{OECD2023pisa}, does not cover that population, although it anticipates how the reference will change as those cohorts reach working age. But PIAAC measures general skills on its own scales rather than the tasks used to evaluate AI, does not identify the best human at each task, and does not measure the coordination of human teams. In the notation of this paper, it provides a version of the average human $\Lb$, but neither $b_d$ nor $\Zb$, and not on the AI scale.

\label{sec:bench_relativos}Tests that administer the same tasks to AI and to people are the closest to the relative benchmarks, and also the scarcest. GDPval compares models with experienced professionals on tasks from 44 occupations \citep{GDPval2025}; according to IKL's reading, frontier models match or outperform these professionals on 48--71\% of well-specified tasks. ARC-AGI-2 is a battery of abstract reasoning problems tested on about 400 people across more than 1,400 tasks, so that each task has a measured human baseline \citep{Chollet2025arc2}. The OECD has taken an intermediate step by asking experts to judge which PIAAC items AI would solve \citep{OECD2023race}, but an expert judgment is not a measurement with the same test. These tests have the right structure, the same tasks for AI and for people, but their human samples are not representative of any country's population: they consist of selected professionals or volunteers. GDPval comes close to the best-human reference; none provides the average human of a population, which is what separates pre-AGI from minimal AGI.

\subsection{Coordination Among AI Systems}\label{sec:bench_coord}

The measurement of coordination is very recent and is growing fast. MultiAgentBench evaluates teams of agents in collaborative and competitive scenarios, with milestone-based indicators and different organizational structures: star, chain, tree, or graph \citep{Zhu2025multiagentbench}. CooperBench has two coding agents work in parallel on the same codebase and compares their success with that of a single agent performing both tasks: the best models reach about 25\% success in pairs, clearly below the single agent, and coordination failures are split among wrong expectations about the partner, unfulfilled commitments, and communication problems \citep{Khatua2026cooperbench}. Alem evaluates teams of three agents in long-horizon open worlds and, like IKL, separates individual competence from coordination, with a score for each; among its results, high individual competence does not guarantee good coordination, and removing communication between agents is what reduces coordination the most \citep{Tessera2026alem}. AgentWorld measures collaboration among several agents with asymmetric roles in long-horizon tasks, with a causal measure of how much collaboration contributes to the outcome \citep{Shu2026agentworld}. ClawArena-Team evaluates a model that leads a team of subagents, delegates work to them, and manages their permissions; none of the models evaluated exceeds 50\% accuracy in granting permissions \citep{Xiong2026clawarena}. The Collaborative Intelligence benchmark measures a model's ability to work as a teammate separately from its individual capability, with 240 scenarios in eight dimensions \citep{Wu2026collab}.

The results point in the same direction. Self-organizing AI teams perform up to 41.1\% worse than their best member, because they tend to average the opinions of the expert and of the other members instead of following the expert, and this tendency grows with team size \citep{Pappu2026}. Multi-agent systems fail on 41--87\% of the workflows evaluated \citep{Cemri2025}, and, according to the estimates collected by IKL, the output of a team of agents grows less than proportionally with team size, with an exponent between 0.48 and 0.68 \citep{Ord2026,Kim2025scaling}. In the language of this paper, the available evidence places AI coordination below one: still far from the supercooperative frontier.

None of these benchmarks, however, is the scaling experiment that identifies $z_M$ (Coordination Benchmark Lemma, Section~\ref{sec:restaura}). Most fix team size at two or three agents, or vary roles and organizational structure; estimating $z_M$ requires varying the number of identical copies of the same model, holding compute per copy fixed, for at least three sizes, and measuring output per member. And none applies the same protocol to human teams, which is what yields the mean human coordination $\Zb$ required by minimal AGI.

\subsection{Mixed Human--AI Teams}\label{sec:bench_mixtos}

A final group of studies examines teams that combine humans and AI. IKL use the term mosaic intelligence for the gains human teams obtain by combining complementary skill profiles. These studies indicate whether such gains also arise in mixed human--AI teams. In CentaurEval, formerly HAI-Eval, 45 programmers tackle problems designed to require input from both humans and AI. Models solve 0.67\% alone, humans solve 18.89\% alone, and mixed teams solve 31.11\% \citep{Luo2025centaur}. In Co-Overcooked, 40 participants play in teams of four with different mixes of humans and agents. Performance is nonmonotonic in the AI share. Teams of three humans and one AI, or one human and three AIs, underperform all-AI teams. Two-human, two-AI teams outperform them \citep{Kim2026overcooked}. In a question-answering tournament with 23 human experts and 16 agents, mixed teams outperform both humans and AI working separately, although humans delegate less effectively than they could \citep{Gor2026wheel}. Other studies examine how humans and AI establish common ground \citep{Poelitz2026} or use data from 667 participants to distinguish individual ability from the ability to collaborate with AI. They find that the two abilities differ \citep{Riedl2026}. Syntheses are more cautious. A meta-analysis of 106 experiments finds that human--AI teams perform worse on average than the better of humans and AI alone \citep{Vaccaro2024}. Its automatically updated version, covering 1,955 effects from 420 studies, confirms that teams outperform humans alone but fall short of the better standalone performer \citep{Vaccaro2026auto}.

These studies illustrate IKL's mechanism---team composition and coordination matter as much as the competence of each member---and measure what, in the model, is the output of a mixed firm. But they do not provide a population's human baseline: their participants are volunteers or experts, and what they measure is the team's output, not the position of AI relative to the average or the best human.

\subsection{IKL on Benchmarks}\label{sec:bench_ikl}

IKL themselves devote the final part of their paper to measurement, and their diagnosis essentially coincides with ours. Benchmarks, they write, mainly track individual competence on tasks, which can be a poor signal of economic transformation, because it does not capture how capabilities combine and scale within organizations. It can mislead about the present, because firms are made up of complementary humans, and a model can outperform each individual on average and still lose the market. And it can mislead about the future, because an economy near a tipping point can be reorganized by an improvement in coordination too small to show up in any benchmark. Their clearest example is the coordinator: judged by any individual benchmark, the coordinator is the weakest worker in the economy, because he or she does not excel at any task, and yet, by improving team coordination, makes all specialists more productive and earns almost ten times the reservation wage.

IKL propose collecting four types of data: benchmarks that measure how output grows with the number of identical AI copies, holding compute per copy fixed, alongside individual competence; firm-level data on total scale, counting workers and rented AI instances; spending on staff relative to spending on AI; and the distribution of firms among AI-only, AI-native, and other firms, together with panels linking firms and workers. Our results make it possible to rank these proposals. The scaling benchmark they call for is the scaling experiment of the Coordination Benchmark Lemma (Section~\ref{sec:restaura}), and the simulation confirms that it is the measurement that adds the most value (Section~\ref{sec:minimos}). Total firm scale is the agents family, which turns out to be the best market substitute for that experiment (Section~\ref{sec:receta}). Staff spending relative to AI spending, by contrast, only helps to recognize pre-AGI, and the distribution of firms, which by Proposition~A reflects the coordination frontier, appears in the search only as an interchangeable member of pre-AGI sets. What IKL's list does not include is measuring the human population on the tasks used to evaluate AI. This is the piece that, by Theorem~B, no market data can replace, and the one that turns their framework into the human baseline paradox.

\begin{table}[!htbp]
\centering
\caption{What is measured today, sorted according to the indicator families of this study (Table~\ref{tab:familias}).}
\label{tab:benchmarks}
\footnotesize
\setlength{\tabcolsep}{3pt}
\begin{tabularx}{\linewidth}{@{}>{\raggedright\arraybackslash}p{2.3cm} >{\raggedright\arraybackslash}X >{\raggedright\arraybackslash}p{2.3cm} >{\raggedright\arraybackslash}X@{}}
\toprule
What is measured & Examples & Family in this paper & What is missing for the regimes \\
\midrule
AI-only assessments & MMLU, MMLU-Pro, Humanity's Last Exam, SWE-bench and its versions, Artificial Analysis Index & Absolute benchmark (B.4) & A stable scale over time and the same test applied to people \\
Humans on their own & PISA, PIAAC & Human measurement (B.5) & The tasks used to evaluate AI, the best human by task, and the coordination of human teams \\
AI and humans with the same test & GDPval, ARC-AGI-2 & Relative benchmarks (B.1)--(B.2)& A human sample representative of each country's population \\
Coordination between AI systems & MultiAgentBench, CooperBench, Alem, AgentWorld, ClawArena-Team, Collaborative Intelligence & Coordination (B.3) & Vary the number of identical copies over at least three sizes and apply the same protocol to human teams\\
Mixed human--AI teams & CentaurEval, Co-Overcooked, question tournaments, common ground, human-AI synergy and meta-analysis & None: they measure team output & A population's human baseline \\
\bottomrule
\end{tabularx}
\end{table}

This review is the human baseline paradox seen in the literature. AI is measured extensively, with tests that are renewed as soon as they are exhausted; coordination is beginning to be measured, but rarely with the scaling design that identifies it; mixed teams are increasingly studied, but by measuring their output rather than the human baseline; and the human population is measured well, but on other tasks and on other scales. None of the existing measurements places AI relative to a country's average human with the same test, which is what separates pre-AGI from minimal AGI.

%======================================================================
\section{Empirical Application: What Can a Country Infer Today?}\label{sec:espana}
%======================================================================

This section applies the framework to the information available today. Spain serves as a detailed case: what is measured, what can be asserted, and what is missing. Three other cases, each illuminating a different aspect, are then compared: the United States, which has the most frequent market data and for which, although its regime cannot be identified either, we attempt a provisional classification using proxy indicators; Finland, whose population has higher skills; and the OECD, which could produce the missing piece for all countries. The conclusions apply to any government, central bank, or institution that wishes to track the AI regime of its economy.

\subsection{Spain: Current Measures}\label{sec:espana_hoy}

What Spain's National Statistics Institute (INE) measures today is not enough to place Spain in a regime. It measures AI adoption and labor costs well, but not the scale of AI within firms or AI's capability relative to humans. In the simulation, the official set of Table~\ref{tab:conjuntos}, built with the variables and aggregation that this statistical office publishes today, yields a balanced accuracy of 0.48 and never recognizes ASI. This case study does not say which regime Spain is in: it says what would be needed to know it and what can already be asserted about pre-AGI versus minimal AGI (Section~\ref{sec:preagi}).

Regarding adoption, the Survey on the Use of Information and Communication Technologies (ICT) and Electronic Commerce in Enterprises (ETICCE), harmonized by Eurostat under Regulation (EU) 2019/2152 \citeyearpar{Reg2019_2152}, estimates that 33.6\% of firms with 10 or more employees and 21.4\% of those with fewer than 10 used AI in the first quarter of 2026 \citep{INE2026eticce}. The release was published on 22 October 2026, seven months after the reference quarter. The figure is not strictly comparable with the 21.1\% of the previous edition \citep{INE2025eticce}, because the survey moves to CNAE-2025 and extends its coverage.

For AI's weight in cost, the 2024 ETICCE estimates spending of 308 million euros on AI systems in firms with 10 or more employees \citep{INE71042}. The 2024 Structural Business Statistics report personnel costs of 107,264 million euros in industry, 41,871 million in construction, and 250,388 million in nonfinancial services excluding trade \citep{INE2026eeeC,INE2026eeeI,INE2026eeeS}. The coverages do not match, but the order of magnitude is clear: spending on AI systems is on the order of 0.1\% of personnel costs, or less. The data exist by sector and size class, not firm by firm.

The human baseline comes from the Programme for the International Assessment of Adult Competencies (PIAAC), whose second cycle tested 5,871 adults in Spain in literacy, numeracy, and problem solving \citep{OECD2024piaac,MEFPD2024piaac}. It measures general skills on its own scale, not the tasks used to evaluate AI, nor the upper tail of the distribution, which is what defines the best human.

On AI capability, the OECD's AI Capability Indicators, in beta version, place AI on five-level scales for nine human abilities, based on research evidence \citep{OECD2025ai}. They compare AI with described human abilities, but they do not measure humans and AI with the same test. No official statistics count firms' AI agents (M.1), publish a price per unit of AI service (M.2), or measure the scale elasticity of AI-intensive firms (M.4).

\begin{table}[!htbp]
\centering
\small
\caption{What the theory requires and what official statistics in Spain measure today.}
\label{tab:espana}
\begin{tabularx}{\linewidth}{@{}>{\raggedright\arraybackslash}p{3.3cm} >{\raggedright\arraybackslash}p{2.7cm} >{\raggedright\arraybackslash}X >{\raggedright\arraybackslash}p{1.9cm}@{}}
\toprule
What is needed & Purpose & Current measurement & Sufficient? \\
\midrule
Use of AI by firm & Whether AI has been adopted (Prop.~B$''$) & ETICCE: 33.6\% (10 or more employees) and 21.4\% (fewer than 10), first quarter of 2026 & Only for adoption \\
AI weight in cost & Official set and (i) & Spending on AI systems (ETICCE) and personnel costs (Structural Business Statistics); on the order of 0.1\% & Only aggregate \\
AI-dominated firms and their size & Coordination (Prop.~A) & Unavailable & No \\
AI agents per firm & Set (ii); minimum sets for all regimes & Unavailable & No \\
Price per unit of AI service & Set (iii); pre-AGI and ASI & Unavailable & No \\
Scale elasticity & Lemma~D1; supercompetent & Unavailable & No \\
Human baseline by task & Theorem~B; Prop.~D & PIAAC: general skills, without the AI tasks or the upper tail & In part \\
Same test for humans and AI & Relative benchmark; all regimes & Not in official statistics; the OECD indicators do not measure both with the same test & No \\
Coordination scaling experiment & Coordination without the band of Prop.~A; indispensable in all five regimes & Unavailable & No \\
\bottomrule
\end{tabularx}
\end{table}

\subsection{Spain: Evidence by Regime}\label{sec:veredicto}

With these data, what can be said about Spain depends on the regime. That it is in pre-AGI, and not in another regime, can only be suggested. Adoption is broad, AI spending is minimal relative to labor costs, and there is no visible displacement, which is compatible with pre-AGI but also with minimal AGI, because displacement depends on costs and not on capability (Proposition~B$'$). Whether Spain is in minimal AGI or in the supercompetent regime cannot be determined, because both regimes require the human baseline on the same tasks as AI (B.5), and that baseline is not measured (Theorem~B). Nor can it be determined whether the economy is supercooperative or ASI, because these regimes require knowing the scale of AI within firms---AI-dominated firms (M.1), agent counts (M.2), concentration by AI intensity (M.3)---which is not measured either (Proposition~A).

The simulation quantifies this verdict. With the official set, minimal AGI is recognized in 18\% of cases and ASI in none: 96\% of ASI economies are classified as supercompetent (Table~\ref{tab:acierto}). Adding a relative benchmark with 5\% error to the official set raises balanced accuracy from 0.48 to 0.64, and adding it to firm-level market data raises it to 0.76.

The ranking of the missing measurements is therefore clear. First, measuring humans on the tasks on which AI is evaluated, including the upper tail of the distribution (B.5): this is the only thing that no market data can replace (Section~\ref{sec:paradoja}). Second, administering the same test to the AI systems that firms use, to obtain AI relative to the best human and relative to the average human (B.2 and B.1). Third, a scaling experiment on AI coordination (B.3), which is indispensable for all five regimes unless market data are measured with an error of about 1\%. Fourth, firm-level market data---agent counts (M.1), price per unit of AI service (M.2), concentration (M.3)---which narrow the gray zone and serve as a cross-check. And all of it with precision: with 2\% error in the benchmarks, the five regimes are identified with almost no gray zone; with 5\%, the supercooperative regime and ASI are not identified (Table~\ref{tab:curva}).

\subsection{Spain: Pre-AGI or Minimal AGI}\label{sec:preagi}

Evidence shows that AI does not outperform expert professionals on a substantial share of tasks \citep{GDPval2025}, and therefore, from the model's perspective, it cannot beat the best human at every task, and no evidence points to increasing returns at any scale. Under this working hypothesis, the relevant question for Spain is whether it is in pre-AGI or in minimal AGI. The framework of the study and the available data support five conclusions.

Fist, with INE market data, the frontier between these two regimes cannot be drawn. Theorem~B yields economies with the same market data on both sides of the average-human frontier. In the simulation, the official set recognizes minimal AGI in 18\% of cases, and near the frontier its AUC is 0.54 (Tables~\ref{tab:fronteras} and~\ref{tab:acierto}).

Second, market indicators do not discriminate between the two regimes either. Adoption is widespread, at 33.6\% of firms with 10 or more employees \citep{INE2026eticce}; AI spending is on the order of 0.1\% of personnel costs (Section~\ref{sec:espana_hoy}); and nearly 89\% of firms that use AI have not observed significant changes in their employment over the past three years \citep{Hess2026}. All of this is compatible with both regimes: displacement depends on costs and not on capability (Proposition~B$'$), and neither regime requires displacement.

Third, by contrast, Spain has already compiled the harder half of the measurement. The frontier between pre-AGI and minimal AGI depends on the average human, not the best human, and the average human is what PIAAC measures with a representative sample of the adult population. Spanish adults score on average 247 points in literacy, 250 in numeracy, and 241 in adaptive problem solving, below the OECD average in all three domains \citep{OECD2024piaac}. This is the measurement that, according to Section~\ref{sec:paradoja}, no market data can replace, and it also changes slowly (Section~\ref{sec:oportunidad}).

Fourth. Moreover, in literacy and numeracy the competence condition is probably met. According to the expert judgments collected by the OECD in 2021 on PIAAC items, AI could outperform 90\% of adults in literacy and between 57\% and 88\% in numeracy \citep{OECD2023race}. Because the reference is the national population, a lower mean means that the same AI crosses the threshold sooner: the regime is national even though AI is global. By Proposition~K, the plausible situation is one in which markets in minimal AGI, those intensive in literacy and numeracy tasks, coexist with markets in pre-AGI, those intensive in physical and social tasks, on which the OECD indicators place AI at levels 2 and 3 out of 5 \citep{OECD2025ai}.

Even so, fifth, it cannot be asserted that Spain is in minimal AGI, not even in those markets: i) the other half of the condition is missing: that AI coordination at least matches mean human coordination, which nobody measures; ii) the competence comparison is not a common test with known error but an expert judgment from 2021, whereas Table~\ref{tab:curva} requires an error of at most 2\% to declare minimal AGI near the frontier; iii) the regime of the economy uses all tasks, and for physical and social tasks there is no comparison with the Spanish population.

The practical relevance is concrete and inexpensive. Spain has the slow and indispensable measurement, PIAAC. It lacks two fast pieces: administering the PIAAC items, or an equivalent battery, to the AI systems that firms use today, with an error of at most 2\%; and a coordination scaling experiment with AI teams and human teams. With them, the frontier between pre-AGI and minimal AGI would be the first that a statistical office could publish, first for markets intensive in literacy and numeracy and then for the rest, as the task battery expands.

\subsection{United States}\label{sec:eeuu}

The United States has the most frequent market data on AI. Its Business Trends and Outlook Survey (BTOS) provides a representative picture of AI use in firms every two weeks, and a recent supplement breaks it down by business function and by worker task \citep{Census2026btos}. It is the model of timeliness proposed in Section~\ref{sec:oportunidad}. The question is whether, with such data, one can tell whether the economy is in pre-AGI or in minimal AGI. The results of this study answers that one cannot, and that the problem is not one of data quality or frequency but of principle.

First, Theorem~B already considers the most comprehensive market data imaginable (M.1--M.10): the entire industry, firm by firm, with prices and wages (Definition~\ref{def:obs}). No statistical office observes as much, and yet there are economies in pre-AGI and in minimal AGI with the same equilibrium. Second, more frequent observations do not help: if AI improves over time while the conditions of the theorem continue to hold, the two economies share the equilibrium in every period and therefore share the entire time series. A biweekly survey would observe two identical series. Third, measuring more precisely does not help either: with market data alone, minimal AGI is not declared with 95\% reliability even with 1\% error (Table~\ref{tab:paradoja}). Fourth, the only case in which the market compares AI with humans, that of Proposition~C2, gives AI's competence relative to that of the humans employed in the firms where they coexist with it, not relative to the population's average human; it requires counting AI agents, which the BTOS does not do, and it is lost when humans are displaced.

The United States also measures, separately, the two halves of the competence condition (B.4 and B.5). On the AI side, the Center for AI Standards and Innovation (CAISI) of the National Institute of Standards and Technology (NIST) evaluates frontier models with batteries of software engineering, reasoning, and mathematics benchmarks, with confidence intervals and with held-out, uncontaminated benchmarks \citep{CAISI2026}: this is the closest existing equivalent to the absolute benchmark with known error that this paper calls for. On the human side, the United States participates in PIAAC, where its adults score at the international average in literacy and below it in numeracy and problem solving \citep{NCES2024piaac}. The two assessments, however, use different tasks and scales, whereas by Proposition~C the regime depends on ratios on a common scale, such as $L_M/\Lb$: two excellent measurements on different scales do not yield that ratio, which is what Table~\ref{tab:paradoja} shows when human measurement and the absolute benchmark are combined on the same test. Applying CAISI's evaluation method to the PIAAC items, or its battery to a sample of adults, would give the United States the competence condition for the frontier between pre-AGI and minimal AGI with two elements it already has, compiled by two agencies independently. Coordination, which as far as we know nobody measures, would still be missing.

What U.S. market data contribute, therefore, is timeliness in tracking adoption and, if they came to measure the scale of AI within firms, the coordination frontier (Proposition~A). For the average-human frontier, the U.S. advantage over Spain lies not in market data but in already having both halves of the measurement; it still has to link them. That the United States cannot identify its regime today does not, however, prevent bounding it with the available information and explicit assumptions, which is what the next subsection does.

\subsection{United States: Provisional Classification Using Proxies}\label{sec:eeuu_proxies}

The previous subsection shows that the United States does not compile the indicators needed to identify its regime either: it lacks the human baseline on the tasks used to evaluate AI and a measure of its coordination, and without them Table~\ref{tab:central} does not allow most regimes to be identified. The question of which regime its economy is in arises nonetheless, and it is worth answering with the available information, provided that what is firm is separated from what is not. This subsection does so with data as of December 2026. For each condition of Definition~\ref{def:reg} and each family of Table~\ref{tab:familias}, we look for the best available approximate indicator, or \emph{proxy}: a measure that is not the model's indicator but has a known relationship with it. We then examine what it allows us to conclude. The result is not an identification but a provisional classification with three categories: what can be asserted or ruled out with margin, what is a hypothesis compatible with the indicators under explicit assumptions, and what remains unidentified.

The criterion is that of partial identification \citep{Manski2003}. Let $I$ be a model indicator, for example $\log(L_M/\Lb)$ (B.2), and let $P=I+\beta+\eps$ be a proxy with bias $\beta$ and error $\eps$ bounded by $|\eps|\le\bar\eps$. If the bias favors AI ($\beta\ge0$), then $I\le P+\bar\eps$, and the proxy can only establish that AI is below a threshold $c$, when $P+\bar\eps<c$. If the bias works against AI ($\beta\le0$), then $I\ge P-\bar\eps$, and the proxy can only establish that AI is above the threshold, when $P-\bar\eps>c$. A proxy whose bias has unknown sign supports neither statement unless the bias is bounded. In what follows, an inequality for a task or a group of tasks is taken as established when some proxy satisfies the corresponding condition, and as unidentified otherwise. Moving from tasks to regime conditions further requires assumptions about the aggregator $L$ and about which tasks each market uses, which are made explicit in each case: an inequality on one task suffices to rule out dominance on all tasks, but does not by itself determine the sign of $L_M-\Lb$. This is the logic of the gray zone in Section~\ref{sec:criterio}: coarse measurements suffice far from a frontier, and none suffices close to it.

The errors of the available proxies are, moreover, much larger than those in Table~\ref{tab:curva}. On ARC-AGI-3, the same model scores 98.6\% with one evaluation harness and 62.7\% with another \citep{Epoch2026arc3}. On the Remote Labor Index (RLI), an automated judge reported automation rates 2.3 to 2.9 times higher than human grading for the latest models, and results depend on the agent harness and on the budget of each run \citep{CAIS2026rli}. With errors of that size, and according to Table~\ref{tab:central}, conclusions are possible only far from the frontiers. Table~\ref{tab:eeuu} summarizes the proxies, the sign of their bias, and what each allows us to conclude, and the rest of the subsection discusses them condition by condition.

\begin{table}[!htbp]
\centering
\caption{United States: approximate indicators for each condition and family, with data as of December 2026. Bias: direction in which the proxy departs from the model indicator. ``With margin'': the partial-identification inequality holds even if the error is tens of percentage points.}
\label{tab:eeuu}
\footnotesize
\setlength{\tabcolsep}{3pt}
\renewcommand{\arraystretch}{1.12}
\begin{tabularx}{\linewidth}{@{}>{\raggedright\arraybackslash}p{2.3cm} >{\raggedright\arraybackslash}X >{\raggedright\arraybackslash}p{3.3cm} >{\raggedright\arraybackslash}p{2.9cm}@{}}
\toprule
Condition or family & Proxy and value & Bias & What can be concluded? \\
\midrule
\multicolumn{4}{@{}l}{\emph{Benchmarks}}\\
\hline
Best human (B.5) & RLI: AI matches or exceeds a professional's deliverable in 41.3\% of projects (November 2026) & In favor of AI: the reference is a professional, not the best & $J_C=0$, with margin; $C^k=0$ in the markets that use these tasks \\
Best human (B.5) & Physical tasks: 12.4\% success in complete household tasks (BEHAVIOR-1K); robots 3 to 10 times slower than people & Simulation and selected demonstrations & $J_C=0$, with margin \\
Average human, bounded tasks (B.5) & ARC-AGI-3: 97.7--100\% for the best models, versus an estimated 48\% for the average human & Against AI (score ceiling, instructions); very sensitive to the harness & $L_M\ge\Lb$ on those tasks, with margin \\
Average human, bounded tasks (B.5) & GDPval: ties or wins against experienced professionals on 80--85\% of tasks, fewer on long tasks & Mixed: well-specified tasks, expert reference; laboratory figures & Consistent with the previous row \\
Average human, long, judgment-based tasks (B.5) & RLI: 41.3\%; METR: worse judgment than experts without clear feedback & Against AI: the reference is a professional & Unidentified \\
Coordination versus 1 (B.3) & Scaling exponent of 0.48--0.68; with the same budget, teams of 2 to 8 agents 7\% worse than a single agent, and teams of 16 and 32 no better than teams of 8 & Quality on fixed tasks, not output; no error bound relative to $z_M$; environments improving fast & Suggestive of $z_M<1$, with no quantifiable margin \\
Coordination relative to humans (B.3) \& (B.5)& Ringelmann: human exponent $\approx0.66$ on another task; human and AI teams of 3 and 6 members both lose as they grow & Different tasks or only two sizes & Unidentified \\
\addlinespace
\hline
\multicolumn{4}{@{}l}{\emph{Market indicators}}\\
\hline
Market Structure (M.7) & AI use (BTOS): 18\% of firms and 32\% of employment at the beginning of 2026; about 25\% of firms in October. Payments for AI (Ramp): 56.8\% & Different definitions, weights and samples & Compatible with pre-AGI; does not discriminate further \\
AI Cost (M.6) & Monthly spending per employee: median of \$16; median among the top 1\% of spenders, \$10,199 & Sample of Ramp customers & Very heterogeneous markets (Proposition~K) \\
Workforce (m.8) & AI-native startups 25\% smaller than comparable firms & Venture-backed firms & Competence channel \\
Wages and employment (M.9) & Employment of 22--25-year-olds in exposed occupations 19\% lower; unemployment one point higher in the most exposed occupations, through less hiring; no clear aggregate effect & Descriptive, not causal & Compatible with pre-AGI and minimal AGI (Proposition~B$'$) \\
AI Agents (M.1) & No statistics; one survey reports 28 agents per firm that uses them & Not representative; does not measure coordinated teams & Nothing. \\
AI Price (M.2) & The cost of a fixed performance level falls about 13-fold per year & No elasticity data & Nothing on its own \\
\bottomrule
\end{tabularx}
\end{table}

The supercompetence condition, $J_C=1$, requires AI to outperform the best human at every task, and a single task on which AI clearly falls short is enough to rule it out. The RLI measures whether AI agents complete, from start to finish, real projects commissioned from freelance professionals---design, architecture, video, data analysis, or web applications---at a quality at least equal to that of the professional's deliverable \citep{Mazeika2025rli}. The best published result is 41.3\% of projects, achieved by Fable~5.2 in November 2026, almost twice that of the next model \citep{RLI2026board}. The reference is an ordinary professional rather than the best, so the proxy is biased in favor of AI relative to the condition, and yet AI falls short on almost three out of five projects. Physical tasks are even further away. On BEHAVIOR-1K, which evaluates complete household tasks in simulated environments, the best system achieved a 12.4\% success rate in 2026 \citep{HAI2026index}, and in real-world demonstrations robots are typically 3 to 10 times slower than people and rarely show that their dexterity transfers to new objects or environments \citep{Epoch2026robots}. That AI matches or surpasses the best humans at specific tasks, such as the search for mathematical proofs \citep{TechCrunch2026riemann}, does not change the conclusion, because the condition is a minimum over all tasks, and for some of those tasks the comparison is not settled either. In forecasting, an AI system finished ahead of every human participant in the summer 2026 Metaculus Cup \citep{Neuron2026}, but in the platform's systematic comparison the team of professional forecasters remained ahead, narrowly and without statistical significance \citep{Metaculus2026}. Supercompetence is ruled out with margin for the economy and for markets that use physical tasks or complete projects like those of the RLI. A market that does not use these tasks may, however, meet its own dominance criterion, and these proxies do not rule it out for a market that uses only tasks on which AI already matches the best humans; that no such market has appreciable employment is an assumption, plausible but not established.

The minimal AGI condition has two parts, $L_M\ge\Lb$ and $\Zb\le z_M$. For the regime of the economy, which aggregates all tasks, AI falls short of the average adult on physical and social tasks, on which the OECD capability indicators, with data from late 2024, placed it at levels 2 and 3 of a scale whose level 5 is full human equivalence \citep{OECD2025ai}. These weak tasks, however, are not enough to determine the sign of $L_M-\Lb$. With a harmonic mean and an adult with profile $(1,1)$, an AI with profile $(0.6;\,2)$ lies below that adult in the aggregate, while one with profile $(0.6;\,10)$ lies above, with the same weakness on the first task. Concluding that the economy fails the first part of the condition therefore requires an explicit assumption: that the tasks on which AI falls short of the average adult carry enough weight in the aggregator relative to its advantage on cognitive tasks, which depends on the curvature $\rho$ and on the share of those tasks. With $J_C=0$ and no supercoordination, the economy is in pre-AGI if either part fails, and neither has been measured. Pre-AGI is thus a hypothesis compatible with the indicators, not an established result.

For markets intensive in cognitive tasks---software, finance, information, and professional services---the answer is different, and it is useful to distinguish two classes of tasks, as proposed in Section~\ref{sec:regimenes}. On bounded cognitive tasks, the competence condition holds with margin, and the proxies can establish it because their main biases work against AI. ARC-AGI-3 is the only test in this group that administers the same tasks to AI and to a large sample of people: novel interactive environments, without language or prior knowledge, in which the rules and the goal must be discovered, and whose solvability was verified in a controlled study with 458 participants \citep{ARC2026human}. In November 2026, the best models scored between 97.7\% and 100\% \citep{ARC2026results}. The score compares the model's efficiency with a human reference that is not the average human but the upper median of the number of actions taken by those who completed each level on their first attempt, and Epoch estimates that an average human would score around 48\% on the public set \citep{Epoch2026arc3}. Even the 62.7\% obtained with the less favorable harness is above that. The test has acknowledged flaws---Epoch describes it as flawed, because its score is not a percentage and has a ceiling---but most of them work against AI: the ceiling prevents recording by how much AI exceeds the reference, and models are only asked to win, not to do so with few actions. GDPval points in the same direction, with a proxy of mixed bias. In the table with which OpenAI presented GPT-5.5, the best models tie with or beat experienced professionals on 80--85\% of tasks, compared with 48--71\% in the first version according to IKL's reading \citep{OpenAI2026gpt55,GDPval2025}. The reference is well above the average adult, which works against AI, but the tasks are, in the laboratory's own words, well-specified work, which favors it. GDPval itself also shows that AI's advantage shrinks as tasks become longer and that most of its losses stem from not fully following instructions \citep{GDPval2025}. Versions with agentic execution show even larger advantages, but they are scored by automated judges \citep{AA2026index}, and both the RLI and METR find that such judges tend to favor the models \citep{CAIS2026rli,METR2026q4}.

On long, judgment-based tasks, by contrast, the comparison remains open. The RLI shows that the best AI fails to complete almost three out of five projects at professional quality, and METR finds that agents appear to have worse judgment than human experts when there is no clear empirical feedback, although it warns that its evaluations may not elicit the models' full performance \citep{METR2026q4}. Neither test compares with the average adult. The RLI compares with a professional, and a typical adult would hardly deliver those projects: the mean score of U.S. adults in PIAAC corresponds to level 2, and 28\% do not exceed level 1 in literacy \citep{NCES2024highlights}. The proxy works against AI and can only establish that AI outperforms the average adult: it establishes this for the two out of five projects on which AI at least matches a professional, but says nothing about the others. Because the IKL aggregator weights weak tasks more heavily, it is these tasks that decide the condition for the market. In cognitive markets, therefore, the competence condition holds on bounded tasks and is not identified for the market aggregate. What is missing is precisely the measurement that the human baseline paradox points to (Section~\ref{sec:paradoja}): a battery of complete projects, like those of the RLI, administered to a representative sample of adults. The threshold is also national and depends on the skills measured in each population. In PIAAC, U.S. adults score at the international mean in literacy and below it in numeracy and problem solving \citep{NCES2024piaac}. Holding AI fixed, the U.S. threshold would therefore be reached sooner than those of countries with higher mean scores.

The other part of the condition, and supercoordination, depend on $z_M$. For large teams, $S(m,z)\approx e^{\phi}m^{z}$ by~\eqref{eq:S}, so the exponent at which a team's output grows with its size estimates coordination. According to the estimates collected by IKL, this exponent lies between 0.48 and 0.68 for teams of AI agents \citep{Ord2026,Kim2025scaling}. Experiments from 2026 point in the same direction. With the same total budget, teams of 2, 4, and 8 frontier-model agents perform on average 7\% worse than a single agent on long programming and optimization tasks, and teams of 16 and 32 do not outperform teams of 8 \citep{Zanichelli2026}. A single large team stops improving as it grows \citep{Wang2026teams}; on sequential reasoning tasks, all the multi-agent configurations evaluated by \citet{Kim2025scaling} perform 39--70\% worse than a single agent, and the more capable the individual agent, the less it gains from coordination \citep{Kim2026nmi}. Self-organizing AI teams perform up to 41.1\% worse than their best member \citep{Pappu2026}, and in CooperBench two agents working in parallel perform clearly worse than one \citep{Khatua2026cooperbench}. These studies measure the quality of the result on a fixed task, often with a fixed budget, rather than output as a function of team size, which is what the Coordination Benchmark Lemma calls for, so their relationship with $z_M$ is indirect. Agent environments are also improving fast, and these figures may understate the best systems. All of them point to decreasing returns to team size, and supercoordination is unlikely. But it is not ruled out with margin: quality experiments with a fixed budget do not bound the error of their exponent relative to the output exponent $z_M$, so the distance to the frontier $z_M=1$ cannot be quantified.

The comparison with human coordination, $\Zb\le z_M$, is not identified, and the reason is instructive: human teams do not scale without losses either. In Ringelmann's classic experiment, each member of a group of eight people pulled the rope with 49\% of the force he exerted alone \citep{KravitzMartin1986}. This corresponds to an exponent of $\ln(8\times0.49)/\ln8\approx0.66$, within the range estimated for AI. But the task is different: physical and additive. The comparison closest to what the model requires is that of \citet{Hu2026}, who give teams of language models and human teams the same six problem-solving tasks: AI teams propose more creative ideas, mainly because of their novelty, and, when moving from three to six members, both AI and human teams show process losses, although not significant ones. The experiment, however, uses only two team sizes and measures the quality of ideas rather than output, whereas the Coordination Benchmark Lemma (Section~\ref{sec:restaura}) requires comparing human and AI teams on the same tasks, with at least three sizes, and measuring how much they produce. No test does this today (Section~\ref{sec:benchmarks}). Nor does the market resolve it, because the size of agent teams within firms, which is the market signal of coordination (Proposition~A), is not published.

Market data allow this classification to be checked, but not completed. Adoption depends heavily on how it is measured. According to the BTOS AI supplement, which is representative of employer firms, at the beginning of 2026 AI was used in some business function by 18\% of firms, accounting for 32\% of employment; two out of three user firms used it only to complement tasks, and only 2\% of firms reported AI-related job reductions \citep{Bonney2026}. In October 2026, the share of firms was already around 25\% \citep{Census2026btosoct}. The Ramp index, which counts firms with some payment for AI services among the more than 85,000 that operate on that platform, put it at 56.8\% \citep{Ramp2026}. The difference between weighting by firms and weighting by employment matters, because the distribution of employment by regime is employment-weighted. All these figures are compatible with pre-AGI, and Table~\ref{tab:receta} shows that adoption does not discriminate beyond that. The intensity of use is more informative because of its dispersion: among Ramp firms that pay for AI, the median firm spends about \$16 per employee per month, while the median among the top 1\% of spenders spends \$10,199 \citep{Ramp2026}. A difference of almost three orders of magnitude fits what Proposition~K predicts: a few markets and firms reorganized around AI, and most barely affected.

The reorganization observed is that of the competence channel. AI-native startups have 25\% fewer employees than other startups in the same industry and cohort, with a 13\% higher share of engineers, shares of entry-level and managerial positions about 15\% lower, and similar valuations; the difference comes from building AI into the product, not from staff using AI tools \citep{Kim2026native}. There is no generalized displacement of employment, but employment of workers aged 22 to 25 in the most exposed occupations is 19\% below what it would be had it kept pace with that of their less exposed peers, compared with 15\% a year earlier. The adjustment occurs mainly through less hiring, is concentrated in occupations in which AI automates tasks, and affects employment more than base pay; its authors present it as descriptive evidence rather than a causal effect \citep{Brynjolfsson2026canaries}. Following the same workers over time, unemployment among those aged 23 to 54 has risen about one percentage point more in the most exposed occupations than in the least exposed, owing to a lower job-finding rate rather than more layoffs, and the effect is larger among those aged 23 to 30 \citep{Cline2026}. Unemployment among recent college graduates remained around 5.6\% in mid-2026, with underemployment at 42\% \citep{NYFed2026}. In the aggregate, by contrast, a synthetic difference-in-differences analysis finds no clear effects on employment or on real wages in exposed occupations \citep{Nunn2026}.

Layoff announcements say less than they seem to. Those that firms attributed to AI totaled 121,401 through October 2026, more than double the total for 2025, but their share fell from 25--40\% of the layoffs announced each month between March and July to less than 3\% in October \citep{Challenger2026}: the reason a firm states is not a measure of displacement. In productivity, the recent upturn in total factor productivity is explained by higher factor utilization, not by an acceleration of utilization-adjusted productivity \citep{Fernald2026}. All of this describes gradual displacement within mixed firms, operating mainly through the hiring of young workers in occupations based on codified knowledge, which can be written down and transmitted, as opposed to tacit knowledge, which is acquired through experience; and none of the indicators reviewed shows the footprint of supercoordination: large, concentrated, AI-intensive firms, or an abrupt displacement of human employment. This absence reinforces, by a route independent of benchmarks, the hypothesis that AI does not supercoordinate, although it does not prove it: in finite markets, concentration identifies the frontier only asymptotically (Proposition~A). And, by Proposition~B$'$, displacement depends on costs and not on superiority, so nothing in these data allows us to decide between pre-AGI and minimal AGI in cognitive markets.

The two market families that Table~\ref{tab:receta} identifies as substitutes for coordination have no useful measure today. There are no statistics on the number of AI agents per firm (M.1). The only available figure comes from a commercial survey of IT leaders in three countries, according to which firms that use agents have 28 on average \citep{Jitterbit2026}; it is neither representative nor a measure of the size of coordinated agent teams, which is what reveals $z_M$. The AI price (M.2), by contrast, is well documented: the cost of reaching a fixed performance level has fallen by about 47\% per quarter since 2023, roughly 13-fold per year \citep{Epoch2026price}. But the price is informative about the regime only in combination with agents and scale elasticity (M.4), and there are no data on the latter.

Taken together, the provisional classification of the United States in December 2026 is conditional. The only thing established with margin is that the economy is neither supercompetent nor ASI ($J_C=0$), and neither are the markets that use physical tasks or projects like those of the RLI. The rest are hypotheses compatible with the indicators, each under an explicit assumption. First, that AI does not supercoordinate ($S=0$), so no market is supercooperative or ASI: this is suggested by the studies of AI agent teams and by the absence of concentration, without an error bound relative to $z_M$. Second, that the economy is in pre-AGI: with $J_C=0$ and $S=0$, it suffices that $L_M<\Lb$, which requires physical and social tasks to carry enough weight in the aggregator, or that $z_M<\Zb$, which has not been measured. Third, that the competence indicator is $\Gamma=0$: this requires every market with employment to use some task on which AI falls short of the best human. Under all three, the regime of markets intensive in cognitive tasks lies between pre-AGI and minimal AGI and is not identified: competence relative to the average adult holds on bounded tasks, and what decides are long, judgment-based tasks and coordination relative to human teams, which nobody measures. If, in addition, the other markets are in pre-AGI and $s_c$ is the share of employment in cognitive markets, then $0\le E(\text{minimal AGI})\le s_c$ and $E(\text{pre-AGI})\ge1-s_c$.

Expressed frontier by frontier, the verdict is more direct. The best-human frontier has not been crossed, either in the economy or in markets that use physical tasks or complete projects like those of the RLI, and this is the only thing established with margin. The coordination frontier has probably not been crossed either: this is suggested by the studies of agent teams and by the absence of concentration, although without an error bound relative to $z_M$. The average-human frontier has not been crossed in the economy as a whole under the hypothesis compatible with the indicators, and in cognitive markets it cannot be determined: it has been crossed on bounded tasks, but what decides are long, judgment-based tasks and coordination relative to human teams, which nobody measures.

The classification also has a short shelf life. ARC-AGI-3 was launched in March 2026 with all frontier models below 1\% \citep{ARC2026}, and by November the best were close to 100\% \citep{ARC2026results}. The best RLI result rose from 2.5\% in October 2025 to 41.3\% in November 2026 \citep{Mazeika2025rli,RLI2026board}, roughly four doublings in 13 months. A proxy that saturates within eight months stops being informative precisely when it is most needed, which argues for an official battery that is renewed periodically together with its human sample (Section~\ref{sec:oportunidad}). What would take the United States out of the gray zone are the two human-side measurements already noted in Subsection~\ref{sec:eeuu}, with an error of at most 2\% (Table~\ref{tab:curva}). The first is a battery of complete, judgment-based tasks, like those of the RLI or GDPval, administered both to the AI systems used by firms and to a representative sample of adults (B.2), which could be a PIAAC module. The second is a scaling experiment with human teams and AI teams of at least three sizes on those same tasks (B.3). The United States already has the agencies that could carry them out.

\subsection{Cross-Country Comparisons}\label{sec:finlandia}

AI is the same in every country, but the human baseline is not. In literacy, Finnish adults score 296 on average in PIAAC and Spanish adults 247 \citep{OECD2024piaac}. With the same AI, Spain crosses the average-human frontier before Finland. A country-by-country AI regime therefore measures two things at once: the progress of AI, which is common, and the skills of the population, which are country-specific. An economy can remain in pre-AGI because it has a highly skilled population, not because it has less AI, and the same holds within each country for the regime of each market (Proposition~K). For economic policy, the implications are twofold: investing in the skills of the population delays the crossing of the average-human threshold, and a cross-country comparison of regimes is not a ranking of technological progress.

\label{sec:internacional}No country currently has all three measurements needed for the pre-AGI--minimal AGI frontier: the average and best human assessed on the relevant tasks, current AI assessed on the same test with at most 2\% error---thereby producing (B.1) \& (B.2), and AI coordination relative to mean human coordination (B.3). The 31 countries and economies in the second cycle of PIAAC, including Spain, have the first measurement \citep{OECD2024piaac}. No country has a comparable second measurement. The closest available evidence is the OECD assessment of PIAAC items, based on expert judgment in 2021 rather than direct testing with known error \citep{OECD2023race}. The third one is not measured by anyone, (B.3).

Because AI is common, a single assessment of current systems on the PIAAC items, with known error and renewed with each relevant change in AI, combined with each country's mean, would yield the competence condition for this frontier for the 31 countries at once. The OECD already proposes a ``PISA for AI'', by analogy with its Programme for International Student Assessment (PISA), a systematic battery of AI assessments \citep{Schleicher2025}, but in its current version it places AI relative to human abilities described by experts, without administering the same test to humans and to systems. What this paper calls for is precisely that common test, and it fits the division of labor in Section~\ref{sec:oportunidad}: the slow human measurement is carried out by each country through PIAAC; the fast and common AI measurement would be carried out once by the OECD for all countries. Coordination would remain pending in every country, and its scaling experiment could be organized in the same way, as a common test for AI and a sample of human teams in each country.

%======================================================================
\section{A Measurement Protocol}\label{sec:protocolo}
%======================================================================

This section translates the results into a protocol that a statistical office can adopt. It distinguishes what is inexpensive, because it fits into existing operations, from what requires a new operation. We use Spanish statistical operations as a concrete example, but each component has an equivalent in other statistical systems, such as the harmonized Eurostat survey in the European Union and the BTOS in the United States, and, for the common AI test, in the OECD (Section~\ref{sec:internacional}).

\subsection{Indicator Specifications and Low-Cost Survey Items}\label{sec:fichas}

Table~\ref{tab:fichas} gives a fact sheet for each indicator: operational definition, source, frequency, indicative precision, and the regimes for which it is useful, according to the combinations in Table~\ref{tab:receta}. The first five fact sheets are new operations and form the core of the protocol; the rest build on existing operations. The precision required of the benchmarks comes from Table~\ref{tab:curva}: with an error of at most 2\%, the five regimes are identified with almost no gray zone, and with 3--4\% the gray zones rise to several percentage points. Proposition~D3 implies a laxer requirement: with the simulated density of distances to the threshold, 0.33 per logarithmic unit, a competence threshold contributes at most $2\times0.33\times E|\eps|$ to the classification error, and a standard error of about 9\% in logarithms suffices to keep that contribution below 5\%. Section~\ref{sec:precision} explains the difference: the bound assumes that AI is known without error and measures an average error, not 95\% reliability for each regime. The actual density of distances is unknown, so these figures are an order-of-magnitude guide.

\begin{table}[!htbp]
\centering
\scriptsize
\caption{Indicator fact sheet. The indicative precision of the benchmarks is derived from Table~\ref{tab:curva}.}
\label{tab:fichas}
\setlength{\tabcolsep}{3pt}
\begin{tabularx}{\linewidth}{@{}>{\raggedright\arraybackslash}p{2.2cm} >{\raggedright\arraybackslash}X >{\raggedright\arraybackslash}p{2.45cm} >{\raggedright\arraybackslash}p{1.6cm} >{\raggedright\arraybackslash}p{1.8cm} >{\raggedright\arraybackslash}p{2.75cm}@{}}
\toprule
Indicator & Operational definition & Source & Frequency & Precision & Regimes (Table~\ref{tab:receta}) \\
\midrule
\multicolumn{6}{@{}l}{\emph{Benchmarks}}\\
\hline
AI relative to the best human (B.1) & $\min_d\log(\theta_d/b_d)$ on a common task battery; $b_d$, a high quantile of a subsample of experts & New operation: relative benchmark & Biennial and with every relevant change in deployed AI & Standard error $\le2\,\%$ in logarithms & Indispensable for minimal AGI, supercompetent, supercooperative, and ASI, unless reconstructed from the absolute benchmark and human measurement \\
AI relative to the average human (B.2) & $\log(L_M/\Lb)$ on the same battery & New operation: representative sample of the working-age population & Biennial & Standard error $\le2\,\%$ in logarithms & Pre-AGI and minimal AGI, unless reconstructed with human measurement \\
AI coordination (B.3) & Output of teams of $m$ AI copies working together, for at least three sizes; $\log z_M$ and $\log(z_M/\Zb)$ from the same experiment with human teams drawn from the representative sample, with a prior individual phase on the same tasks and output corrected for team competence; composite task within the reach of any adult (Section~\ref{sec:experimento}) & New operation: scaling experiment & Biennial and with every relevant change in deployed AI & Standard error $\le2\,\%$ in logarithms & All; without it, ASI is not identified \\
Absolute AI benchmark (B.4) & Score of deployed AI systems on the common battery, on the scale of human measurement & AI evaluations on the official battery & With every relevant change in deployed AI & Standard error $\le2\,\%$ in logarithms & Together with human measurement, replaces the relative benchmarks \\
Human measurement (B.5) & Average human, best human by task, and mean coordination of randomly drawn human teams, on the common battery & Extended adult skills assessment & Each cycle, with updates between cycles & Standard error $\le2\,\%$ in logarithms & All, directly or through relative benchmarks \\
\hline
\multicolumn{6}{@{}l}{\emph{Market indicators}}\\
\hline
Agents per firm (M.1) & AI agents or assistants with tasks assigned on an ongoing basis, by firm; size in people plus agents & New question in the ETICCE & Annual & Survey precision & Substitute for coordination in pre-AGI, supercompetent, and supercooperative \\
Price per unit of AI service (M.2) & Price of a standardized unit of AI work (a reference task) & Price index for standardized products & Annual or quarterly & Relative error $\le5\,\%$ & With agents and elasticity, substitute for coordination in supercooperative; interchangeable in pre-AGI and ASI \\
Concentration by AI intensity (M.3) & Herfindahl index of sales by sector and AI-intensity band & Microdata link between the ETICCE and the Structural Business Statistics & Annual & Survey precision & Interchangeable in pre-AGI; early supercoordination signal \\
Scale elasticity (M.4) & Percentage response of output to size in agents, in AI-intensive firms & Linked firm panel & Annual & Error $\le0.01$ in levels & With agents, substitute for coordination in supercompetent and supercooperative \\
Revenue per worker & Sales divided by human headcount, in firms using AI & Linked Structural Business Statistics & Annual & Survey precision & Only interchangeable in pre-AGI \\
AI share of cost (M.6) & AI spending divided by AI spending plus personnel costs & ETICCE with disaggregated spending and Structural Business Statistics & Annual & Survey precision & Adoption context; only interchangeable in pre-AGI \\
\bottomrule
\end{tabularx}
\end{table}

\label{sec:barato}Four questions in the ETICCE and a microdata link would cover the coordination indicators:
\begin{enumerate}[label=(\alph*),leftmargin=2em]
\item AI spending broken down into per-user licenses and subscriptions, usage-based charges (calls or tokens), cloud services for AI, in-house development, and dedicated staff;
\item the number of AI agents or assistants with tasks assigned on an ongoing basis;
\item the share of tasks in each business function performed without human intervention;
\item the AI systems used by the firm, to link the survey to the relative benchmark.
\end{enumerate}
Linking the ETICCE to the Structural Business Statistics through the business register would yield, firm by firm, AI's share of cost, size in agents, concentration by AI intensity, and revenue per worker. Because the ETICCE is harmonized within the European Statistical System \citep{Reg2019_2152}, the questions could be proposed to Eurostat or first tested in a national module.

\subsection{A Common Assessment for Humans and AI}\label{sec:nuevo}

Official statistics currently lacks all three measurements: humans on the tasks used to evaluate AI, AI on the same tasks, and coordination (B.1--B.3). These are the measurements that add the most value (Sections~\ref{sec:sim} and~\ref{sec:paradoja}). This paper argues that official statistics itself should produce them.

The reason is that the statistical system already does similar things. Statistical offices are not limited to the data they collect themselves. The INE uses scanner data and web-scraped prices in the consumer price index (CPI) \citep{INE2025ipc}, and its 2030 Strategy expands the use of administrative and private sources \citep{INE2030}. However, it obtains the raw data and computes the statistics with its own methodology, under the Spanish Public Statistics Act \citep{Ley12_1989} and the principles of professional independence, impartiality, sound methodology, and accuracy of the European Statistics Code of Practice \citep{CodePractice2017}. Third-party benchmarks do not meet these requirements as official statistics. Developers often select and publish their own tests, benchmarks saturate and their items end up in training data \citep{Ott2022}, their construct validity is contested \citep{Raji2021}, results are published as aggregates \citep{Burnell2023}, and comparisons with humans rely on selected professionals rather than representative samples \citep{GDPval2025}. Moreover, they measure the AI side without the reference that defines the frontiers.

An official operation of this kind would have six components:
\begin{enumerate}[label=(\arabic*),leftmargin=2em]
\item its own held-out task bank, renewed in rounds to avoid contamination and saturation: each round keeps a held-out subset of anchor tasks and adds new, harder tasks, which are also administered to the human sample, and item response models place each round on the scale of the previous one, as PISA and PIAAC do with their trend items \citep{RobitzschLudtke2023}; this is the technique that \citet{Ho2025rosetta} use to link AI benchmarks of different difficulty so that models can still be compared as each benchmark saturates; tasks are mapped to occupations;
\item a representative sample of the working-age population, as in PIAAC, to estimate the average human, with a subsample of experts to estimate the upper tail;
\item the same battery administered to the AI systems used by firms, as identified in the ETICCE;
\item a common scale for humans and systems, using item response models and test-linking methods \citep{KolenBrennan2014,MartinezPlumed2019,HernandezOrallo2017};
\item a scaling experiment for coordination: the same composite task, within the reach of any adult, performed by AI teams and by human teams drawn from the representative sample, with at least three team sizes, a prior individual phase on the same tasks, and output corrected for team competence, which yields $z_M$ and $\Zb$ (Coordination Benchmark Lemma and Section~\ref{sec:experimento});
\item regular publication of the margins $\log(L_M/\Lb)$, $\min_d\log(\theta_d/b_d)$, $\log z_M$, and $\log(z_M/\Zb)$ with their measurement error, which is what feeds the error budget of Proposition~D(3), together with item-level results.
\end{enumerate}

The best human poses a difficulty of its own. Definition~\ref{def:reg} uses the population maximum, which cannot be estimated precisely from a sample. An official operation would estimate a high quantile, for example the 99th percentile of experts, and would publish the regime relative to that threshold. Proposition~D(3) applies equally to any estimated threshold, and the choice of quantile is a definitional decision that should be made explicit.

\subsection{The Scaling Experiment}\label{sec:experimento}

The coordination benchmark is the only new operation that does not consist of administering individual tests, so it is worth describing in detail. In the IKL model, output per team member depends on team size $m$ through
\[
\ln\frac{q}{m}=\ln L+(z-1)\ln(1+m)+\phi\,\frac{m}{1+m},
\]
so a linear regression on the output of teams of different sizes yields coordination $z$ and the parameter $\phi$. The experiment is run separately with teams of AI copies and with human teams, on the same task and under the same rules, and consists of six steps.

\begin{enumerate}[label=(\arabic*),leftmargin=2em]
\item Task. Choose a composite task made up of several tasks from the battery, which can be divided among team members and whose output is measured in common units, for example finished and correct units in a fixed time. It need not belong to a specific occupation: it is enough that any adult of working age can perform it. The task, the time limit, the communication tools, and the scoring are the same for all teams, human and AI, and each team organizes itself as it wishes, because organizing is part of coordination.
\item Participants and individual phase. Human participants are drawn from the representative sample of working-age adults used for human measurement. Each participant first performs, individually, each of the tasks that make up the experimental task, and his or her output on them gives the competence profile $y^i$. This phase is part of human measurement itself. For AI, the profile $\theta$ is given by the absolute benchmark on the same tasks.
\item Sizes. Teams are formed by random draw, with at least three different sizes. Three is the minimum that identifies $z$ and $\phi$, but more sizes, spread on a logarithmic scale, are advisable, for example 1, 2, 4, 8, and 16 people, because $z$ describes the behavior of large teams and the functional form is tested better the wider the range. With AI, whose copies are cheap, the range can extend much further, for example to 64 or 128 copies.
\item Replications. For each size, several human teams are formed, and each AI team size is run several times, because AI responses are not deterministic. With three sizes and a single team per size, the system of equations is exactly identified and leaves no information to estimate the error; with replications and more sizes, the regression yields standard errors and allows the fit to be tested. The number of teams is chosen to attain the precision in the indicator's fact sheet.
\item Correction for team competence. A team that combines different profiles is more competent than each of its members, and its competence grows with size, because profiles offset one another more. To keep this gain from being confused with coordination, compute the competence of each human team $t$ from its members' mean profile, $L_t=L(\bar y_{1:n}(t))$, and subtract it: the dependent variable is $\ln(q_t/m_t)-\ln L_t$. AI copies all have the same profile, and their competence, being constant, is absorbed by the regression constant.
\item Estimation and inference. In each group, AI and humans, regress the dependent variable by least squares on a constant, $\ln(1+m)$, and $m/(1+m)$, using sampling weights in the human case. The constant captures AI competence and any difference in units between the individual and the team phases. The coefficient of $\ln(1+m)$ is $z_M-1$ for AI and $\Zb-1$ for humans, because, with randomly formed teams, the mean coordination of each team equals, on average, that of the population. The coefficient of $m/(1+m)$ is $\phi$, which in the model is common to both groups and can be estimated jointly. Standard errors should be robust to heteroskedasticity, because the random composition of teams adds an error whose variance changes with size, or be computed by resampling teams. With them, $z_M>1$, which is the coordination frontier, is tested with a one-sided test, and $z_M>\Zb$, which is the coordination part of the average-human frontier, with a two-sample test. The margins $\log z_M$ and $\log(z_M/\Zb)$ are published with their errors.
\end{enumerate}

With more than three sizes, the experiment also makes it possible to check the functional form, for example by verifying that the estimate of $z$ does not change when the largest or the smallest sizes are excluded. This check matters, because identification with three sizes rests on that functional form.

\subsection{Publishing the Regime}\label{sec:publicacion}

With these measurements, a statistical office could publish the regime of the economy every year, as it publishes other composite indicators, with its breakdown and quality note. Table~\ref{tab:publicacion} proposes the content. Two features distinguish it from an ordinary indicator. First, the regime is declared only with 95\% reliability, and if the economy is in the gray zone the two possible regimes are published instead of forcing one. Second, by Proposition~M, crossed thresholds are recorded cumulatively---once the Rubicon has been crossed, it is not debated again---and the competence indicator is published with both fixed and current weights, because only the former is monotonic.

\begin{table}[!htbp]
\centering
\small
\caption{Proposed content of an annual official release on the AI regime.}
\label{tab:publicacion}
\begin{tabularx}{\linewidth}{@{}>{\raggedright\arraybackslash}p{3.3cm} >{\raggedright\arraybackslash}X >{\raggedright\arraybackslash}p{3.0cm}@{}}
\toprule
Element & Content & Base \\
\midrule
Headline & Regime of the economy (IKL definition, all tasks), declared with 95\% reliability; in the gray zone, the two possible regimes & Def.~\ref{def:reg}; Section~\ref{sec:criterio} \\
Breakdown by market & Distribution of employment by the regime of its market, and number of markets in each regime & Prop.~K; Section~\ref{sec:mercados} \\
Competence indicator & Share of transformed markets with fixed base-year weights, and share of employment in them with current weights & Prop.~M4 \\
Crossed thresholds & Cumulative record of crossed thresholds and year of crossing, with the rule of $k$ consecutive detections & Prop.~M2--M3 \\
Monitoring & Markets within a given distance of each frontier, which could cross it before the next release & Section~\ref{sec:criterio} \\
Quality note & Measurement error of each benchmark, realized reliability, and width of the gray zone of each regime & Prop.~D3; Table~\ref{tab:curva} \\
Calendar & Quarterly flash estimate of the regime and of the monitoring, consolidated each year; AI benchmarks with each relevant change in deployed AI; human measurement every few years & Section~\ref{sec:oportunidad} \\
\bottomrule
\end{tabularx}
\end{table}

\label{sec:oportunidad}A statistical office that measured all of the above once a year and published it with the usual lag of structural statistics would learn what matters too late. AI use data for the first quarter of 2026 were published in October 2026 \citep{INE2026eticce}, and structural business data for 2024 were published in 2026 \citep{INE2026eeeI}. A regime computed from them would describe the economy of one or two years earlier, and in that time the deployed AI may have changed several times. The Code of Practice already requires timeliness and punctuality \citep{CodePractice2017}; here they matter more, for three reasons.

First, the assumption of Proposition~M. Society can act to avoid crossing a threshold, but not to undo a crossing. A statistic serves that decision if it arrives before the crossing; published afterwards, it merely records it. This is why the publication should include monitoring of the frontiers---which markets are close to a threshold---and not just the regime.

Second, the paradox has a temporal dimension that helps. The human baseline changes slowly, because population skills change over years, and measuring it every few years is enough. What changes fast is AI, and its measurements---the absolute benchmark, the comparison with humans, which reuses the human measurement already carried out, and the coordination experiment---can be repeated within weeks for each relevant system deployed. The indispensable measurement is slow but can be infrequent; the one that has to be frequent is cheap to repeat.

Third, the market indicators that monitor coordination can be produced more frequently than the annual survey: the price per unit of AI service, as a monthly price index \citep{INE2025ipc}; agents per firm and concentration, from administrative data and digital sources, in line with the INE's 2030 Strategy \citep{INE2030}.

The proposed calendar is therefore: human measurement every few years or when the task battery changes; AI benchmarks whenever deployed AI changes significantly, published within weeks; market indicators every quarter or month; and a quarterly flash estimate of the regime, with its gray zone, consolidated in the annual release. With the cumulative record of Proposition~M, each flash estimate only needs to check the thresholds that have not yet been crossed.

\subsection{Institutional Feasibility~and Pilot}\label{sec:piloto}

The components already exist in EU countries like Spain. The INE runs the business surveys (ETICCE and Structural Business Statistics) and coordinates the statistical system. The National Institute for Educational Evaluation (INEE) has experience with PIAAC in measuring adult skills \citep{MEFPD2024piaac}. The Spanish Agency for the Supervision of Artificial Intelligence (AESIA), created by Royal Decree 729/2023 \citeyearpar{RD729_2023}, supervises AI systems under Regulation (EU) 2024/1689 \citeyearpar{AIAct2024}. In Europe, Eurostat harmonizes the ICT usage survey, and the OECD coordinates PIAAC and the AI Capability Indicators \citep{OECD2024piaac,OECD2025ai}. The relative benchmark would consist of bringing those two OECD strands together in a single test.

A reasonable pilot would have two parts: an ETICCE module with the four questions of Section~\ref{sec:barato} in one wave, and a small benchmark in three to five occupations, chosen to cover both ends of AI exposure according to existing measures \citep{Felten2021,Eloundou2024}. Some highly exposed occupations, in which AI is close to the frontiers, would allow the pilot to check whether the required precision is attained; and at least one occupation with low exposure, with physical or social tasks, would allow it to check whether those tasks can be measured in the same way for AI and for people. The benchmark would be administered to a representative sample of the working-age population, with a subsample of experts, and to the AI systems most used according to the ETICCE itself, and would include a scaling experiment with at least three sizes and a prior individual phase. The output of the pilot would be, for each occupation, the competence and coordination margins with their measurement error, and a check of whether that error meets the 2\% required by Table~\ref{tab:curva}.

%======================================================================
\section{Conclusion and limitations}\label{sec:concl}
%======================================================================

We asked whether a government, central bank, or statistical office can determine an economy's AI regime. Within the IKL model, market outcomes reveal AI capabilities, including coordination, but leave AI's standing relative to humans undetermined. Using a prespecified criterion and an exhaustive search, we find that three benchmarks identify all five regimes when their measurement error is at most 2\%: AI performance relative to the best human and the average human, and AI coordination. At a threshold calibrated to 95\% reliability, the benchmarks identify each regime in nearly all economies more than 1\% from its frontiers. At 5\% measurement error, the supercooperative and ASI regimes are no longer identified by these benchmarks. At that level, measurement precision is the binding constraint. The human baseline paradox explains why adding AI assessments alone is insufficient. With precise market data and a common test for humans and AI, the most widely discussed benchmarks can be dispensed with, but human capabilities must still be measured. Current official data cannot locate any economy in a regime, including the United States with its biweekly survey data. Regimes are country-specific because the reference population is national. Proxies support conditional conclusions for the United States. They exclude supercompetence and ASI at the national level. A national pre-AGI regime and the absence of supercompetent, supercooperative, or ASI markets remain hypotheses consistent with the proxies under explicit assumptions. For markets intensive in cognitive tasks, the choice between pre-AGI and minimal AGI remains open pending the two human-side measurements. Our measurement proposal is to evaluate people and AI on the same test with no more than 2\% error, incorporate the assessment into official statistics, and publish timely classifications for the economy and its markets, with preliminary quarterly releases. A lag of one or two years would put the release after the transition it was intended to anticipate.

The results also sharpen an interpretation of IKL concerning what might limit the economic transformation. In their model, AI competence and coordination have distinct effects. Greater task competence changes workforce composition and gradually displaces humans within mixed firms. Better AI coordination can break the Coasean ceiling, producing large, concentrated, AI-intensive firms and abrupt displacement. In our view, if a binding constraint limits AI's impact on labor markets in which humans currently participate, it lies in AI's capacity to coordinate and manage, rather than in its competence at particular tasks. If coordination among AI copies were to stop improving, whether because of limits on context-window length and attention over long contexts (Section~\ref{sec:modelo}) or for other reasons, AI could surpass the best human task by task without the economy reaching the supercooperative or ASI regime. Firm size would remain subject to the Coasean ceiling. Teams of humans with complementary skills, which in IKL can outperform AI that exceeds the average human, would retain their advantage. The transformation would then be more gradual than the most extreme forecasts suggest. More competent AI would still displace workers wherever it was cheaper, but a binding coordination constraint could prevent the most abrupt and concentrated displacement.

Whether such a constraint exists is an open question. Available evidence places AI-team coordination below one (Sections~\ref{sec:bench_coord} and~\ref{sec:eeuu_proxies}), but it concerns systems that change every few months. The coordination frontier is the only frontier identified by market data alone. The scaling experiment, the most informative additional measurement in the simulation, would establish whether that constraint persists.

Several limitations warrant emphasis. First, identification is established within the IKL model. The simulations vary technologies within the model's family, using CES power-mean aggregation and IKL's scaling function. Further simulations within that family cannot remove this dependence. Adoption dynamics and heterogeneity across AI systems may provide information that the model excludes, just as real data may contain noise and suffer from forms of misspecification the model abstracts from.

Classification performance also depends on the simulation design. Overall AUC values depend on the simulation prior. Classification accuracy near the frontiers is less sensitive to it, and exact results such as Theorem~B are independent of it. The numerical estimates use the solver's equilibrium selection, although training under different selection rules barely changes the tables. Proposition~R assumes that indicators take the same value across all equilibria, a condition that must be checked case by case.

Two modeling simplifications matter for measurement. The model has one AI system, whereas firms in practice deploy several. Relative benchmarks would have to cover the systems firms actually use. The canonical definition of the best human takes the population maximum, whereas an official assessment would estimate a high quantile. The reported regime would therefore depend on the choice of quantile. Under IKL's alternative definition using the convex hull of human profiles, the observability of minimal AGI changes (Appendix Remark~\ref{ap:rem:hull}).

The treatment of time is also limited. Proposition~M assumes that threshold crossings are irreversible. If a deployed capability were permanently withdrawn and the economy returned to an earlier regime, the cumulative record of threshold crossings would have to be revised. Apart from Proposition~M, the analysis is static. Forecasting a regime transition before it occurs is a separate question. Finally, the search considers combinations of up to five indicator families. With 5\% measurement error, the best such combinations fall short of the full-set ceiling for three regimes, with gaps of 0.010 to 0.015. Larger sets would leave the substantive conclusion intact because precision is the binding constraint.

Four directions follow. The first is to identify leading indicators of threshold crossings and estimate the delay with which each indicator detects them. The second is to run the pilot in Section~\ref{sec:piloto} to determine whether an official benchmark can achieve the required 2\% measurement error. The third is to extend the model to multiple AI systems with heterogeneous capabilities, as deployed by actual firms. The fourth is international. A common OECD assessment of AI on PIAAC items would estimate the average-human frontier for all 31 countries at once. Cross-country comparisons could then distinguish changes in AI performance, which are common across countries, from differences in the skills of their populations (Section~\ref{sec:internacional}).

The rapid development of AI may generate an economic transformation of unprecedented scale, potentially surpassing that of the Industrial Revolution but unfolding over a vastly shorter time frame. Since transitions to higher AI regimes may have profound labor-market consequences, including widespread displacement of human workers, the current statistical shortcomings must be addressed as soon as possible if such regimes are to be identified in time. This is why our call for novel statistical operations is so urgent. The recent \emph{We Must Act Now: A Statement on AI's Transformation of the Economy} \citep{WeMustActNow2026}, which calls on policymakers and technology leaders to steer AI toward complementing, rather than replacing, human labor, likewise underscores the need for statistical evidence that can help us understand the relevant technological and economic effects generated by AI development and adoption.

\clearpage
\appendix
\renewcommand{\thesection}{\Alph{section}}
\section{Proofs}\label{ap:dem}

This appendix states and proves the formal results. References such as ``IKL, Sec.~4.2'' or ``IKL, App.~E.2'' refer to \citet{IKL}, arXiv:2611.05417v1. Results without that attribution are our own. We use \emph{equilibrium} in IKL's sense, as the outcome of the replacement game in their Appendix~B, which differs from the standard notion of competitive equilibrium. The statements in the main text are abridged versions of those below.

{\sloppy% Appendix A. Working source for the formal results.
\subsection{The IKL Model}\label{ap:sec:model}

\subsubsection{Capabilities, Population, and Firms}

A capability profile is $y=(y_1,\dots,y_n,y_*)\in\cY:=[\underline{y},\overline{y}]^{n+1}$ with $0<\underline{y}<\overline{y}<\infty$: $n$ task competencies and coordination $y_*$ (IKL, Sec.~3.1). There are $K$ human types $i$ with mass $\mu_i>0$, distinct profiles $y^i$, and reservation wage $\wb>0$. Write $\mu=\sum_i\mu_i\delta_{y^i}$ and $\mu_{\mathrm{tot}}:=\sum_i\mu_i$. AI has a single profile $y^M=(\theta_1,\dots,\theta_n,z_M)$ and can be rented at $r>0$ per copy, with no limit on copies.

A firm is $f=(\nu^H_f,\nu^M_f)$, where $\nu^H_f$ is a finite measure over human profiles and $\nu^M_f$ is concentrated at $y^M$. Its total input measure is $\nu_f=\nu^H_f+\nu^M_f$ and its size is $m_f=\nu_f(\cY)$. Write $n_i(f):=\nu^H_f(\{y^i\})$, $h_f:=\sum_i n_i(f)$, and $a_f:=\nu^M_f(\cY)$. Output is $q_f=F(\nu_f)$ and resource cost is $C(f)=\wb\,h_f+r\,a_f$ (IKL, Sec.~3.2).

\begin{assumption}[IKL, Assumption 1, abridged]\label{ap:as:tech}
(i) $F(0)=0$, $F$ is continuous, and $(m,\nu)\mapsto F(m\nu)/m$ has a continuous, strictly positive extension to $\R_+\times\Delta(\cY)$. Write $b_0(\nu):=\lim_{m\downarrow0}F(m\nu)/m$ for output per unit of input at zero scale. (ii) The first variation $y\mapsto D_yF(\nu)$ is continuous. (iii) $F$ is monotone under stochastic dominance at equal mass. (iv) Average product $m\mapsto F(m\nu)/m$ is quasiconcave. (v) There is a uniform power-law tail $F(m\nu)=A(\nu)m^{\gamma(\nu)}[1+o(1)]$, with $\gamma$ Lipschitz under mixing.
\end{assumption}

\begin{assumption}[IKL, Assumption 2: first-moment representation]\label{ap:as:fm}
$F(\nu)=L(\bar y_{1:n})\cdot S(m,\bar y_*)$, where $\bar y_d=m^{-1}\int y_d\,d\nu$ gives mean task competence and $\bar y_*$ is mean coordination.
\end{assumption}

\begin{example}[CES setting. IKL, Example 1, with $n$ tasks.]\label{ap:ex:ces}
$L(x)=\big(\tfrac1n\sum_d x_d^\rho\big)^{1/\rho}$ with $\rho<1$ (geometric mean if $\rho=0$) and
\[
S(m,z)=m(1+m)^{z-1}e^{\phi m/(1+m)},\qquad \phi >0.
\]
The average product is $F/m=L\cdot a(m,z)$ with $a(m,z):=(1+m)^{z-1}e^{\phi m/(1+m)}$. In the numerical example of IKL, $n=2$, $\rho=-1$ (harmonic mean), $\phi =7/4$, $P(Q)=0.3(1-Q/(200N))$, $r=1$ and $\wb=1/4$. In this setting the tail exponent of an AI-only firm is $\gamma^M=z_M$, because $S(m,z)\sim e^{\phi }m^{z}$.
\end{example}

The power mean $L$ with $\rho<1$ is continuous, concave, symmetric under task permutations, positively homogeneous of degree one, strictly quasiconcave on $(0,\infty)^n$, and Lipschitz on $[\underline y,\overline y]^n$. Write $L_M:=L(\theta)$ for AI's own aggregate competence and $L_{\max}:=L(\overline{y},\dots,\overline{y})=\overline y$.

\subsubsection{Demand, Industries, and Surplus}

Inverse demand $P$ is continuous, Lipschitz, strictly decreasing wherever positive, and vanishes at $D(0)<\infty$. Set $P_N(Q)=P(Q/N)$ and $U_N(Q)=\int_0^QP_N$ (IKL, Sec.~3.2). \emph{Machine viability}, maintained throughout IKL, requires $r/L(\delta_{y^M})<P(0)$.

There are positive-scale firms, $\cF^+=\{f: m_f>0,\ \nu^H_f\le\mu\}$, and atomistic firms, $\cF^0=\{f: m_f=1\}$, whose output and cost per unit of intensity are $q_f=b_0(\nu_f)$ and $C(f)$ (IKL, Sec.~3.3). Under Assumption~\ref{ap:as:fm}, $b_0(\nu)=L(\bar y_{1:n})\,s_0(\bar y_*)$ with $s_0(z):=\lim_{m\downarrow0}S(m,z)/m$; in the CES setting, $s_0\equiv1$ and $b_0(\nu)=L(\bar y_{1:n})$. An industry is a finite measure $\sigma$ on $\cF=\cF^+\sqcup\cF^0$, with output $Q(\sigma)=\int q_f\,d\sigma$. The feasible set is
\[
\Sigma=\Big\{\sigma:\ q_f\le Q(\sigma)<\infty\ \text{for $\sigma$-almost every } f\in\cF^+,\ \ \textstyle\int\nu^H_f\,d\sigma\le\mu\Big\},
\]
and the surplus is $W_N(\sigma)=U_N(Q(\sigma))-\int C\,d\sigma$. An industry is \emph{efficient} if it maximizes $W_N$ over $\Sigma$.

\subsubsection{Supporting Prices, IKL's Lemma 1, and IKL's Theorem 1}

For $Q>0$ and $\sigma\in\Sigma$ with $Q(\sigma)=Q$, $\Lambda(Q,\sigma)$ is the set of pairs $(p,w)\in\R_+\times[\wb,\infty)^K$ that satisfy (IKL, Sec.~4.2):
\begin{enumerate}[label=(\roman*)]
\item \emph{Support}: $p\,q_f\le r\,a_f+\sum_i w_i n_i(f)$ for every $f\in\cF^0\sqcup\{g\in\cF^+: q_g\le Q\}$.
\item \emph{Equality for active recipes}: equality holds in (i) for $\sigma$-almost every $f$.
\item \emph{Human scarcity}: $(w_i-\wb)\big(\mu_i-H_i(\sigma)\big)=0$ for all $i$, where $H_i(\sigma)=\int n_i(f)\,d\sigma$.
\end{enumerate}
Support is required only for firms whose output fits within market output.

\begin{iklres}[IKL, Lemma~1, App.~A.1.1]
For every $Q>0$: (i) Minimum cost $\mathcal{C}(Q)$ is positive and is attained at exact output by an industry with at most $K+3$ firm types. (ii) Each minimizer $\sigma_Q$ has the same nonempty, convex, and compact set $\Lambda(Q,\sigma_Q)$, and every supporting pair satisfies $p\le\bar c$ and $pQ-\sum_i(w_i-\wb)\mu_i=\mathcal{C}(Q)$. Conversely, a feasible industry with exact output and a supporting pair minimizes cost. (iii) $\mathcal{C}$ is continuous. Here $\bar c$ is the unit cost of the least-cost atomistic AI-only firm.
\end{iklres}

\begin{iklres}[IKL, Theorem~1, Sec.~4.2 and App.~A.1.2]
$(\sigma,w)$ is an equilibrium if and only if $\sigma$ is efficient and $(p,w)\in\Lambda(Q(\sigma),\sigma)$ for some $p\ge0$. Under machine viability, there exists an equilibrium with positive output.
\end{iklres}

\begin{remark}[Internal price and inverse demand]\label{ap:rem:price}
The $p$ of $\Lambda$ is an \emph{internal price} (the multiplier on output) and does not have to match $P_N(Q)$. In the substitution game (IKL, App. B), consumers pay $p$ per unit and transfers are lump sum; if a single AI-only firm serves the market at intensity one, with $Q=F(m)$ and a surplus-maximizing interior firm size, then $P(F(m))F'(m)=r$ and $pF(m)=rm$, so
\[
\frac{p}{P(F(m))}=\frac{mF'(m)}{F(m)}=e(m,z_M),
\]
the scale elasticity (Lemma~A0). Thus $p>P$ when average product rises with size (IKL, App.~E.2). In general, wages are not given by $p\,D_yF$. In IKL (Theorem~2 and App.~A.3.1), an eligible firm with positive marginal product of AI bids $b_f(y)=r\,D_yF(\nu_f)/D_{y^M}F(\nu_f)$ for a human with profile $y$. The wage is the relevant maximum of these bids and $\wb$, with equality under the conditions they give, for example when the type is employed by an interior firm. Only if the firm is uncapped and $p\,D_{y^M}F=r$ does the bid reduce to $p\,D_yF$.
\end{remark}

The large market (IKL, Prop. 3 and App.~E.2) is summarized as follows.

\begin{iklres}[IKL, Proposition 3]
As $N\to\infty$: (i) if $\gamma^M<1$, firm shares vanish in every equilibrium, $\operatorname{ess\,sup}_{f\in\cF^+}q_f/Q(\sigma^*_N)\to0$; (ii) if $\gamma^M>1$, every equilibrium becomes concentrated, $\int_{\cF^+}(q_f/Q(\sigma^*_N))^2\,d\sigma^*_N\to1$. The case $\gamma^M=1$ is excluded.
\end{iklres}

IKL (App.~E.2) also compute candidate limiting prices for the deep market: $r/(\theta G(z_M))$ if $z_M<1$, $r/(\theta e^{\phi })$ if $z_M=1$, and $0$ if $z_M>1$. They explicitly leave convergence unproved. Under viability, Lemma~P in Section~\ref{ap:sec:A} establishes convergence in all three cases.

\subsubsection{Regimes}

Let $\Lb:=\mu_{\mathrm{tot}}^{-1}\sum_i\mu_iL(y^i_{1:n})$ denote mean individual competence, $\Zb:=\mu_{\mathrm{tot}}^{-1}\sum_i\mu_iy^i_*$ mean coordination, and $b_d:=\max_iy^i_d$ the competence of the best human on task $d$.

\begin{definition}[Regimes. Canonical definition used here, based on IKL, Sec.~2.3 and App.~E.1.]\label{ap:def:reg}
Define the technological predicates $J_C:=\ind\{\theta_d>b_d\ \forall d\}$ (strict dominance in all competencies) and $J_S:=\ind\{z_M>1\}$ (supercoordination). The regimes form a partition:
\begin{center}
\begin{tabular}{ll}
\toprule
Regime & Condition\\
\midrule
ASI & $J_C=1$ and $J_S=1$\\
Supercooperative & $J_C=0$ and $J_S=1$\\
Supercompetent & $J_C=1$ and $J_S=0$\\
Minimal AGI & $J_C=0$, $J_S=0$, $L_M\ge\Lb$ and $\Zb\le z_M<1$\\
Pre-AGI & the rest\\
\bottomrule
\end{tabular}
\end{center}
With this convention, $z_M=1$ without dominance is pre-AGI. The indicator $J_S$ is the supercoordination property; separating the supercooperative label from ASI also requires knowing $J_C$.
\end{definition}

IKL (Sec.~4.3) give an alternative definition: minimal AGI if $y^M$ lies in the convex hull of human profiles, ASI if it dominates that hull (coordination included), and supercooperative if $\gamma^M>1$ (an absolute threshold; IKL, note~21). Under that definition, crossing the threshold of one does not guarantee outperforming the best human coordinator. Every identification statement refers to Definition~\ref{ap:def:reg}, unless otherwise stated. See Remark~\ref{ap:rem:hull}.

\subsubsection{Observables and Observational Equivalence}

\begin{definition}[Observables]
An equilibrium's \emph{observable outcome} is the tuple consisting of (a) industry $\sigma$, with each recipe described by its market label, atomistic or positive-scale class, activity weight, masses by occupation $(n_i(f))_i$, number of AI copies $a_f$, and output $q_f$; (b) internal prices $p$; and (c) wages $w$. Occupation labels match across economies even if the underlying capability profiles differ. Skills $y^i$ are unobserved. A \emph{KPI} is any measurable function of the tuple. The price on the demand curve $P_k(Q_k)$ is also a KPI when demand is a known common primitive. Scale elasticity $e$ is a property of the technology, not a function of the tuple. Observing it requires an additional measurement, the response of output to scale, or a basis for setting it to one.
\end{definition}

\begin{definition}[Observational equivalence and identification]
Two economies with the same set of occupation labels are \emph{observationally equivalent} if they share an equilibrium, meaning that the same tuple $(\sigma,p,w)$ is an equilibrium of both. A regime function $R$ is \emph{identified} within a class of economies if any two observationally equivalent economies in the class have the same regime.
\end{definition}

\subsection{Extension to Multiple Product Markets}\label{ap:sec:multi}

The general IKL model has a single market; the example with a deep market and a niche is solved numerically (IKL, App.~E.2). We extend Lemma~1 and Theorem~1.

Consider $M$ markets $k=1,\dots,M$ with demand curves $P_k$ (IKL's assumptions in Sec.~3.2) and $U_k(Q_k)=\int_0^{Q_k}P_k$. Technology $F$, population $\mu$, $\wb$ and $r$ are common. Each firm sells in one market: $\cF=\bigsqcup_k\cF_k$, with $\cF_k=\cF_k^+\sqcup\cF_k^0$ tagged copies of the IKL space. For $\sigma\in\mathcal M_+(\cF)$, $Q_k(\sigma)=\int_{\cF_k}q_f\,d\sigma$. Feasibility $\Sigma$ requires $q_f\le Q_k(\sigma)<\infty$ for $\sigma$-almost every $f\in\cF_k^+$ in each market $k$, and $\int\nu^H_fd\sigma\le\mu$. The surplus is $W(\sigma)=\sum_kU_k(Q_k(\sigma))-\int C\,d\sigma$, and the minimum cost $\mathcal C(Q)=\inf\{\int C\,d\sigma:\sigma\in\Sigma,\ Q_k(\sigma)\ge Q_k\ \forall k\}$ for $Q\in\R^M_+$. The set $\Lambda(Q,\sigma)$ is formed by the $(p,w)\in\R^M_+\times[\wb,\infty)^K$ that satisfy: (i) $p_kq_f\le ra_f+\sum_iw_in_i(f)$ for all $f\in\cF_k^0\sqcup\{g\in\cF_k^+:q_g\le Q_k\}$ and all $k$; (ii) equality for $\sigma$-almost all $f$; (iii) human scarcity. We use IKL's replacement game (App.~B) with one consumer $0k$ per market. A contract is $(Q,\sigma,p,w,t)$ with balanced transfers $t_E+\sum_kt_{0k}+\sum_it_i=0$ and payoffs $\Pi_{0k}=U_k(Q_k)-p_kQ_k+t_{0k}$ and $\Pi_i=(w_i-\wb)H_i(\sigma)+t_i$.

\begin{lemone}
For every $Q\in\R^M_+\setminus\{0\}$:
\begin{enumerate}[label=(\roman*)]
\item $\mathcal C(Q)>0$ and is attained at exact output by an industry with at most $M+K+1$ firm types;
\item every minimizer $\sigma_Q$ has $\Lambda(Q,\sigma_Q)$ nonempty, convex, and compact, the same for all minimizers; every supporting pair satisfies $p_k\le\bar c$ and $\sum_kp_kQ_k-\sum_i(w_i-\wb)\mu_i=\mathcal C(Q)$; conversely, a feasible industry with exact output and a supporting pair minimizes cost;
\item $\mathcal C$ is Lipschitz: $|\mathcal C(Q')-\mathcal C(Q)|\le\bar c\,\|Q'-Q\|_1$ for all $Q,Q'\in\R^M_+$, with $\mathcal C(0)=0$.
\end{enumerate}
If $Q_k=0$, no firm from $\cF_k^+$ fits in market $k$, support in $k$ affects only atomistic firms, and $p_k\in[0,\bar c]$.
\end{lemone}

\begin{proof}
We follow IKL, App.~A.1.1, indicating only the changes. Let $\cmin=\min\{r,\wb\}$.

\emph{Exact output.} We proceed market by market. Consider a feasible industry producing $x_k\ge Q_k>0$ in market $k$; any $\cF_k^+$ firm satisfies $q_f\le x_k$. Those with $q_f>Q_k$ are scaled down along their composition ray to produce $Q_k$; the scale exists by continuity and $F(0)=0$ (no monotonicity is required) and is chosen measurably as the first scale that reaches the target, as in IKL. Since $\min\{q_f,Q_k\}\ge(Q_k/x_k)\,q_f$ and atomistic firms do not change, the resulting output $x'_k$ satisfies $x'_k\ge Q_k$; multiplying the market's activity weights by $Q_k/x'_k\le1$ yields exact output. Caps are preserved, and the use of no human type increases. If $Q_k=0$, the market's activities are removed. If $x_k>Q_k$, the cost falls strictly (a firm is scaled down or the weights are reduced), so every minimizer produces exactly $Q$. Since each firm belongs to a single market, the others do not change.

\emph{Set of activities and cone.} Separate normalized composition $v\in\Delta(\cY)$ (with human and machine labels) from scale $m\ge0$, and write $b(m,v)=F(mv)/m$ for $m>0$, $b(0,v)=b_0(v)$ (the continuous extension in Assumption~\ref{ap:as:tech}(i)), and $c(v)=\wb\,h(v)+r\,a(v)$. Recipes with $c(v)>\bar c\,b(m,v)$, whose output can be obtained more cheaply with atomistic AI-only firms, are discarded. If an undiscarded recipe of positive scale fits in $Q_k$, then $\cmin m\le m\,c(v)\le\bar cF(mv)\le\bar cQ_k$, which bounds the scale. Let $A_{Q,k}$ be the compact set of IKL for market $k$ (scale $m\in[0,\bar cQ_k/\cmin]$, $mv^H\le\mu$, $F(mv)\le Q_k$, $c(v)\le\bar c\,b(m,v)$) and $A_Q=\bigsqcup_kA_{Q,k}$, compact as a finite union of compact sets. Cone generators $K_Q\subset\R^{M+K+1}$ are $g_k(m,v)=\big(e_k\,b(m,v),\ (v^H(\{y^i\}))_i,\ c(v)\big)$, with $e_k$ the unit vector of market $k$. A coefficient $t$ is the total input mass: the intensity $t/m$ of the positive-scale firm if $m>0$, atomistic intensity $t$ if $m=0$. As $c(v)\ge\cmin>0$, a bound on cost bounds the coefficients, and the compactness of the generators makes $K_Q$ closed; the integrals of industries with finite cost belong to the cone, by approximation with finite combinations and closedness.

\emph{Step 1 (attainment).} $\mathcal C(Q)=\min\{z:(x,H,z)\in K_Q,\ x\ge Q,\ H\le\mu\}$. With the feasible bound $z\le\bar c\sum_kQ_k$, the relevant set is compact and the minimum is attained; it is positive if $Q\ne0$, because output per unit of input is bounded and every input is costly. The conic version of Carathéodory's theorem in $\R^{M+K+1}$ gives at most $M+K+1$ generators, each of which implements a firm type (atomistic or of positive scale).

\emph{Step 2 (duality).} Take a point in the relative interior of $K_Q$, scale it until $H<\mu$, and add atomistic AI production in each market until $x>Q$; this yields a Slater point. The Lagrangian is
\[
\textstyle\sum_kp_kQ_k-\sum_i(w_i-\wb)\mu_i+z-\sum_kp_kx_k+\sum_i(w_i-\wb)H_i .
\]
Its infimum over the cone is finite if and only if there is support in each $A_{Q,k}$ (for each market generator $k$, $p_k\cdot$output $\le$ cost at wages $w$). Entry of atomistic AI in $k$ gives $p_k\le\bar c$, and therefore discarded recipes are also supported. Strong duality gives the identity, and complementary slackness yields equality for active recipes and the scarcity condition. Integrating the support inequalities establishes the converse. As all optimal primals have the same value, \emph{any} optimal dual satisfies complementary slackness with \emph{any} optimal primal: $\Lambda(Q,\sigma_Q)$ is the same set for all minimizers. The bounds $0\le p_k\le\bar c$ and $0\le(w_i-\wb)\mu_i\le\bar c\sum_kQ_k$ give boundedness, and the closed linear constraints give convexity and closedness. If $Q_k=0$, only the atomistic firms in that market matter and $p_k$ does not have to be unique.

\emph{Step 3 (Lipschitz).} If $Q'\ge Q$ componentwise, the definition of $\mathcal C$ (with $x\ge Q$) and entry of atomistic AI yield $0\le\mathcal C(Q')-\mathcal C(Q)\le\bar c\sum_k(Q'_k-Q_k)$. For any $Q,Q'$ with $R_k=\max\{Q_k,Q'_k\}$, $\mathcal C(Q')-\mathcal C(Q)\le\mathcal C(R)-\mathcal C(Q)\le\bar c\sum_k(Q'_k-Q_k)_+$; exchanging the roles of the two vectors gives the reverse inequality. This includes $Q=0$ with $\mathcal C(0)=0$.
\end{proof}

\begin{thmone}
Let $\sigma$ be an industry with $Q(\sigma)\ne0$. $(\sigma,w)$ is an equilibrium of the game with $M$ markets if and only if $\sigma$ is efficient and there exists $p\in\R^M_+$ with $(p,w)\in\Lambda(Q(\sigma),\sigma)$. Any efficient industry with nonzero output thus admits a contract equilibrium through its supporting prices; such an industry exists if some feasible recipe generates positive surplus, and atomistic viability $r/b_0(\delta_{y^M})<P_k(0)$ in some market is sufficient for this. The empty industry is feasible at zero cost but is not an active contract; an individual market with $Q_k=0$ poses no problem if $Q\ne0$.
\end{thmone}

\begin{proof}
We follow IKL, App.~A.1.2.

\emph{Competitive implementation.} A profitable recipe in market $k$ would be replicated by increasing its activity intensity without bound (the scale of each whole firm remains subject to the market-fit constraint); therefore, producer optimality requires support, only zero-profit recipes operate, and employment choices yield the scarcity condition. For the converse, $\cF$ is a standard Borel space because it is a finite union of standard Borel spaces, and recipes are assigned measurably as in IKL.

\emph{Accounting identity.} Equality for active recipes gives $\sum_kp_kQ_k=\int(ra_f+\sum_iw_in_i(f))\,d\sigma=\int C\,d\sigma+\sum_i(w_i-\wb)H_i(\sigma)$. With balanced transfers, $\sum_k\Pi_{0k}+\sum_i\Pi_i+t_E=W(\sigma)$.

\emph{Stability $\Leftrightarrow$ efficiency.} These are steps 1 and 2 in IKL (App.~A.1.2 and B.2), with Lemma~1$'$ in place of Lemma~1. In a stable contract the organizer receives $t_E=0$: if $t_E>0$ another inactive organizer copies the contract, gives each protected party its payoff, and obtains a positive payoff, which blocks. By the accounting identity, the surplus is then the sum of the protected parties' payoffs. An industry with more surplus is replaced by a cost minimizer at its output vector, which admits competitive implementation by Lemma~1$'$; the transfers give each protected party (consumers of each market and each type of human) their previous payoff, and the additional surplus to the entering organizer, which blocks. Conversely, for an efficient industry with support, take $t_i=-(w_i-\wb)H_i$, $t_E=0$ and the surplus for consumers; blocking would require more total surplus than the optimum. Transfers in each market need not coincide; they must respect participation and overall balance.

\emph{Existence.} Efficiency is equivalent to cost minimization at a vector $Q$ that maximizes $\sum_kU_k(Q_k)-\mathcal C(Q)$ over the compact box $\prod_k[0,D_k(0)]$; the maximum exists by the continuity of $\mathcal C$ (no convexity is required). If viability holds in market $k$, adding atomistic AI production in market $k$ starting from $Q=0$ increases the surplus, so the optimum is different from $0$. Lemma~1$'$ gives the supporting prices, and the previous step gives the equilibrium.
\end{proof}

\begin{remark}
With $M=1$ they reduce to IKL's Lemma~1 and Theorem~1 (Carathéodory gives $K+2$ generators, within the bound $K+3$ of IKL). In what follows, ``Theorem~1'' and ``Lemma~1'' refer to their versions for $M$ markets.
\end{remark}

\subsection{Proposition A: Identification of the Coordination Frontier}\label{ap:sec:A}

We work in the CES setting (Example~\ref{ap:ex:ces}) with $z_M>1-\phi $. $e(m,z):=d\ln F/d\ln m$ is the technological scale elasticity; it is not a KPI computable from a single observation of size and output (§\ref{ap:sec:model}, observables).

\begin{lemA0}
$\dfrac{d\ln a}{dm}(m,z)=\dfrac{(z-1)(1+m)+\phi }{(1+m)^2}$ and $e(m,z)=1+m\,\dfrac{d\ln a}{dm}$.
\begin{enumerate}[label=(\alph*)]
\item If $1-\phi <z<1$: $a(\cdot,z)$ increases strictly in $(0,m^*(z))$ and decreases strictly in $(m^*(z),\infty)$, with $m^*(z)=\phi /(1-z)-1$; $e=1$ at $m^*$, $e>1$ below it, and $e<1$ above it. In addition $G(z):=a(m^*(z),z)=e^{\phi -(1-z)}\big(\tfrac{1-z}{\phi }\big)^{1-z}$.
\item If $z\ge1$: $a(\cdot,z)$ grows strictly and $e>1$ for every $m>0$; $a\to\infty$ if $z>1$, and $a\uparrow e^\phi $ if $z=1$.
\item $G(z)\to e^\phi $ when $z\to1^-$, and $z\mapsto m^*(z)G(z)$ is strictly increasing in $(1-\phi ,1)$.
\item $e(m,z)=\dfrac{1+mz}{1+m}+\dfrac{\phi m}{(1+m)^2}>0$ for $m>0$ and $z>0$, so that $S(\cdot,z)$ is strictly increasing; as $S(m,z)\sim e^\phi m^z$, it is also unbounded.
\item If $z\le1-\phi $, $a(\cdot,z)$ is decreasing, the average product is maximized at the atomistic scale, and $G(z):=1$ by extension; the formula of (a) is not valid there.
\end{enumerate}
\end{lemA0}

\begin{proof}
$\ln a=(z-1)\ln(1+m)+\phi m/(1+m)$; differentiating gives the formula, whose sign is that of $(z-1)(1+m)+\phi $. It vanishes at $1+m=\phi /(1-z)$ if $z<1$ and is positive for all $m$ if $z\ge1$. Substituting $1+m^*=\phi /(1-z)$ and $\phi m^*/(1+m^*)=\phi -(1-z)$ gives $G$. The limit of $G$ follows from $x^x\to1$ when $x\to0^+$. Finally, $m^*$ is increasing in $z$, and $G(z)=\max_ma(m,z)$ is increasing because $a(m,\cdot)$ is increasing for each $m>0$. (d) $e=1+m\frac{(z-1)(1+m)+\phi }{(1+m)^2}=\frac{1+mz}{1+m}+\frac{\phi m}{(1+m)^2}$; with $e>0$, $d\ln S/d\ln m>0$. (e) If $z\le1-\phi $, $(z-1)(1+m)+\phi \le(z-1)+\phi \le0$ for all $m\ge0$, and $a(0^+,z)=1$.
\end{proof}

\begin{propA}
In the CES setting:
\begin{enumerate}[label=(A\arabic*)]
\item Let $k$ be a market that satisfies viability $c_M<P_k(0)$ (weaker than the atomistic viability of IKL, which implies it), with $N_k\to\infty$ (the others fixed). If $z_M<1$, the largest firm becomes negligible relative to the market, and if $z_M>1$, the relaxed concentration tends to 1 (IKL's Prop.~3 with $\gamma^M=z_M$, extended to several markets). Under viability, the internal price tends to $c_M=r/(L_MG(z_M))>0$ if $z_M<1$, to $r/(L_Me^\phi )>0$ if $z_M=1$ and to $0$ if $z_M>1$ (Lemma~P). Therefore, $\ind\{\lim p_k=0\}=\ind\{z_M>1\}$ in every viable case, including $z_M=1$. When $z_M\neq1$, limiting concentration also identifies the frontier without information on human capabilities. Relaxed concentration measures recipe capacities with divisible activity weights; it is not automatically the index of an industry with an integer number of firms. This identification is asymptotic: if the limits are observed along a sequence of markets of increasing scale, their value determines $J_S$; this does not imply that data from a single finite market identify it on its own. Part (3) gives a pointwise route with additional observation of the elasticity and of $\phi$.
\item In a market with equilibrium output $Q>0$, no atomistic AI-only firm is active. Every active AI-only firm operates at $m=\min\{m^*(z_M),m_{\mathrm{fit}}(Q)\}$ if $z_M<1$ and at $m=m_{\mathrm{fit}}(Q)$ if $z_M\ge1$. We adopt the convention $m^*(z)=+\infty$ for $z\ge1$, when average product has no finite maximizer. Here $m_{\mathrm{fit}}(Q)$ is the unique solution of $L_MS(m_{\mathrm{fit}},z_M)=Q$. Its elasticity is $e=1$ if $m^*\le m_{\mathrm{fit}}$ and $e>1$ otherwise. Thus, the empirical signature of supercooperation (market-capped firms, $e>1$) already appears in the band $z_c(Q)<z_M<1$, where $z_c(Q)$ is the unique solution of $L_Mm^*(z)G(z)=Q$. Moreover, $Q\,(1-z_c(Q))\to\phi e^{\phi }L_M$ as $Q\to\infty$.
\item For any active AI-only firm with size $m$ and scale elasticity $e$, if $e$ and $\phi $ are observed (or $e=1$ because the firm operates at its preferred size):
\[
z_M=1+(1+m)\Big[\frac{e-1}{m}-\frac{\phi }{(1+m)^2}\Big].
\]
\end{enumerate}
\end{propA}

\begin{proof}
(1) In the CES setting, $\gamma^M=z_M$. IKL prove concentration with a single market; we extend it to market $k$ with the rest fixed. Lemma~P (step~0) gives $Q_{k,N}\to\infty$. If $z_M<1$, support and equality for active recipes give $C(f)/q_f\le p_k\le\bar c$ for almost every active firm in market $k$, and IKL's Lemma~2 (App.~A.2.3) bounds its scale and output uniformly, with a bound that depends on the total human mass but not on $N_k$. Then $\operatorname{ess\,sup}_{f\in\cF_k^+}q_f/Q_{k,N}\to0$, and also the relaxed concentration, because $\int_{\cF_k^+}(q_f/Q_{k,N})^2d\sigma_N\le\operatorname{ess\,sup}q_f/Q_{k,N}$. If $z_M>1$, let $\alpha=1/z_M$. As in IKL's Lemma~3, a single AI-only firm produces $Q_{k,N}$ at cost $(c_*+o(1))Q_{k,N}^\alpha$. It does not use humans, so it can replace the activities of market $k$ without altering other markets, releasing human supply; by overall optimality, the cost of market $k$ does not exceed that value. The lower bound $C(f)\ge(c_*-\eps)q_f^\alpha$ for large firms remains valid, because each firm uses at most the total human mass; small activities provide a share of output that tends to zero; and the inequality $s^\alpha-s\ge(1-\alpha)s(1-s)$ in $[0,1]$ gives limiting concentration equal to one, without assuming an exogenous allocation of humans to markets. The price part is Lemma~P.

(2) By Lemma~A0(d), $S(\cdot,z_M)$ is strictly increasing and unbounded, so $m_{\mathrm{fit}}(Q)$ exists and is unique. If $z_M>1-\phi $, a sufficiently small positive-scale firm fits in the market and has $a(m,z_M)>a(0,z_M)=1$; replacing an atomistic AI-only firm with it would strictly reduce cost, so no atomistic AI-only firm is active. By Theorem~1, an efficient industry minimizes the cost of its output. Suppose an active AI-only firm operates at size $m\le m_{\mathrm{fit}}$ with $a(m,z_M)<a(\hat m,z_M)$, where $\hat m:=\argmax_{0<m'\le m_{\mathrm{fit}}}a(m',z_M)$. Replacing its mass with firms of size $\hat m$, with the weight adjusted to preserve output, strictly reduces cost (unit cost $r/(L_Ma)$). This replacement is feasible since it uses no humans and $\hat m$ fits, contradicting efficiency. By Lemma~A0, $\hat m=\min\{m^*,m_{\mathrm{fit}}\}$ if $z_M<1$ and $\hat m=m_{\mathrm{fit}}$ if $z_M\ge1$. The sign of $e-1$ is that of $d\ln a/dm$ (Lemma~A0). The band is $\{z<1: m^*(z)>m_{\mathrm{fit}}\}=\{z<1:L_Mm^*(z)G(z)>Q\}$, an interval $(z_c,1)$ by the monotonicity of Lemma~A0(c): in $(1-\phi ,1)$, $L_Mm^*G$ goes from zero to infinity. If coordination is restricted to the box $\cY$, the admissible band is its intersection with the box. As $m^*(z)(1-z)=\phi -(1-z)\to\phi $ and $G\to e^\phi $, we have $Q(1-z_c)=L_Mm^*(z_c)G(z_c)(1-z_c)\to\phi e^\phi L_M$.

(3) The expression of $e$ in Lemma~A0 is affine in $z$; solving for it gives the formula. The claim is conditional on observing $e$ and knowing $\phi $. A single observation of size and output does not identify $e$.
\end{proof}

\begin{lemP}[Large market prices]
CES setting with profiles in the box $\cY$, human mass $\mu_{\mathrm{tot}}$ and one or more markets. Let $k$ be a market with $N_k\to\infty$ (the others, fixed) and $(\sigma_N,p_N,w_N)$ a sequence of equilibria. Let $c_M:=\inf_{m>0}r/(L_Ma(m,z_M))$, which equals $r/(L_MG(z_M))$ if $z_M<1$, $re^{-\phi }/L_M$ if $z_M=1$ and $0$ if $z_M>1$. If $c_M<P_k(0)$:
\begin{enumerate}[label=(\arabic*)]
\item if $z_M<1$, $p_{k,N}\to c_M$;
\item if $z_M>1$, $p_{k,N}\to0$;
\item if $z_M=1$, $p_{k,N}\to re^{-\phi }/L_M$.
\end{enumerate}
\end{lemP}

\begin{proof}
\emph{Step 0 (production diverges).} There is an AI-only firm of finite size with unit cost $c<P_k(0)$. If $z_M=1$, the infimum is approached but not attained. Let $u_0>0$ with $P_k(u_0)>c$. For large $N_k$, replicating the recipe to produce $N_ku_0$ gives a surplus $N_k\int_0^{u_0}[P_k(u)-c]\,du>0$, of order $N_k$ (IKL, App.~A.2.3 and E.2). The other markets, which are fixed, provide bounded surplus, and $U_{k,N}(Q)\le P_k(0)Q$; if $Q_{k,N}$ were bounded along a subsequence, total surplus would be bounded too. Then $Q_{k,N}\to\infty$ (in fact, with a linear lower bound in $N_k$).

\emph{Step 1 (upper bound from support).} Fix $m>0$. An AI-only firm of size $m$ produces $L_Mm\,a(m,z_M)$. When $Q_{k,N}$ exceeds that amount, the firm fits in the market and support gives $p_{k,N}\le r/(L_Ma(m,z_M))$. Then $\limsup p_{k,N}\le\inf_mr/(L_Ma(m,z_M))=c_M$. This proves (2) completely and gives the upper bounds in (1) and (3); the lower bounds are established in steps 3 and 4.

\emph{Step 2 (the human contribution is bounded; $z_M<1$).} We claim that there exists $\beta<\infty$ such that for every firm $f$ with human mass $h_f$ (per unit of intensity for an atomistic firm),
\begin{equation}\label{ap:eq:beta}
C(f)\ \ge\ c_M\,(q_f-\beta h_f).
\end{equation}
\emph{Positive size.} Let $\nu=a\delta_{y^M}+\nu^H$ with $\nu^H\le\mu$. By the first variation (Assumption~\ref{ap:as:tech}(ii)) along $t\mapsto a\delta_{y^M}+t\nu^H$,
\[
F(\nu)-F(a\delta_{y^M})=\int_0^1\!\!\int D_yF(a\delta_{y^M}+t\nu^H)\,d\nu^H(y)\,dt\ \le\ \beta\,\nu^H(\cY),
\]
with $\beta:=\sup\{D_yF(\nu'):\nu'=a'\delta_{y^M}+\nu'^H,\ \nu'^H\le\mu,\ y\in\supp\mu\}$. Using IKL's formula (App.~E.2), which holds for $n$ tasks,
\[
D_yF=\frac Fm\Big[1+\frac{\nabla L\cdot(y_{1:n}-\bar y_{1:n})}{L}+\log(1+m)(y_*-z)+\frac{m(z-1)}{1+m}+\frac{\phi m}{(1+m)^2}\Big].
\]
In the box, all terms in brackets are bounded except $\log(1+m)(y_*-z)\le\overline y\log(1+m)$. In addition, $F/m=L(\bar y)a(m,z)\le\overline y\,e^{\phi }(1+m)^{z-1}$, and as $\nu'^H(\cY)\le\mu_{\mathrm{tot}}$, $z\le z_M+\Delta\mu_{\mathrm{tot}}/m$ with $\Delta:=\max\{0,\max_iy^i_*-z_M\}$. As $\log(1+m)/m\le1$, $(1+m)^{z-1}\le e^{\Delta\mu_{\mathrm{tot}}}(1+m)^{z_M-1}$. Therefore, $(F/m)\log(1+m)\le\mathrm{cte}\cdot(1+m)^{z_M-1}\log(1+m)$, which is bounded because $z_M<1$, and $\beta<\infty$. By the definition of $c_M$, $ra\ge c_MF(a\delta_{y^M})$, so $C(f)=\wb h_f+ra\ge c_MF(a\delta_{y^M})\ge c_M(q_f-\beta h_f)$.

\emph{Atomistic firms.} With human share $s_H$ and $L$ Lipschitz on the box (constant $\ell$), we have $q_f=L(\bar y)\le L_M+\ell\,\mathrm{diam}(\cY)\,s_H$ and $C(f)\ge r(1-s_H)\ge c_ML_M(1-s_H)$, because $c_M\le r/L_M$ (since $a(0^+,z)=1$). Taking $\beta\ge\ell\,\mathrm{diam}(\cY)+L_M$ gives \eqref{ap:eq:beta}.

\emph{Human-only firms.} If $a=0$, the expression involving $F/m$ is undefined at $t=0$; one integrates over $[\eta,1]$ and lets $\eta\downarrow0$, using the continuity of $F$ and the uniform bound.

\emph{Stronger form.} Since $C(f)=\wb h_f+ra_f$ and $ra_f\ge c_MF(a\delta_{y^M})\ge c_M(q_f-\beta h_f)$, we also have
\begin{equation}\label{ap:eq:beta2}
C(f)\ \ge\ c_M\,q_f+(\wb-c_M\beta)\,h_f,
\end{equation}
for firms of positive scale. For atomistic firms, the output is the zero-scale limit and not $F(a\delta_{y^M}+\nu^H)$: with $a_f=1-h_f$, the previous estimate gives $q_f\le L_M+\ell\,\mathrm{diam}(\cY)h_f$ and $ra_f\ge c_ML_M(1-h_f)$, then $ra_f\ge c_M[q_f-(L_M+\ell\,\mathrm{diam}(\cY))h_f]$; adding $\wb h_f$ and using $\beta\ge L_M+\ell\,\mathrm{diam}(\cY)$ gives \eqref{ap:eq:beta2}. Thus, \eqref{ap:eq:beta2} applies to all recipes. It is used in Remark~\ref{ap:rem:Cuneq} and Proposition~C(3).

\emph{Step 3 (lower bound from equality for active recipes).} Integrating the equality for active recipes over $\cF_k$ and using $w\ge\wb$ and \eqref{ap:eq:beta},
\[
p_{k,N}Q_{k,N}=\int_{\cF_k}\Big(ra_f+\sum_iw_in_i(f)\Big)d\sigma_N\ \ge\ \int_{\cF_k}C\,d\sigma_N\ \ge\ c_M\big(Q_{k,N}-\beta\mu_{\mathrm{tot}}\big),
\]
so that $p_{k,N}\ge c_M(1-\beta\mu_{\mathrm{tot}}/Q_{k,N})\to c_M$, using $\int_{\cF_k}h_f\,d\sigma_N\le\mu_{\mathrm{tot}}$. Together with step 1, this proves (1).

\emph{Step 4 (critical case $z_M=1$).} Step~1 gives $\limsup p_{k,N}\le c_M=re^{-\phi }/L_M$. For the lower bound, the estimate in step~2 is no longer uniform, but gives $D_yF(\nu)\le B[1+\ln(1+m)]$, since $(1+m)^{z-1}\le e^{\Delta\mu_{\mathrm{tot}}}$. In any active positive-scale firm in market $k$, since equilibrium wages do not fall below $\wb$,\[\cmin m_f\le C(f)=\wb h_f+ra_f\le\textstyle\sum_iw_{i,N}n_i(f)+ra_f=p_{k,N}q_f\le\bar cQ_{k,N},\]by equality for active recipes, the market-fit condition, and $p_{k,N}\le\bar c$; along the path along which humans are added, size does not exceed $m_f$. One can then take
\[
\beta_N=B'\Big[1+\ln\Big(1+\tfrac{\bar c}{\cmin}Q_{k,N}\Big)\Big],
\]
with $B'$ independent of $N$ (including the atomistic bound), and step~3 gives $p_{k,N}\ge c_M(1-\beta_N\mu_{\mathrm{tot}}/Q_{k,N})$. As $\beta_N=O(\ln Q_{k,N})$ and $Q_{k,N}\to\infty$, $\liminf p_{k,N}\ge c_M$, which proves (3).
\end{proof}

\begin{remark}
(a) Check against IKL (App.~E.4): for their minimal AGI ($\theta=59/35$, $z_M=547/700$), $r/(L_MG(z_M))=1/(1.685714\times2.93511)=0.202112$, which corresponds to the unit cost they report. (b) The condition $c_M<P_k(0)$ is sufficient to ensure $Q_{k,N}\to\infty$; steps 1--4 prove price convergence once that divergence is secured. It has not been shown to be necessary in all economies. Without it, one cannot rule out that the market is served by humans with bounded output: there can be profitable mixed firms even if no AI-only firm is. With truncated linear demand $P_{k,N}(Q)=(P_k(0)-\kappa Q/N)_+$, on the relevant range $U_{k,N}(Q)=P_k(0)Q-\kappa Q^2/(2N)$. If $z_M<1$ and $c_M=P_k(0)$, step~2 and the nonnegativity of efficient surplus give $0\le B_0+c_M\beta\mu_{\mathrm{tot}}-\kappa Q^2/(2N)$, with $B_0$ a bound from the other markets that is independent of $N$; then $Q=O(\sqrt N)$. In the critical case, with $\beta_N=O(1+\ln(1+Q))$, one obtains $Q^2\le C\,N[1+\ln(1+Q)]$ and, as $Q=O(N)$, $Q=O(\sqrt{N\ln N})$. These bounds do not prove that output is bounded or that only human firms are active. Nor can positive prices be deduced in markets without output, where $p_k=0$ is admissible. With $z_M\le1$ and $Q_k>0$, output per unit of input is bounded and equality for active recipes bounds the price below by a positive constant, but that does not characterize the limit. (c) Limiting concentration still excludes $z_M=1$, as in Prop. 3 of IKL; the price criterion does not need this exclusion. (d) Concentration in a small niche does not prove supercooperation: with $N=1$ and $L_M=5$, the band of (2) begins at $z_M\approx0.86$ at the latest.
\end{remark}

\subsection{Theorem B: Non-identification of Competence}\label{ap:sec:B}

We work under Assumption~\ref{ap:as:fm}, with $n$ tasks and $M$ markets. Let $G$ be a group of permutations of $\{1,\dots,n\}$; it acts on task vectors by $(g\cdot x)_d=x_{g^{-1}(d)}$ and leaves coordination fixed.

\begin{assumption}[Symmetry]\label{ap:as:sym}
\begin{enumerate}[label=(G\arabic*)]
\item The population is $G$-symmetric: for each type $i$ and each $g\in G$ there is a type $g(i)$ with $y^{g(i)}_{1:n}=g\cdot y^i_{1:n}$, $y^{g(i)}_*=y^i_*$ and $\mu_{g(i)}=\mu_i$. Since profiles are distinct, this defines an action of $G$ on the types, whose orbits we denote $O$.
\item AI is $G$-invariant: $\theta_{g(d)}=\theta_d$ for all $g,d$.
\item The aggregator $L$ is $G$-invariant ($L(g\cdot x)=L(x)$), continuous and quasiconcave. For the strict part, strictly quasi-concave: $L(\lambda x+(1-\lambda)x')>\min\{L(x),L(x')\}$ if $x\neq x'$ and $\lambda\in(0,1)$.
\item $S(\cdot,z)$ is continuous, $S(0,z)=0$ and strictly increasing.
\end{enumerate}
\end{assumption}

In the CES setting, (G3) and (G4) hold for any $G$; moreover, $L$ is concave. We define the \emph{orbit mean} $\hat y^O:=|O|^{-1}\sum_{i\in O}y^i_{1:n}$, which is $G$-invariant. A firm is \emph{symmetric} if $n_i(f)$ is constant in each orbit.

\begin{thmB}
Let $\Pi$ and $\Pi'$ be two $G$-symmetric populations with the same orbits, masses and coordinations and the same orbit means $\hat y^O$ (individual profiles may differ), with the same $G$-invariant AI and the same costs and demands. Then:
\begin{enumerate}[label=(\arabic*)]
\item there is an efficient industry made up of symmetric firms, and the set of those industries is the same in $\Pi$ and $\Pi'$;
\item for any common symmetric efficient industry $\sigma$ there is at least one pair $(p_\sigma,w_\sigma)$, with $w_\sigma$ constant in each orbit, which belongs both to $\Lambda_\Pi(Q(\sigma),\sigma)$ and to $\Lambda_{\Pi'}(Q(\sigma),\sigma)$; that is, the order of the quantifiers is $\forall\sigma\ \exists(p_\sigma,w_\sigma)$. By Theorem~1, $\Pi$ and $\Pi'$ are observationally equivalent;
\item every KPI takes the same value in that common equilibrium;
\item If $L$ is strictly quasi-concave, $\wb>0$ and $r>0$, in any efficient industry almost every firm has $G$-invariant mean competencies $\bar y_{1:n}$.
\end{enumerate}
\end{thmB}

\begin{lemma}[Symmetrization does not reduce output]\label{ap:lem:1g}
For $g\in G$, let $g\cdot f$ be the firm with $n_{g(i)}(g\cdot f)=n_i(f)$ and $a_{g\cdot f}=a_f$, and let $\bar f:=|G|^{-1}\sum_{g}g\cdot f$. So $\bar f$ is symmetric, has the same size, the same mean coordination and the same cost as $f$, and $q(\bar f)\ge q(f)$; the inequality is strict if $L$ is strictly quasi-concave and $\bar y(f)$ is not $G$-invariant.
\end{lemma}

\begin{proof}
By (G1)--(G2), $\bar y_d(g\cdot f)=m^{-1}[\sum_in_iy^{g(i)}_d+a\theta_d]=m^{-1}[\sum_in_iy^i_{g^{-1}(d)}+a\theta_{g^{-1}(d)}]=(g\cdot\bar y(f))_d$. As $\bar y$ is linear in composition, $\bar y(\bar f)=|G|^{-1}\sum_gg\cdot\bar y(f)$. By invariance, all points $g\cdot\bar y(f)$ have the same value of $L$, and quasiconcavity (extended to finite combinations by induction) gives $L(\bar y(\bar f))\ge L(\bar y(f))$. With strict quasi-concavity and not all equal points, the inequality is strict: by induction, separating one point that differs from the average of the others. Mean coordination is preserved because $y^{g(i)}_*=y^i_*$, and so are mass and cost. The symmetry of $\bar f$ follows from $n_i(\bar f)=|O_i|^{-1}\sum_{j\in O_i}n_j(f)$ (by the orbit--stabilizer relation). As $S$ depends only on $(m,\bar y_*)$, $q(\bar f)\ge q(f)$. For atomistic firms, $q=L(\bar y_{1:n})\,s_0(\bar y_*)$. Symmetrization preserves $\bar y_*$ and hence $s_0$; the strict argument carries over because $s_0>0$.
\end{proof}

\begin{lemma}[A symmetric optimum exists]\label{ap:lem:2g}
In each economy there is an efficient industry made up of symmetric firms. Under the conditions of part (4), in every efficient industry almost every firm has $\bar y$ $G$-invariant.
\end{lemma}

\begin{proof}
Let $\sigma$ be efficient. For $g\in G$, the image $g_\#\sigma$ is feasible: it uses of type $g(i)$ what $\sigma$ used of type $i$, and $\mu_{g(i)}=\mu_i$; each firm produces the same output and fits in its market. Moreover, $W(g_\#\sigma)=W(\sigma)$. The average $\hat\sigma=|G|^{-1}\sum_gg_\#\sigma$ is feasible because the outputs coincide in each market. It is efficient because $W$ is concave in $\sigma$ (each $U_k$ is concave and $Q$ is linear), and it is invariant under $G$.

Let $T(f)$ be firm $\bar f$ scaled down to produce $q(f)$. If $f\in\cF^+$, use the composition of $\bar f$ and size $m'\le m$ such that $L(\bar y(\bar f))S(m',\bar y_*)=q(f)$, which exists by (G4) and Lemma~\ref{ap:lem:1g}; if $f\in\cF^0$, $\bar f$ with the intensity multiplied by $q(f)/q(\bar f)\le1$. In both cases $T(f)$ uses a fraction $\kappa_f\le1$ of the factors of $\bar f$ ($\kappa_f=m'/m$ in $\cF^+$ and $\kappa_f=q(f)/q(\bar f)$ in $\cF^0$), which in turn uses the same factors as $f$. An ordinary image measure does not reflect the reduction of atomistic weights, so we define, for every Borel set $B$ of labeled recipes,
\[
\sigma^*(B)=\int_{\cF^+}\ind_B(T(f))\,d\hat\sigma(f)+\int_{\cF^0}\kappa_f\,\ind_B(\bar f)\,d\hat\sigma(f).
\]
$\sigma^*$ produces the same in each market and respects the caps. It also respects supply: the mass of type $i$ it uses is $\int\kappa_fn_i(\bar f)\,d\hat\sigma\le|O_i|^{-1}\sum_{j\in O_i}H_j(\hat\sigma)=H_i(\hat\sigma)\le\mu_i$, where equality uses the invariance of $\hat\sigma$. Its cost is not higher. Hence $\sigma^*$ is efficient and is made up of symmetric firms.

Strict part: if a positive mass of firms had $\bar y$ not invariant, $\kappa_f<1$ in them and, as $C(f)>0$, the cost would fall strictly, contradicting the efficiency of $\hat\sigma$. As $\sigma\le|G|\,\hat\sigma$, they are not in $\sigma$ either.
\end{proof}

\begin{lemma}[Reduction]\label{ap:lem:3g}
If $f$ is symmetric with mass $N_O$ in each orbit, $\bar y_d(f)=m^{-1}\big[\sum_ON_O\hat y^O_d+a\theta_d\big]$ and $\bar y_*(f)=m^{-1}\big[\sum_ON_Oy^O_*+az_M\big]$. Therefore, the efficient symmetric industries of $\Pi$ and $\Pi'$ coincide.
\end{lemma}

\begin{proof}
The first part follows from $n_i=N_O/|O|$ in each orbit. Let $\Sigma_{\mathrm{sim}}$ be the set of feasible industries of symmetric firms. Their feasibility (supplies by type, equal within each orbit, and caps, which depend only on outputs) and the surplus over them are the same in $\Pi$ and $\Pi'$. By Lemma~\ref{ap:lem:2g}, $\max_\Sigma W_\Pi=\max_{\Sigma_{\mathrm{sim}}}W_\Pi=\max_{\Sigma_{\mathrm{sim}}}W_{\Pi'}=\max_\Sigma W_{\Pi'}$, and the maximum is attained by the existence result of Theorem~1. Hence the symmetric maximizers coincide.
\end{proof}

\begin{lemma}[Invariant wages]\label{ap:lem:4g}
Let $\sigma$ be a common symmetric efficient industry. There exists a pair $(p,w)$ in $\Lambda_\Pi(Q(\sigma),\sigma)$ with $w$ constant in each orbit, and every such pair also belongs to $\Lambda_{\Pi'}(Q(\sigma),\sigma)$, and conversely.
\end{lemma}

\begin{proof}
\emph{Existence.} $\Lambda_\Pi$ is not empty (Lemma~1) and is convex. $G$ acts on wages through $(g\cdot w)_{g(i)}=w_i$. If $(p,w)\in\Lambda_\Pi$, then $(p,g\cdot w)\in\Lambda_\Pi$. Supporting $f$ at wages $g\cdot w$ is equivalent to supporting $g^{-1}\cdot f$ at wages $w$, with the same output and market-fit condition; equality for active firms is preserved because active firms are symmetric and therefore fixed by $G$; and so is scarcity, because uses and masses are equal within each orbit. Averaging over $G$ gives a pair with $w$ constant in each orbit.

\emph{Equality.} Let $(p,w)$ be such a pair in $\Lambda_\Pi$. Equality for active recipes and scarcity depend only on $\sigma$, which is common, and on the outputs of symmetric firms, which agree across economies by Lemma~\ref{ap:lem:3g}. Both conditions therefore hold in $\Pi'$. For support in $\Pi'$, take any $f$ in the domain, i.e., atomistic or with $q'(f)\le Q_k$. By Lemma~\ref{ap:lem:1g} in $\Pi'$ and Lemma~\ref{ap:lem:3g}, $q'(f)\le q'(\bar f)=q(\bar f)$, and $C_w(\bar f)=C_w(f)$ because $w$ is constant in the orbits and $\bar f$ preserves mass by orbit. If $f$ is atomistic, $\bar f$ is too, and $p_kq'(f)\le p_kq(\bar f)\le C_w(\bar f)=C_w(f)$. If $f\in\cF^+$, let $\tilde f$ be the firm $\bar f$ scaled down to produce $q'(f)\le Q_k$: it fits, so support in $\Pi$ gives $p_kq'(f)=p_kq(\tilde f)\le C_w(\tilde f)=\kappa C_w(\bar f)\le C_w(f)$, with $\kappa\le1$. By symmetry between $\Pi$ and $\Pi'$, the converse also holds.
\end{proof}

\begin{proof}[Proof of Theorem~B]
(1) and (4) are Lemmas~\ref{ap:lem:2g} and~\ref{ap:lem:3g}. (2) is Lemma~\ref{ap:lem:4g} together with Theorem~1. (3) holds because KPIs are functions of $(\sigma,p,w)$, and, with the same labels, the demand price $P_k(Q_k)$ also coincides.
\end{proof}

\begin{remark}[What has been shown]
The theorem gives the existence of a common equilibrium and the coincidence of efficient symmetric industries; it does not state that the sets of \emph{all} equilibria coincide. Strict quasiconcavity forces $G$-invariant means, not necessarily equal masses by type within each orbit. Observational equivalence only requires a common equilibrium, which is enough to rule out identification. The result is strong in another sense: the two economies share the full industry, wages and internal prices, not just a few aggregates.
\end{remark}

\begin{corollary}[Two tasks]\label{ap:cor:B1}
Let $n=2$ and $G=\{\mathrm{id},(1\,2)\}$, with programmers $(h,l)$ and writers $(l,h)$ of the same coordination and mass, coordinators $(c,c)$ and AI with $\theta_1=\theta_2$. Two populations with the same sum $h+l$ are observationally equivalent. If $L$ is concave, as specialization $h-l$ increases with the same sum, $\Lb$ does not increase and the best human does not decrease (Corollary~\ref{ap:cor:B2}, with $t$ proportional to $h-l$).
\end{corollary}

\begin{example}[Two tasks with IKL population]\label{ap:ex:B1}
With the harmonic mean and the population in IKL's example (Sec.~2.1 and Table~1), six programmers, six writers and two coordinators, with competencies $(1,1)$, $(9,1)$ and $(8,2)$ give $\Lb=59/35\approx1.69$ versus $101/35\approx2.89$, the same $\Zb=547/700$ and best human $9$ versus $8$. Thus: if $\Zb\le z_M<1$ and $59/35\le\theta<101/35$, the economy with $(9,1)$ is in minimal AGI and the one with $(8,2)$ is pre-AGI; if $8<\theta\le9$ and $z_M\le1$, the one with $(8,2)$ is supercompetent and the one with $(9,1)$ is not (with $\theta=9$ there is no strict dominance). In both cases, the two economies share an equilibrium.
\end{example}

\begin{corollary}[Specialization with the same means]\label{ap:cor:B2}
Let $\delta^i:=y^i_{1:n}-\hat y^{O(i)}\in\R^n$ and let $\Pi_t$ be the population with competencies $y^i_{1:n}(t)=\hat y^{O(i)}+t\,\delta^i$ and coordinations $y^i_*(t)=y^i_*$, for $t$ in a set $\mathcal T\subset(0,\infty)$ in which the profiles are in the box and are distinct from each other. All the $\Pi_t$, $t\in\mathcal T$, are observationally equivalent; the best human $b_d(t)$ is nondecreasing in $t$; and if $L$ is concave, $\Lb(t)$ is nonincreasing in $t$.
\end{corollary}

\begin{proof}
As $g\cdot\delta^i=\delta^{g(i)}$, each $\Pi_t$ is $G$-symmetric with the same orbit means, and it suffices to apply Theorem~B. We exclude $t=0$ because the members of an orbit then have the same profile, which contradicts the assumption of distinct profiles (which identifies occupations with the points of $\cY$); for the same reason, values $t$ at which profiles from different orbits coincide are excluded. In the monotonicity argument, $h_O(0)$ is only an algebraic quantity. Within an orbit, $\sum_{i\in O}\delta^i_d=0$, so $\max_{i\in O}\delta^i_d\ge0$ and $\max_{i\in O}y^i_d(t)=\hat y^O_d+t\max_{i\in O}\delta^i_d$ is nondecreasing; $b_d(t)$ is the maximum over orbits of these functions. For $\Lb$, let $h_O(t)=\sum_{i\in O}L(\hat y^O+t\delta^i)$. By Jensen, $h_O(t)\le|O|L(\hat y^O)=h_O(0)$. For $0\le s<t$, the point $\hat y^O+s\delta^i$ is the convex combination $(1-s/t)\hat y^O+(s/t)(\hat y^O+t\delta^i)$, so, by concavity, $h_O(s)\ge(1-s/t)h_O(0)+(s/t)h_O(t)\ge h_O(t)$. Adding over orbits with weights $\mu$ gives the result.
\end{proof}

\begin{example}[Three tasks]\label{ap:ex:B3}
With $G=S_3$, the harmonic mean and an $S_3$-invariant AI ($\theta_1=\theta_2=\theta_3$), the specialists $(9,1,1)$, $(1,9,1)$, $(1,1,9)$ and $(7,2,2)$, $(2,7,2)$, $(2,2,7)$, with the same masses and coordinations within each population and between the two populations, have the same orbit mean, $11/3$ in each task, and share an equilibrium. However, the best human is $9$ versus $7$ and the individual competence is $27/19\approx1.42$ versus $21/8=2.625$.
\end{example}

\begin{remark}[Scope and limits of Theorem~B]\label{ap:rem:Bscope}
(a) AI may be uneven \emph{across} task orbits; unevenness \emph{within} an orbit prevents the theorem from applying (which does not imply that economies are necessarily distinguishable). (b) (G1) requires equal masses within each orbit. (c) If $G$ is trivial, the theorem says nothing. (d) Only the quasi-concavity of $L$ is used; concavity is needed only for the monotonicity of $\Lb$. (e) Interpretation: the market sees the means of each group of interchangeable tasks, not how skills are distributed across people, and human thresholds depend on that distribution.
\end{remark}

\begin{remark}[IKL's definition of minimal AGI, Sec.~4.3]\label{ap:rem:hull}
With symmetric two-task AI, the diagonal points of the convex hull of $\{(h,l,s),(l,h,s),(c,c,s_C)\}$ form the segment between $(\bar S,\bar S,s)$ and $(c,c,s_C)$, with $\bar S=(h+l)/2$. They depend only on $h+l$, so under that definition Theorem~B says nothing about minimal AGI (which is also a set of measure zero in the plane $(\theta,z_M)$). The supercompetent and ASI regimes depend on the best human under either definition.
\end{remark}

\subsection{Proposition \texorpdfstring{B$'$}{B'}: Displaced Humans}\label{ap:sec:Bp}

\begin{propBp}
Let $\Pi$ and $\Pi'$ be two populations with the same masses by occupation and arbitrary human capability profiles. They share the same AI, costs, and demands. Suppose that in both economies no efficient industry employs humans. Then: (1) the sets of equilibrium industries coincide; (2) in every equilibrium of either, $w_i=\wb$ for all $i$ and the internal price of each market with $Q_k>0$ is $p_k=ra_f/q_f$ for its active AI-only firms, and is equal in both; (3) the sets of equilibrium values of the KPIs, excluding prices in markets without output, coincide; (4) if some efficient industry has positive output, the two economies share a complete observable tuple $(\sigma,p,w)$, with $p_k=0$ in markets without output, and are observationally equivalent.
\end{propBp}

\begin{proof}
Let $\Sigma_0$ be the set of feasible industries without humans: their feasibility and their surplus do not depend on human profiles. Let $V=\max_{\Sigma_0}W$. By hypothesis, all efficient industries of $\Pi$ are in $\Sigma_0$, so $\max_\Sigma W_\Pi=V$ and the set of efficient industries of $\Pi$ is $\{\sigma\in\Sigma_0:W(\sigma)=V\}$, which is also that of $\Pi'$. The maximum is attained by Theorem~1. Let $(\sigma,p,w)$ be an equilibrium of either. Since no human type is fully employed, scarcity gives $w_i=\wb$. In a market with $Q_k>0$ there is a positive mass of active firms, all AI-only, and equality for active firms gives $p_k=ra_f/q_f$. Thus, the prices of the markets with output are determined by $\sigma$. For each common efficient industry, Lemma~1$'$ gives supporting prices in each of the two economies, and by Theorem~1$'$ it is an equilibrium industry in both; their wages are $\wb$ and the prices of active markets coincide. This proves (1)--(3). For (4): in a market without output there are no active firms, and support reduces to inequalities with a zero left-hand side when $p_k=0$, so $p_k=0$ is always admissible; the tuple with those prices is common.
\end{proof}

\begin{corollary}
Under the assumptions of Proposition~B$'$, any human-relative frontier (best human or average human) separating $\Pi$ from $\Pi'$ is not identified from market data. No symmetry assumption is required.
\end{corollary}

\begin{example}[Numerical computation]
The solver provides evidence without certifying that \emph{no} efficient industry employs humans. For AI $(16.97;\,8.49)$, $z_M=0.95$, $\wb=0.6$, and $N=5$, the regime is minimal AGI at $(9,1)$ and supercompetent at $(8,2)$, with no humans employed and identical KPIs.
\end{example}

\begin{remark}
(a) Necessary condition for displacement in the deep market with $z_M<1$: no marginal human is profitable in an AI-only firm, $r\,[1+\sum_dL_M(y^i_d-\theta_d)/(2\theta_d^2)+\ln(1+m^*)(y^i_*-z_M)]\le\wb$ for all $i$ (harmonic mean, two tasks). The condition also requires that the AI-only firm at its preferred size be feasible and that the employment variation considered be admissible. With a single human type, Prop.~5(i) of IKL also makes it sufficient under its full assumptions (average product strictly concave in the human share, and feasible, unique, and uniformly bounded preferred scales), not by the marginal inequality alone. (b) \emph{Displacement is not superiority}: it depends on relative costs, not on AI outperforming the best human.
\end{remark}

\subsection{Proposition \texorpdfstring{B$''$}{B''}: AI Prior to Adoption}\label{ap:sec:Bpp}

\begin{propBpp}
Consider economies $A$ and $B$ with the same human population, costs, and demands, but different AI profiles. Suppose no efficient industry uses AI in either economy, and let $\sigma$ be a common efficient industry with $Q=Q(\sigma)\ne0$. If $\Lambda_{\text{without AI}}(Q,\sigma)$, the set of supporting pairs for $\sigma$ when only human recipes are allowed, is a singleton, then $A$ and $B$ share equilibrium $(\sigma,p,w)$ with that pair and are observationally equivalent. If uniqueness holds for every common efficient industry, their sets of equilibrium outcomes coincide.
\end{propBpp}

\begin{proof}
Because no efficient industry uses AI, maximum surplus in each economy is attained within the class of human-only industries. Their surplus is independent of the AI profile, so the efficient sets of $A$ and $B$ coincide with the efficient set of the restricted economy. For a common industry $\sigma$, we have $\Lambda_A(Q,\sigma)\subseteq\Lambda_{\text{without AI}}(Q,\sigma)$ and $\Lambda_B(Q,\sigma)\subseteq\Lambda_{\text{without AI}}(Q,\sigma)$. The equality conditions for active recipes and the scarcity conditions coincide, while the economies with AI impose additional support inequalities for recipes that use it. Both left-hand sets are nonempty by Lemma~1$'$ applied to the economies in which AI is available. If the right-hand set is a singleton, both must equal it. IKL's Lemma~1 does not apply directly to the economy without AI, since its Slater argument and price bound rely on unrestricted atomistic entry of machines. We therefore assume existence and uniqueness of support in the absence of AI.
\end{proof}

\begin{remark}
Two issues remain open: (a) a verifiable non-adoption condition. That no AI recipe is profitable at the supporting prices of an industry without AI proves that the industry minimizes cost \emph{at its output vector}, but not efficiency relative to other quantities, because the set of admissible recipes depends on quantities through the market-fit cap; a comparison across quantities or a global condition is missing. (b) The uniqueness of prices. In the simulation study, no firm uses AI in 2.6\% of economies; in the rest, when AI-only firms are not viable, mixed firms use AI as a complement to humans.
\end{remark}

\subsection{Robustness of Non-identification}\label{ap:sec:R}

Theorem~B uses exactly symmetric populations, which form a set of measure zero in the Euclidean space of free primitives when the symmetry is nontrivial. This section shows that the statistical difficulty of identification does not depend on that coincidence: in open neighborhoods of economies without symmetry, with different regimes, continuous KPIs are arbitrarily similar, and with KPIs measured with noise any classification rule errs with positive probability. Exact observational equivalence in open neighborhoods is not claimed.

Fix $n$, $K$ labeled types, $M$ markets, $r>0$, $\wb>0$ and demands. The primitives are $\xi=\big((y^i,\mu_i)_{i\le K},\,y^M\big)\in\Xi$, with $\Xi$ an open class of primitives with distinct human profiles, all profiles in the interior of the box, positive masses, and atomistic viability in at least one market (which guarantees positive total output). The first-moment representation is assumed, with $S(\cdot,z)$ strictly increasing (in CES, by Lemma~A0(d)). No symmetry is required.

Take a compact neighborhood $\mathcal K\subset\Xi$ of a reference $\xi$. Let $D_k$ denote the demand saturation quantities, $\bar c(\zeta)$ the unit cost of atomistic AI-only firms, $C_0=\sup_{\zeta\in\mathcal K}\bar c(\zeta)$, $\cmin=\min\{r,\wb\}$, and $\bar m=C_0\max_kD_k/\cmin$. A recipe is $a=(k,m,v)\in A:=\{1,\dots,M\}\times[0,\bar m]\times\Delta_{K+1}$, with market $k$, scale $m$ ($m=0$: atomistic) and composition $v$ by labels; its output per unit of input is $b(a;\xi)$, continuous, with $b=b_0$ at $m=0$, and its cost per unit of input is $c(v)=\wb(1-v_M)+rv_M$. An \emph{input measure} is a finite measure $\tilde\sigma$ over $A$, with aggregates
\[
Q_k(\tilde\sigma;\xi)=\int_{A_k}b\,d\tilde\sigma,\qquad H_i(\tilde\sigma)=\int v_i\,d\tilde\sigma,\qquad C(\tilde\sigma)=\int c\,d\tilde\sigma.
\]
It is \emph{feasible} if $H_i(\tilde\sigma)\le\mu_i$ and, for $\tilde\sigma$-almost every recipe, $mv_i\le\mu_i$ for all $i$ and $m\,b(a;\xi)\le Q_k(\tilde\sigma;\xi)$ if $a\in A_k$ (automatic if $m=0$). An original finite-activity industry corresponds to an input measure with $\int_{\{m>0\}}m^{-1}d\tilde\sigma<\infty$ (intensity $t/m$ for a positive-scale recipe of weight $t$, and intensity $t$ for an atomistic one), but weak limits do not preserve this condition (Remark~\ref{ap:rem:Rcrs}). The maximum surplus of the original model is $V(\xi)$; a feasible measure is \emph{efficient} if $W(\tilde\sigma;\xi):=\sum_kU_k(Q_k)-C(\tilde\sigma)=V(\xi)$. A pair $(p,w)$ \emph{supports} it if it satisfies the inequalities of Lemma~1$'$ for all admissible recipes (market-fitting positive-scale and atomistic recipes), equality $p_kb(a;\xi)=c_w(v):=rv_M+\sum_iw_iv_i$ $\tilde\sigma$-almost everywhere, and scarcity.

\begin{remark}[Limits without a finite-activity representation]\label{ap:rem:Rcrs}
Consider $n=2$, one market, one human type with profile $(1,1,0.6)$ and positive mass, AI profile $(2,2,0.8)$, any power mean $L$, and $S(m,z)=m$, $r=\wb=1$, and $P(Q)=(1-Q/4)_+$. Each AI-only recipe has average product $2$ and unit cost $1/2$, and using humans is strictly more expensive per unit of output; the optimum is $Q=2$, with an AI input mass equal to one, supported by $p=1/2$ and $w=1$. With $m_j=4^{-j}$, the measures
\[
\tilde\sigma_\ell=\sum_{j=1}^{\ell}2^{-j}\delta_{m_j}+2^{-\ell}\delta_0
\]
(AI-only recipes; $\delta_0$ is the atomistic one) have input mass one, recipes that fit, efficient output, and cost one: they are original finite-activity equilibria, with unbounded activity masses. They converge weakly to $\tilde\sigma=\sum_{j\ge1}2^{-j}\delta_{4^{-j}}$, whose activity mass would be $\sum_j2^{-j}/4^{-j}=\sum_j2^j=\infty$. The limit is a feasible and efficient input measure, but not an original finite industry. This is why Lemma~R is stated in terms of input measures and complemented by Lemma~\ref{ap:lem:Rfin}.
\end{remark}

What is observed are the recipes used and their outputs, not the output of counterfactual recipes:
\[
\eta_\xi(\tilde\sigma):=\big(a\mapsto(a,b(a;\xi))\big)_\#\tilde\sigma,\qquad \mathcal O(\tilde\sigma,p,w;\xi):=(\eta_\xi(\tilde\sigma),p,w).
\]
(Observing the productivity of recipes that are never used could break the equivalence of Theorem~B.) An \emph{admissible KPI} is a continuous function $\kappa(\mathcal O)$ for the weak topology on $\eta$ and the Euclidean topology on $(p,w)$, also defined at the limits. If $\tilde\sigma_\ell\Rightarrow\tilde\sigma$ and $\xi_\ell\to\xi$, the uniform continuity of $b$ on $A\times\mathcal K$ gives $\eta_{\xi_\ell}(\tilde\sigma_\ell)\Rightarrow\eta_\xi(\tilde\sigma)$. Employment by type, mass of AI, aggregate output and cost, prices and wages, and concentration $\int_{A_k}m\,b^2\,d\tilde\sigma/Q_k^2$ in markets with positive output are admissible (atomistic firms contribute zero). The original activity measure (through the factor $1/m$), the mass of atomistic activity, and indices whose denominator can vanish are not admissible.

\begin{lemma}[Finite approximation]\label{ap:lem:Rfin}
For fixed $\xi$, each feasible input measure $\tilde\sigma$ admits feasible finite-support measures with the same $Q$, $H$ and $C$, and a sequence of them $\tilde\sigma_j\Rightarrow\tilde\sigma$. If $(p,w)$ supports $\tilde\sigma$, the approximants can be chosen to satisfy equality for active recipes at the same $(p,w)$. If additionally $\tilde\sigma$ is efficient and $Q\ne0$, the approximants are original finite-support equilibria with the prices $(p,w)$. In particular, no feasible measure exceeds $V(\xi)$.
\end{lemma}

\begin{proof}
Let $Q=Q(\tilde\sigma;\xi)$ and $B=\{a\in A: mv_i\le\mu_i\ \forall i,\ m\,b(a;\xi)\le Q_k\}$, compact by continuity, on which $\tilde\sigma$ is concentrated. With prices, use $B_0=B\cap\{p_kb(a;\xi)=c_w(v)\}$, which also supports $\tilde\sigma$. Let $B^\dagger$ be the chosen set. Define $\Gamma(a)=(e_kb(a;\xi),v_1,\dots,v_K,c(v))\in\R^{M+K+1}$. If $t=\tilde\sigma(B^\dagger)>0$, $t^{-1}\int\Gamma\,d\tilde\sigma$ is in the convex hull of the compact $\Gamma(B^\dagger)$; by Carathéodory's theorem it is a finite convex combination of $\Gamma(a_j)$, $a_j\in B^\dagger$, and the corresponding atomic measure of mass $t$ reproduces $Q$, $H$ and $C$ with admissible recipes for that $Q$. For weak convergence, for each $j$ partition $B^\dagger$ into finitely many Borel cells of diameter at most $1/j$ and apply the above to each cell of positive mass, with points of its closure in $B^\dagger$; the sum $\tilde\sigma_j$ preserves the moments, and for continuous $h$ with modulus of continuity $\omega_h$, we have $|\int h\,d\tilde\sigma_j-\int h\,d\tilde\sigma|\le\omega_h(1/j)\,\tilde\sigma(A)\to0$. Each finite-support measure is an original industry (intensity $t/m$ or $t$) with finitely many recipes, feasible with the same $Q$, and at those prices it satisfies equality for active recipes. The scarcity condition is preserved because $H$ is unchanged. If $\tilde\sigma$ is efficient, the approximations have the same surplus and are efficient; with $Q\ne0$, Theorem~1$'$ makes them equilibria. The last statement follows because every feasible measure has an original industry with the same surplus.
\end{proof}

\begin{lemR}[Closedness]
Let $\xi_\ell\to\xi$ in $\Xi$ and let $(\sigma_\ell,p_\ell,w_\ell)$ be original equilibria of $\xi_\ell$, with input measures $\tilde\sigma_\ell$. A subsequence satisfies $\tilde\sigma_\ell\Rightarrow\tilde\sigma$, $p_\ell\to p$ and $w_\ell\to w$, where $\tilde\sigma$ is feasible and efficient at $\xi$ and $(p,w)$ supports it. Furthermore, $\tilde\sigma$ is the weak limit of input measures of original finite-support equilibria of $\xi$, with the prices $(p,w)$ and the same $Q$, $H$ and $C$. It is not claimed that $\tilde\sigma$ is the measure of an original finite industry.
\end{lemR}

\begin{proof}
\emph{1. Compactness.} For sufficiently large $\ell$, $\xi_\ell\in\mathcal K$. Lemma~1$'$ gives $0\le p_{k,\ell}\le C_0$; efficient outputs satisfy $Q_{k,\ell}\le D_k$ (above saturation, reducing output lowers cost); and as $w_{i,\ell}\ge\wb$, every active positive-scale firm satisfies $\cmin m_f\le C(f)\le\sum_iw_{i,\ell}n_i(f)+ra_f=p_{k,\ell}q_f\le C_0D_k$, so that $m_f\le\bar m$. The optimal surplus is nonnegative, so $\tilde\sigma_\ell(A)\le\sum_kU_k(D_k)/\cmin$, and $0\le(w_{i,\ell}-\wb)\mu_{i,\ell}\le C_0\sum_kD_k$ with masses bounded away from zero on $\mathcal K$. By Prokhorov's and the Bolzano--Weierstrass theorems, there is a convergent subsequence.

\emph{2. Feasibility.} Uniform continuity of $b$ gives $Q_k(\tilde\sigma_\ell;\xi_\ell)\to Q_k(\tilde\sigma;\xi)$ and $H_i(\tilde\sigma_\ell)\to H_i(\tilde\sigma)\le\mu_i$. As $\int(mv_i-\mu_{i,\ell})_+\,d\tilde\sigma_\ell=0$ and $\int_{A_k}(m\,b(a;\xi_\ell)-Q_{k,\ell})_+\,d\tilde\sigma_\ell=0$, with uniformly convergent integrands, the limit integrals are zero, and $\tilde\sigma$ satisfies $\tilde\sigma$-almost everywhere the individual constraints and the market-fit condition.

\emph{3. $\liminf V(\xi_\ell)\ge V(\xi)$.} Let $\tilde\sigma^*$ be an original efficient industry with finite support in $\xi$ (Lemma~1$'$), with recipes $a_j=(k_j,m_j,v^j)$ and weights $t_j$, and let $\kappa_\ell=\min\{1,\min_i\mu_{i,\ell}/\mu_i\}\to1$. In $\xi_\ell$, take scales $\kappa_\ell m_j$ and weights $\kappa_\ell t_j$, so that $\kappa_\ell m_jv^j_i\le\mu_{i,\ell}$ and $\kappa_\ell H_i(\tilde\sigma^*)\le\mu_{i,\ell}$. Let $Q'_{k,\ell}$ be market output from these recipes in $\xi_\ell$, converging to $Q_k(\tilde\sigma^*;\xi)$. In each market, add a mass of atomistic AI-only production $\delta_{k,\ell}=b_{M,\ell}^{-1}\max_{j:k_j=k,\,m_j>0}\big(\kappa_\ell m_j\,b(a_{j,\ell};\xi_\ell)-Q'_{k,\ell}\big)_+\to0$, with $b_{M,\ell}>0$ the output of atomistic AI: it uses no humans and restores the market-fit condition. The industry is feasible in $\xi_\ell$, has finite support, and its surplus converges to $V(\xi)$.

\emph{4. Efficiency.} $W(\tilde\sigma;\xi)=\lim W(\tilde\sigma_\ell;\xi_\ell)=\lim V(\xi_\ell)\ge V(\xi)$, and by Lemma~\ref{ap:lem:Rfin} $W(\tilde\sigma;\xi)\le V(\xi)$. Then $W(\tilde\sigma;\xi)=V(\xi)$, and by the viability of $\Xi$, $Q(\tilde\sigma;\xi)\ne0$.

\emph{5. Support.} Atomistic recipes pass directly to the limit. For an admissible recipe with $0<m\le\bar m$, its scale is reduced to $(1-\eta)m$: by $\mu_i>0$ and the strict monotonicity of $S$, it has strict slack in the individual constraints and in the market-fit condition, so it is admissible at $\xi_\ell$ for large $\ell$, and $p_{k,\ell}b(k,(1-\eta)m,v;\xi_\ell)\le c_{w_\ell}(v)$; let $\ell\to\infty$ and then $\eta\downarrow0$. A recipe that fits with $m>\bar m$ satisfies $m\,c_w(v)\ge\cmin m>C_0\max_kD_k\ge p_kQ_k\ge p_km\,b(a;\xi)$.

\emph{6. Equality for active recipes and scarcity.} $\int_{A_k}(c_{w_\ell}-p_{k,\ell}b(\cdot;\xi_\ell))\,d\tilde\sigma_\ell=0$ passes to the limit; the limiting integrand is nonnegative on admissible recipes, which are the ones that carry $\tilde\sigma$, so it is zero $\tilde\sigma$-almost everywhere. Scarcity passes to the limit by continuity.

\emph{7. Approximation.} Applying Lemma~\ref{ap:lem:Rfin} at prices $(p,w)$ gives the original finite-support industries in the statement. They are equilibria by Theorem~1$'$.
\end{proof}

\begin{propR}
Let $\Pi,\Pi'\in\Xi$ be two economies that share an observable equilibrium outcome and have different regimes $R\ne R'$, with no relevant threshold attained with equality, so that their regimes are locally constant. Let $\kappa$ be a vector of admissible KPIs that satisfies
\begin{quote}
(U) $\kappa$ takes a single value in all the original equilibria of $\Pi$, and a single value in all of $\Pi'$ (both coincide, because they share an equilibrium).
\end{quote}
Then:
\begin{enumerate}[label=(\arabic*)]
\item For all $\eps>0$ there are open neighborhoods $\mathcal U\ni\Pi$ and $\mathcal U'\ni\Pi'$, with constant regimes $R$ and $R'$, such that for all $E\in\mathcal U$, $E'\in\mathcal U'$ and any original equilibrium, $\|\kappa(E)-\kappa(E')\|<\eps$. If the parameter space allows free perturbation of masses and profiles, these neighborhoods contain economies without exact symmetry;
\item Suppose we observe $X=\kappa(E)+Z$, with noise $Z$ independent of the economy and of the measurable equilibrium selection, and with density $g$. If the prior assigns $\pi=P(\mathcal U)>0$ and $\pi'=P(\mathcal U')>0$, every measurable rule $\hat R(X)$ satisfies
\[
P(\hat R\ne\text{regime})\ge\min\{\pi,\pi'\}\big(1-\tau(\eps)\big),\qquad\tau(\eps):=\sup_{\|x-x'\|<\eps}\tfrac12\|g(\cdot-x)-g(\cdot-x')\|_1,
\]
and $\tau(\eps)\to0$ when $\eps\downarrow0$ for every density $g$.
\end{enumerate}
\end{propR}

\begin{proof}
(1) Regimes are inequalities between continuous functions of primitives, strict in $\Pi$ and $\Pi'$, hence constant in neighborhoods. Let $\kappa^\circ$ be the common value. If there were no neighborhood of $\Pi$ with all equilibrium KPIs within $\eps/2$ of $\kappa^\circ$, there would be $\xi_\ell\to\Pi$ and original equilibria with $\|\kappa-\kappa^\circ\|\ge\eps/2$. By Lemma~R, a subsequence converges to $(\tilde\sigma,p,w)$, feasible, efficient and supported at $\Pi$, which is the limit of original equilibria of $\Pi$ with the same prices; all have KPI $\kappa^\circ$ by (U), and by continuity $\kappa(\mathcal O(\tilde\sigma,p,w;\Pi))=\kappa^\circ$. By continuity along the subsequence, the KPIs of the equilibria of $\xi_\ell$ converge to $\kappa^\circ$: contradiction. The same holds for $\Pi'$, and the triangle inequality gives (1). Equilibria exist by the viability of $\Xi$ and Theorem~1$'$.
(2) Let $D=\{\hat R=R\}$. For $E\in\mathcal U$ and $E'\in\mathcal U'$ under any equilibrium selection, the laws of $X$ are translates of $g$ whose centers differ by less than $\eps$. Their total variation distance is at most $\tau(\eps)$. Since $R\ne R'$, $P(\hat R\ne R\mid E)+P(\hat R\ne R'\mid E')\ge1-P(D\mid E)+P(D\mid E')\ge1-\tau(\eps)$. For measurable randomized selections independent of the noise, integrate this inequality. Averaging over the prior restricted to the two neighborhoods gives $P(\text{error})\ge\pi P(\text{error}\mid\mathcal U)+\pi'P(\text{error}\mid\mathcal U')\ge\min\{\pi,\pi'\}(1-\tau(\eps))$. Finally, continuity of translations in $L^1$ gives $2\tau(\eps)=\sup_{\|h\|<\eps}\|g(\cdot-h)-g\|_1\to0$.
\end{proof}

\begin{remark}
(a) \emph{Scope.} The proposition does not give exact observational equivalence in open neighborhoods: two sets of KPI vectors can be disjoint and arbitrarily close, and without noise they could be distinguished. What it shows is the stability of the statistical difficulty: with noise of a given density and neighborhoods of positive prior mass, the classification error is positive. The bound is not uniform as the neighborhoods shrink, because their probabilities may decrease.
(b) \emph{Condition (U)} is uniqueness of the KPI vector across all original equilibria. The value of the efficient surplus is unique; the minimum cost is unique only for fixed output, and that $\Lambda(Q,\sigma)$ is a point for each $\sigma$ is not sufficient if different efficient industries produce different vectors. Prices and wages require uniqueness of their values across all equilibria, or a stronger condition (unique efficient output and unique support). With a continuous selection of equilibria, the result can be stated for that selection, but it is then no longer universal. That the solver returns a single point does not prove (U). With multiple markets, (U) also fails for market-specific KPIs when the allocation across markets is indeterminate (Remark~\ref{ap:rem:Rmerc}).
(c) \emph{An analytical case with (U).} In Remark~\ref{ap:rem:D3}, with a single market, efficient output $Q^0$ is unique because utility is strictly concave over positive output and minimum unit cost is $c_M>0$. Scale $m^*(z_M)$ uniquely minimizes AI-only unit cost, so every efficient industry uses only this recipe at the intensity needed to produce $Q^0$. Equality for active recipes and scarcity pin down $p=c_M$ and $w=\wb$. The observable tuple is unique in each economy and common to both, so (U) is met for all admissible KPIs; the supercompetent and pre-AGI regimes have strict margins, and the primitives can be taken in the interior of $\Xi$. For pairs from Theorem~B with human employment, applying the proposition to prices, wages, and allocations requires checking (U) or working with a continuous selection.
(d) \emph{Quantitative.} The proposition is qualitative; the numerical evidence (§\ref{sec:sim} and Appendix~\ref{ap:sim}) illustrates how differences grow when breaking symmetry.
\end{remark}

\begin{remark}[Indeterminate allocation across markets and market-blind KPIs]\label{ap:rem:Rmerc}
As technology is common to all markets (§\ref{ap:sec:multi}), output per unit of input $b(k,m,v;\xi)$ does not depend on $k$; we write $b(m,v)$. Let $(\tilde\sigma,p,w)$ be a finite-support equilibrium with $Q\ne0$ such that, for two markets $k\ne k'$:
\begin{enumerate}[label=(\roman*)]
\item a single AI-only recipe $(m_M,e_M)$, with $m_M>0$ and $e_M$ AI-only composition, has positive input mass in $k$ and in $k'$;
\item a recipe with humans $(m_h,v_h)$ has input mass $t_h>0$ in $k$ and fits in $k'$, that is, $m_h\,b(m_h,v_h)\le Q_{k'}$.
\end{enumerate}
By equality for active recipes, $p_kb(m_M,e_M)=r=p_{k'}b(m_M,e_M)$, then $p_k=p_{k'}$, and the human recipe, which satisfies $p_kb(m_h,v_h)=c_w(v_h)$ in $k$, also satisfies it in $k'$. Let $\beta=b(m_h,v_h)/b(m_M,e_M)$ and $0<t\le\bar t:=\min\{t_h,\ \tilde\sigma(\{(k',m_M,e_M)\})/\beta\}$. Moving mass $t$ of the human recipe from $k$ to $k'$ and mass $\beta t$ of the AI-only recipe from $k'$ to $k$ yields a finite-support measure $\tilde\sigma^t$ with the same $Q$, the same $H$, and the same cost. Output $tb(m_h,v_h)$ is removed and added in each market, while $c(v_h)t$ and $r\beta t$ change only in their market assignments. It is feasible (both recipes satisfy the individual constraints and fit in both markets), $(p,w)$ supports it (active recipes satisfy equality, and scarcity does not change) and its surplus is $V(\xi)$; by Lemma~1$'$ and Theorem~1$'$, it is an equilibrium. Thus:
\begin{enumerate}[label=(\alph*)]
\item the observed measure $\eta_\xi(\tilde\sigma^t)$ varies with $t$, and KPIs that use the market label (AI's share of cost in market $k$, its human employment, its concentration, or the share of employment in each market) do not satisfy (U) in that economy. This is the indeterminacy of output allocation in multisector models with constant returns. Numerically, it is not exceptional (§\ref{sec:sim} and Appendix~\ref{ap:sim});
\item with $\pi(k,m,v)=(m,v)$, the aggregate measure $(\pi\times\mathrm{id})_\#\eta_\xi(\tilde\sigma^t)$ does not depend on $t$, because each recipe only changes the market and its output per unit of input is the same in both. A KPI is \emph{market-blind} if it has the form $\kappa=\tilde\kappa\big(Q,p,w,(\pi\times\mathrm{id})_\#\eta_\xi\big)$. Such a KPI is admissible, because the image measure under a continuous map preserves weak convergence and $Q$ is continuous in $\eta$, and it is invariant to these transfers;
\item in economies with this indeterminate allocation, Proposition~R should be applied to market-blind KPIs. This removes this source of multiplicity but does not guarantee (U): there may be alternative optima with different recipes at the same cost and, if $\Lambda$ is not a singleton, multiple wages. (U) remains an assumption to be checked for the chosen vector.
\end{enumerate}
\end{remark}

\subsection{Proposition C: Physical Units and Relative Comparisons}\label{ap:sec:C}

This section keeps the CES setting (or a technology homogeneous of degree one in competence, with a known scale function). In the model, output is measured in physical units. In an active AI-only firm, $p_kq_f=ra_f$, so $p_k/r=a_f/q_f$ is the physical intensity of AI use per unit of output, and its inverse $r/p_k=q_f/a_f$ is physical output per copy. For $z_M\le1$, in a viable deep market, $p_k/r\to1/(L_MG(z_M))$, with $G(1)=e^\phi $ (Lemma~P). These ratios make sense only with a physical unit of output, and $p_k$ is the internal price, not the demand price, unless the two are shown to coincide. Real data measure output in money.

\begin{definition}[Monetary observables]\label{ap:def:mon}
By recipe: market label, class, activity weight, masses by occupation, revenue $p_kq_f$, spending on AI $ra_f$ and payroll $\sum_iw_in_i(f)$; wages $w$; and output shares $q_f/Q_k$ within each active market, which coincide with revenue shares when the common price is positive (they are omitted for markets without output). \emph{With an agent count}, the tuple also includes the AI copies $a_f$, making $r=ra_f/a_f$ observable for recipes with positive copy counts and revealing sizes $m_f=h_f+a_f$, measured in agents and invariant to rescaling the units of output. The demand curve in physical units is not assumed to be known: monetary observables are a projection of the equilibrium outcome, not the complete physical tuple.
\end{definition}

\begin{propC} \;\;\;\;
\begin{enumerate}[label=(C\arabic*)]
\item For $\lambda>0$ such that the rescaled economy is admissible (its profiles in the box; if all competencies lie in the interior of a fixed box, it suffices to take $\lambda$ in an interval around one, or allow the box bounds to change with the units), let $E_\lambda$ be the economy with all human and AI competencies multiplied by $\lambda$, the same coordination parameters, masses, and costs, and demand curves $P^\lambda_k(Q)=\lambda^{-1}P_k(Q/\lambda)$. Tuple $(\sigma,p,w)$ is an equilibrium of $E$ if and only if $(\sigma_\lambda,p/\lambda,w)$ is an equilibrium of $E_\lambda$, where $\sigma_\lambda$ has the same masses and weights and the rescaled profiles. The monetary observables, the sizes, the coordinations, the scale elasticities, and the regime coincide; $L_M$, $\Lb$ and $b_d$ are multiplied by $\lambda$, and $p/r$ is divided by $\lambda$. The physical tuple does not match, because $q_f$ and $p_k$ are rescaled. Consequently, if the class admits a non-trivial rescaling $\lambda\ne1$ (e.g., with competencies strictly in the interior of a fixed box), neither the level of $L_M$ nor $p_k/r$ in an active market ($p_k>0$) is identified by the monetary observables. The regime depends on competence comparisons that are invariant to the change of units, such as $L_M/\Lb$ and $\theta_d/b_d$, and on the coordinations and their thresholds (including the absolute $z_M>1$), which the transformation does not change.
\item With agent counts, suppose a market has positive masses of active AI-only firms of size $m_M>0$, as guaranteed by Proposition~A(2) if $z_M>1-\phi $, and human-only firms of size $m_H$, or atomistic firms with $m_H=0$. Atomistic AI would satisfy $p_kL_M=r$ per unit of intensity. The human-only firms have mean competencies $\bar y_H$, mean coordination $z_H$, and mean wage $\bar w_H$, defined as payroll divided by headcount. Then
\[
\frac{L_M}{L(\bar y_H)}=\frac{r}{\bar w_H}\cdot\frac{a(m_H,z_H)}{a(m_M,z_M)}.
\]
The ratio is identified if $r$, $\bar w_H$, $m_M$, $m_H$, $z_M$, $z_H$ and $\phi $ are known: the count gives $r$, but not $z_M$, for which the conditions of A(3) or additional measurements are still needed, and $z_H$ and $\phi $ require (T) and ($\Phi$). With a relative human measurement of $\Lb/L(\bar y_H)$, or equivalent information, the indicator of $L_M\ge\Lb$, without using $p_k/r$, is also identified.
\item Under the assumptions of Proposition~B$'$, if two observationally equivalent human populations differ in the value of a competence function relative to AI, that function is not identified in the class containing both economies. In particular, $L_M/\Lb$ and $\theta_d/b_d$ are not generally identified, even with agent count (Remark~\ref{ap:rem:D3}). Identifying them requires additional information that distinguishes relevant populations, for example a comparative measurement of AI and humans; not all components of both competencies need to be measured separately, because a directly measured ratio or a human threshold may suffice when $L_M$ is already known.
\end{enumerate}
\end{propC}

\begin{proof}
(1) As $L$ is positively homogeneous of degree one, the rescaled firm produces $F_\lambda=\lambda F$ with the same masses, the same size and the same coordination; costs, in money, do not change. The constraints $q_f\le Q_k$ are preserved when both sides are multiplied by $\lambda$, and $U_k^\lambda(\lambda Q)=\int_0^{\lambda Q}\lambda^{-1}P_k(u/\lambda)\,du=U_k(Q)$, so $W_\lambda(\sigma_\lambda)=W(\sigma)$ and the sets of efficient industries correspond. Support, equality for active recipes, and scarcity are preserved because $(p/\lambda)(\lambda q_f)=p\,q_f$; also viability, $r/(\lambda L)<P(0)/\lambda$. Theorem~1$'$ gives the equivalence of equilibria. Revenue, spending, payroll, wages, and shares do not change, nor does $S$ and, with it, elasticity. The regime uses only inequalities between homogeneous competence terms and coordinations, which do not change. As $E$ and $E_\lambda$ share the monetary observables and have different $L_M$ and $p/r$, these are not identified.

(2) By equality for active recipes in the same market, with price $p_k$: in the AI-only firm, $p_kL_MS(m_M,z_M)=rm_M$ and, dividing by $m_M>0$, $p_kL_Ma(m_M,z_M)=r$. In a human-only firm of positive scale, $p_kL(\bar y_H)S(m_H,z_H)=\bar w_Hm_H$, i.e. $p_kL(\bar y_H)a(m_H,z_H)=\bar w_H$. For an atomistic human-only firm, we avoid division by zero scale. Output per unit of intensity is $L(\bar y_H)$, and cost at equilibrium wages is $\bar w_H$ (average payroll per unit of effective headcount). Thus $p_kL(\bar y_H)=\bar w_H$, which is the same identity under the convention $a(0,z_H)=1$. Under $z_M>1-\phi $ atomistic AI-only firms are not active (Prop.~A(2)). Dividing the two equalities gives the result. With agent counts, $r$, $m_M$, $m_H$ and $\bar w_H$ are observable, and $a$ is a known function of $(m,z,\phi )$.

(3) By Proposition~B$'$, economies with distinct human profiles share an observable outcome, including the copy count, which is part of $\sigma$; a function that differs between them is not identified in the class that contains them. Remark~\ref{ap:rem:D3} shows that $L_M/\Lb$ and $\theta_d/b_d$ differ within such pairs.
\end{proof}

\begin{remark}
(a) \emph{Mixed firms.} According to IKL's Theorem~2(i) and the associated bids, a type employed in an active interior firm earns $w_i=r+\beta^f\cdot(y^i-y^M)$, with $\beta^f_d$ proportional to $\partial_dL(\bar y_f)$. Mixed interior firms thus provide additional relationships between wages and differences in capabilities between human and AI, which can help distinguish AI profiles that AI-only firms do not distinguish. Turning them into an identification result requires additional conditions: the coefficients $\beta^f$ depend on the technology and average competencies of the firm, which may be unknown, and different compositions do not by themselves guarantee linearly independent variation. The numerical example of §\ref{sec:sim}, with separate wages for $\theta^A$ and $\theta^B$ when there are human employees, shows that wage information can be informative, not that identification holds in general. With displaced humans, none of these relationships is available.
(b) \emph{Consequences.} In Proposition~A, concentration, sizes (with an agent count), and elasticity are unit-free; the criterion $\lim p_k=0$ requires an internal price per physical unit, i.e., a standardized product. In Lemma~D1, $L_M=\bar a/a(m,z_M)$ requires output per copy in physical units, in the same units as (T); part (2) is the unit-free alternative. The AI benchmark that the market does not replace is the relative one: AI versus humans on the same tasks.
(c) \emph{Without an agent count}, $r$ and $a_f$ are not directly observed from spending $ra_f$ (in an AI-only firm, revenue equals spending). Without a count or additional information to infer them, spending is not sufficient to apply identity (2); with external information it could be (e.g., if an AI-only firm is known to operate at its preferred size and one knows $z_M$ and $\phi $, then $a_f=m^*(z_M)$ and $r$ can be recovered from spending). KPIs computed from the monetary projection of the industry (rather than from the full industry, which includes the AI copies) remain available: AI's share of cost, the human workforce, wages relative to $\wb$, employment, revenue, shares, and concentration. The spending elasticity coincides with $e$ in AI-only firms if $r$ is constant, but measuring it requires observing the response to changes in spending, not a single static observation.
\end{remark}

\begin{remark}[Relative ratios with displaced humans]\label{ap:rem:D3}
Let $n=2$, let $L$ be a power mean, and consider two economies with one human type of the same mass, with profiles $y_H^A=(2,2,0.6)$ and $y_H^B=(4,4,0.6)$, and the same AI $y^M=(3,3,0.8)$. Then $L_M=3$, $\Lb^A=b_d^A=2$ and $\Lb^B=b_d^B=4$. Set $r>0$, $\phi >0.2$ and a truncated linear demand with $P(0)>r/L_M$, and $N$ large so that the maximum $Q^0$ of $U_N(Q)-c_MQ$, with $c_M=r/(L_MG(z_M))$, satisfies $Q^0\ge L_MS(m^*(z_M),z_M)$. By \eqref{ap:eq:beta2}, valid for all recipes, there are finite constants $\beta_A,\beta_B$ that do not depend on $\wb$, and the same $\wb>c_M\max\{\beta_A,\beta_B\}$ is chosen. As in Remark~\ref{ap:rem:Cuneq}, every industry with positive human mass has surplus strictly below $\max_Q[U_N(Q)-c_MQ]$, which an AI-only industry attains at $m^*$. No efficient industry employs humans, and the two economies share the AI-only industry, internal price $c_M$, wages $\wb$, and all physical and monetary observables, including the copy count. However, $L_M/\Lb^A=\theta_d/b_d^A=3/2$ and $L_M/\Lb^B=\theta_d/b_d^B=3/4$; in addition, $A$ is supercompetent and $B$ pre-AGI.
\end{remark}

\subsection{Proposition D: Human Measurement Restores Identification}\label{ap:sec:D}

The assumptions are as follows.
(V) \emph{Adoption}: in some market, a positive mass of active AI-only firms of positive scale operates. This is an assumption, not a consequence: AI-only viability and a large market are not enough, because humans can remain complementary in mixed firms with small human shares.
(F) \emph{Observability}: for one of these firms, its size $m$ (in copies), its output per copy $\bar a=q_f/m$ and its scale elasticity $e$ are observed. Elasticity requires direct measurement, unless the firm operates at its preferred interior size, where $e=1$.
(T) \emph{Human measurement}: $T=(\Lb,\Zb,b_1,\dots,b_n)$ and the coordination of each occupation are measured.
($\Phi$) $\phi $ is known, or is identified from human-only firms that actually operate at their preferred interior size $m_H$ (capped neither by the market nor by human supply) through $\phi =(1+m_H)(1-z_H)$, where $z_H$ is their mean coordination computed with (T).

\begin{lemC1}
Under (V), (F) and ($\Phi$), the market data, along with the elasticity of (F) and $\phi $, determine $z_M$ and $L_M$: $z_M$ is derived from $(m,e)$ by Proposition~A(3), and $L_M=\bar a/a(m,z_M)$. If it is known that the firm operates at its preferred interior size and $z_M<1$, $z_M=1-\phi /(1+m)$ and $L_M=\bar a/G(z_M)$. In a large market with $z_M\le1$ that satisfies $c_M<P_k(0)$ (or where output diverges), also $L_MG(z_M)=r/\lim p$, with $G(1):=e^\phi $ (Lemma~P).
\end{lemC1}

\begin{proof}
Output per copy of an AI-only firm is $L_Ma(m,z_M)$, and elasticity is given by Lemma~A0. At the preferred size, $1+m=\phi /(1-z_M)$ and $a=G(z_M)$.
\end{proof}

\begin{propD} \;\;\;
\begin{enumerate}[label=(D\arabic*)]
\item Under (V), (F), (T) and ($\Phi$), with symmetric AI ($\theta_d=\theta$, so $L_M=\theta$ for any power mean), the regime of Definition~\ref{ap:def:reg} is identified at every point, with the conventions of the definition at equalities. With uneven AI, the same data identify $z_M$, $L_M$ and the indicators of $L_M\ge\Lb$, $\Zb\le z_M$ and $z_M>1$, but generally not if the AI dominates the best human in all competencies ($J_C$). The complete classification, including the distinction between minimal AGI and supercompetence (and between supercooperative and ASI), requires additional information on task dominance; knowing $(\theta_1,\dots,\theta_n)$ is enough, although it is not necessarily the only way.
\item Without human information, the regime is not identified in the classes containing the pairs of Theorem~B and Proposition~B$'$: no rule based only on observables is always correct. Some additional information is needed to distinguish these pairs; it is not claimed that each component of $T$ is necessary in each problem (for a particular frontier its threshold, or even the sign of an inequality, may suffice).
\item Assume the AI technology parameters required for classification are known exactly, including task-by-task dominance when necessary. Perturb only the human thresholds in $T$ that enter the regime inequalities. This excludes errors in $m$, $e$, and $\phi $. For instance, an error $\Delta\phi $ induces $\hat z_M-z_M=-\Delta\phi /(1+m)$ and may change the sign of $z_M-1$. More generally, $\eps_j$ must represent total error in margin $j$, with the independence assumption imposed on that total error. If $T$ is measured with errors $\eps_j$ (on the log scale for $\Lb$ and $b_d$, in levels for $\Zb$), the plug-in rule can err only when $|D_j|\le|\eps_j|$ for some $j$, where $D_j$ is the signed distance to threshold $j$. If each $D_j$ is independent of $\eps_j$ and has density bounded by $\bar f_j$ on $\R$, then $P(\text{error})\le\min\{1,\sum_j2\bar f_j\,E|\eps_j|\}$. If the density bound $\bar f_j$ holds only on $|d|\le\delta_j$,
\[
P(\text{regime misclassified})\le\sum_j\Big[2\bar f_j\,E\big(|\eps_j|\ind\{|\eps_j|\le\delta_j\}\big)+P(|\eps_j|>\delta_j)\Big],
\]
and if the errors are bounded by $\delta_j$ almost surely, the previous bound is recovered.
\end{enumerate}
\end{propD}

\begin{proof}
(D1) The regime is a known function, defined by inequalities, of $(L_M,\theta,z_M)$ and of $T$. By Lemma~D1 and (T), all its arguments are known (with symmetric AI, $\theta=L_M$), and with exact data the classification is deterministic even at the frontiers; excluding them is necessary only for robustness to perturbations. The indicator $J_S$ does not even need $T$ (Prop.~A). With uneven AI, AI-only firms reveal only the aggregate $L_M=L(\theta)$, which does not determine $J_C$ (Remark~\ref{ap:rem:Cuneq}).

(D2) Theorem~B and Proposition~B$'$ construct observationally equivalent pairs with distinct regimes that differ only in the human population; any rule based only on market data errs on one of the two. Measuring $T$ distinguishes them, because their thresholds differ.

(D3) The plug-in rule compares $D_j-\eps_j$ with 0. A sign change requires $|D_j|\le|\eps_j|$. The union bound gives $P(\text{error})\le\sum_jP(|D_j|\le|\eps_j|)$. Since $\eps_j$ is independent of $D_j$, we may condition on $\eps_j$ and use $P(|D_j|\le u)\le2\bar f_ju$ for every $u\ge0$ when the density is bounded on $\R$. If the density bound holds only for $|d|\le\delta_j$, treat the events $|\eps_j|\le\delta_j$ and $|\eps_j|>\delta_j$ separately. Joint independence across thresholds is unnecessary.
\end{proof}

\begin{remark}
(a) If AI-only firms operate only at their preferred size, as in the example near the minimal AGI frontier, $(m^*,\bar a)$ yields two equations in $(\phi ,z_M,L_M)$. Without ($\Phi$), there is a family of solutions. With two distinct sizes of AI-only firm (deep market at $m^*$ and capped niche at $m_n<m^*$), $\ln(\bar a_D/\bar a_n)=\phi K$ with $K=\int_{m_n}^{m^*}\frac{1}{1+m}\big[\frac1{1+m}-\frac1{1+m^*}\big]dm>0$, and $\phi $ is identified; it is essential that there are two different sizes and that the preferred one is identified as such. (b) In the example of IKL, the sufficient viability condition for AI-only firms at their preferred size holds along the minimal AGI frontier: $L_MG(z_M)\ge(59/35)\,G(547/700)\approx4.95>r/A=3.33$; in a trial with random populations, in 93\%. This does not establish (V), which requires active AI-only firms; their presence is checked numerically in each case. (c) The complete absence of AI adoption, a particular case in which (V) fails, is studied in Proposition~B$''$; (V) may also fail with active mixed firms or atomistic firms, which B$''$ does not cover. (d) Physical units and the price of compute: Lemma~D1 uses output per copy in physical units, in the same units as (T). Proposition~C gives the unit-free alternative and specifies what is lost without an agent count.
\end{remark}

\begin{remark}[With uneven AI, $L_M$ does not determine dominance]\label{ap:rem:Cuneq}
Let $n=2$, let $L$ be the harmonic mean, and consider a single human type with skills $(2,2)$, coordination $0.6$ and positive mass, and two AIs with $z_M=0.8$:
\[
\theta^A=(12/5,\,4),\qquad\theta^B=(9/5,\,9),\qquad L(\theta^A)=\frac{2}{5/12+1/4}=3=\frac{2}{5/9+1/9}=L(\theta^B).
\]
AI-only firms have the same technology in both economies, and $T$ coincides because the population is the same. AI $A$ dominates both human competencies ($12/5>2$, $4>2$), while $B$ falls short ($9/5<2$). Both satisfy $L_M=3\ge\Lb=2$ and $\Zb=0.6\le z_M<1$. Thus, $A$ is supercompetent and $B$ is in minimal AGI.

They are observationally equivalent. Take $r>0$, $\phi >1-z_M$ and a truncated linear demand with $P(0)>c_M$ and large scale $N$ so that the maximum of $U_N(Q)-c_MQ$ is attained at $Q^0\ge L_MS(m^*,z_M)$. By \eqref{ap:eq:beta2} there are finite constants $\beta_A,\beta_B$, and we choose a common $\wb>c_M\max\{\beta_A,\beta_B\}$. For any industry in either economy,
\[
W(\sigma)\le U_N(Q(\sigma))-c_MQ(\sigma)-(\wb-c_M\beta)H(\sigma).
\]
At scale $m^*$ and with suitable activity weights, an AI-only industry produces $Q^0$ and attains exactly $\max_Q[U_N(Q)-c_MQ]$. Every industry with positive human mass falls strictly below it. All efficient industries displace humans, the two economies share an efficient AI-only industry, wages are $\wb$ and the internal price is $c_M$ in both, and they also share $(m,\bar a,e)$. The regime differs.
\end{remark}

\begin{lemma}[Coordination benchmark]\label{ap:lem:bcoord}
In the CES setting, consider a controlled experiment outside the market that measures output $q(m)$ from teams of $m$ AI copies working together, at three or more distinct sizes $m_1,m_2,m_3>0$. The experiment also measures output from homogeneous teams of $m$ humans in each occupation $i$, again at three sizes. Then the experiment determines $(L_M,z_M,\phi )$ and, for each occupation, $(L(y^i),y^i_*)$; with the masses $\mu_i$, also $\Zb$. In particular, it determines $S=\ind\{z_M>1\}$ and the sign of $z_M-\Zb$ for all $z_M$, including the band $(z_c(Q),1)$ of Proposition~A(2). If $\log z_M$ and $\log(z_M/\Zb)$ are estimated with errors $\eps_j$, the bound of Proposition~D(3) applies to those margins.
\end{lemma}

\begin{proof}
The average product of a team with common profile $y$ and coordination $z$ is $L(y)\,a(m,z)$, so $\ln(q(m)/m)=\ln L(y)+(z-1)\ln(1+m)+\phi \,m/(1+m)$. It is linear in $(\ln L(y),z-1,\phi )$ with regressors $(1,\ln(1+m),u)$, where $u=m/(1+m)$. As $\ln(1+m)=-\ln(1-u)$ is strictly convex in $u$, three distinct points of its graph are not collinear, and the regressor matrix at three different sizes is invertible: the system has a unique solution. $\Zb$ is the mean of the $y^i_*$ with weights $\mu_i$. The last sentence is Proposition~D(3) with $D_j$ the margin and $\eps_j$ its error.
\end{proof}

\begin{remark}[What it measures and what it does not]\label{ap:rem:bcoord}
(a) The experiment does not use the market tuple: it is a benchmark, like task-competence benchmarks, and closes the band of Proposition~A(2). The tuple does not resolve the band by itself: without the elasticity of scale, the size and production of a market-capped firm are compatible with different values of $z_M$ in the band. A finite market resolves it with additional observation: with elasticity and $\phi $, by Proposition~A(3). For example, if a single AI-only firm serves the market with an interior optimal size and demand is known, $e=p/P(Q)$ (Remark~\ref{ap:rem:price}). (b) It measures the coordination of AI teams of controlled size; if the coordination deployed in firms differs from that in the experiment (e.g., because of firms' own orchestration tools), the benchmark measures the latter. (c) In the simulation study, this family of indicators is represented by $\log z_M$ and $\log(z_M/\Zb)$ measured with error.
\end{remark}

\begin{remark}[Random teams]\label{ap:rem:aleatorios}
If human teams are drawn from the population and the competence profile of each member is known, let $\bar y_{1:n}(t)$ be the mean profile of team $t$. Then $\ln(q_t/m_t)-\ln L(\bar y_{1:n}(t))=(\bar y_*(t)-1)\ln(1+m_t)+\phi \,m_t/(1+m_t)$. Since $\bar y_*(t)$ is the mean of a random sample from the population, with expectation $\Zb$ and independent of $m_t$, regressing the left-hand side on $\ln(1+m)$ and $m/(1+m)$ yields unbiased estimates of $\Zb-1$ and $\phi $; the term $(\bar y_*(t)-\Zb)\ln(1+m_t)$ is a zero-mean error. Without correction, $\ln L(\bar y_{1:n}(t))$ grows with size, because the profiles in a larger team offset one another more, and the regression would attribute that gain to coordination.
\end{remark}

\subsection{Proposition K: Market-Specific Task Sets and Regimes}\label{ap:sec:mk}

In a real economy, each product market uses only a few tasks. AI can outperform the best human on every task of one market and not of another. This section defines the regime of each market, extends Theorem~1$'$ to this case, and studies what is identified market by market. The IKL regime, defined with all tasks, is the particular case of a market that uses them all.

In this section, each market $k$ has a non-empty set of tasks $T_k\subseteq\{1,\dots,n\}$. For a profile $y=(y_{1:n},y_*)$, its restriction to the tasks of $k$ and to coordination is $\pi_k(y)=(y_{T_k},y_*)$, and for an input measure $\nu$, its image is $\pi_k\#\nu$. The technology of market $k$ is $F_k(\nu):=F^{(T_k)}(\pi_k\#\nu)$, where $F^{(T_k)}$ is the technology of IKL with $|T_k|$ tasks; in the CES setting, $L$ applies to tasks of $T_k$. Thus, the output of a recipe of market $k$ does not depend on competencies in tasks outside $T_k$. Population, $\wb$, $r$ and AI $(\theta,z_M)$ are common, and every human can work in any market: wages are common and couple the markets. With $T_k=\{1,\dots,n\}$ for all $k$ Section~\ref{ap:sec:multi} is recovered.

\begin{lemma}[Theorem~1$'$ with technologies per market]\label{ap:lem:mk1}
If each $F^{(T_k)}$ satisfies Assumption~\ref{ap:as:tech}, Lemma~1$'$ and Theorem~1$'$ hold with $F_k$ in place of $F$ for recipes in market $k$ and with market-specific atomistic cost bound $\bar c_k:=r/b_{0,k}(\delta_{y^M})$, where $b_{0,k}$ is zero-scale output under $F_k$. The supporting price satisfies $p_k\le\bar c_k$. Whenever a common bound is needed (for feasible cost, wages, or the Lipschitz constant), use $\bar c:=\max_k\bar c_k$.
\end{lemma}

\begin{proof}
The proofs of Lemma~1$'$ and Theorem~1$'$ treat each market separately at every step that uses the technology. Exact output is achieved market by market; the generator of market $k$ is $g_k(m,v)=(e_k\,b_k(m,v),(v^H(\{y^i\}))_i,c(v))$ with $b_k(m,v)=F_k(mv)/m$ and $b_k(0,v)$ its continuous extension; in market $k$, recipes with $c(v)>\bar c_k\,b_k(m,v)$, whose output can be obtained more cheaply with atomistic AI-only firms in the same market, are discarded, and the scale bound becomes $\cmin m\le\bar c_kQ_k$; the compactness of $A_{Q,k}$ only uses $F_k$; entry of atomistic AI in $k$ gives $p_k\le\bar c_k$; and Carathéodory, Slater and duality do not use the form of the technology. In step 3, $\mathcal C(Q')-\mathcal C(Q)\le\sum_k\bar c_k(Q'_k-Q_k)_+\le\bar c\,\|Q'-Q\|_1$, and the wage bound is $0\le(w_i-\wb)\mu_i\le\sum_k\bar c_kQ_k$. The property of Assumption~\ref{ap:as:tech} used here holds for each $F_k$ because $\pi_k$ is measurable and preserves mass. Competitive implementation and the accounting identity are unchanged.
\end{proof}

The thresholds and the market regime are defined as follows. Let
\[
\bar L_k:=\mu_{\mathrm{tot}}^{-1}\sum_i\mu_iL(y^i_{T_k}),\qquad L_{M,k}:=L(\theta_{T_k}),\qquad b_d=\max_iy^i_d\ (d\in T_k),
\]
and $\Zb$ as before (coordination does not depend on the task).

\begin{definition}[Regime of a market]\label{ap:def:regk}
The predicates for market $k$ are $C^k:=\ind\{\theta_d>b_d\ \forall d\in T_k\}$, $S:=\ind\{z_M>1\}$, and $A^k:=\ind\{L_{M,k}\ge\bar L_k,\ \Zb\le z_M\}$. The regime $R_k$ of market $k$ is that of Definition~\ref{ap:def:reg} with $C^k$ instead of $J_C$, $S$ instead of $J_S$ and $(L_{M,k},\bar L_k)$ instead of $(L_M,\Lb)$. The IKL regime is that of a market with $T_k=\{1,\dots,n\}$; we call it the \emph{economy-wide regime}.
\end{definition}

\begin{lemma}[Market relations]\label{ap:lem:mk2}
\begin{enumerate}[label=(\alph*)]
\item If $T_k\subseteq T_j$, then $C^j\le C^k$. In particular, if the economy is supercompetent or ASI, every market is supercompetent or ASI.
\item For $A^k$ there is no such relationship: with $T_k\subset T_j$, one can have $A^k=1$ and $A^j=0$, and vice versa.
\item As $S$ is common, if $S=0$ all markets are in pre-AGI, minimal AGI or supercompetent, and if $S=1$, all are in supercooperative or ASI. Two markets can differ only in the competence predicates, $C^k$ and $A^k$.
\end{enumerate}
\end{lemma}

\begin{proof}
(a) Dominance in all $T_j$ tasks implies dominance in $T_k$ tasks. If the economy is supercompetent or ASI, $J_C=1$ and, by (a) with $T_j=\{1,\dots,n\}$, $C^k=1$ for all $k$. (b) With the harmonic mean, $n=2$, a single human type with profile $(2,2)$, $\Zb\le z_M$, $T_k=\{1\}$ and $T_j=\{1,2\}$, we have $\bar L_k=\bar L_j=2$. With $\theta=(3;\,1.2)$, $L_{M,k}=3\ge2$ and $L_{M,j}=12/7<2$: $A^k=1$ and $A^j=0$. With $\theta=(1.9;\,9)$, $L_{M,k}=1.9<2$ and $L_{M,j}=342/109\approx3.14\ge2$: $A^k=0$ and $A^j=1$. (c) Immediate from Definition~\ref{ap:def:regk}.
\end{proof}

\begin{definition}[Summary of the economy]\label{ap:def:resumen}
Let $H_k$ be employment in market $k$ (the human mass in its firms, observable in the tuple) and $H=\sum_kH_k$, which we assume positive. The \emph{distribution of employment by regime} is $E(r):=H^{-1}\sum_kH_k\,\ind\{R_k=r\}$ for each regime $r$. The \emph{competence indicator} is $\Gamma:=H^{-1}\sum_kH_kC^k$, the share of employment in markets where AI outperforms the best human on all of the market's tasks. With base-period weights $\omega_k\ge0$ and $\sum_k\omega_k=1$, its fixed-weight version is $\Gamma^{L}:=\sum_k\omega_kC^k$, a Laspeyres index.
\end{definition}

\begin{remark}
In the model, a human contributes to all the tasks of their recipe through their profile, and the tuple does not divide their time among tasks: that is why $\Gamma$ is defined by markets. A task-level version would require time-use data by occupation and task, which the model does not contain.
\end{remark}

This section uses an additional assumption. (G0) \emph{Invariant task sets}: $g(T_j)=T_j$ for every $g\in G$ and every market $j$. Let $D_k:=T_k\setminus\bigcup_{j\ne k}T_j$ be the set of tasks exclusive to market $k$.

\begin{propK} \;\;\;\;\;
\begin{enumerate}[label=(K\arabic*)]
\item The predicate $S$ is common to all markets and is identified in any market that satisfies the conditions of Proposition~A, with $L_{M,k}$ instead of $L_M$.
\item Under Assumption~\ref{ap:as:sym} and (G0), two positive levels of specialization $\Pi_s$ and $\Pi_t$, $0<s<t$, of the family in Corollary~\ref{ap:cor:B2} (the same orbit means and distinct profiles in each) are observationally equivalent. If $T_k$ contains a non-trivial task orbit, $C^k$ and $A^k$ may differ between the two, and the regime of market $k$ is not identified from market data.
\item Let $\Pi$ and $\Pi'$ be two populations with the same masses by occupation whose profiles differ only in the exclusive tasks of $k$, with $y'^i_d\le y^i_d$ for all $i$ and all $d\in D_k$. If $F$ satisfies the monotonicity condition in Assumption~\ref{ap:as:tech}(iii) and no efficient industry in $\Pi$ employs humans in market $k$, then every equilibrium $(\sigma,p,w)$ of $\Pi$ is an equilibrium of $\Pi'$. The two economies are observationally equivalent, even though humans are employed in other markets. Their regimes in market $k$ may differ, and the other markets do not change.
\item The regime $R_k$ is a known function of $(\theta_{T_k},z_M)$ and $(b_{T_k},\bar L_k,\Zb)$. If the signs of $\theta_d-b_d$ for $d\in T_k$, $L_{M,k}-\bar L_k$, $z_M-\Zb$ and $z_M-1$ are measured, $R_k$ is identified; as $H_k$ is observable, so are $E$ and $\Gamma$. If $\hat R_k$ is a classification with error, $E\,\big|\hat E(r)-E(r)\big|\le H^{-1}\sum_kH_k\,P(\hat R_k\ne R_k)$ for each $r$, and the same for $\Gamma$ with $P(\hat C^k\ne C^k)$.
\end{enumerate}
\end{propK}

\begin{proof}
(1) $z_M$ is common and Proposition~A uses only AI-only firms from the growing market, whose output per copy is $L_{M,k}a(m,z_M)$.

(2) By (G0) and the $G$-invariance of $L$ over the coordinates of each $T_j$, each $F_j$ is $G$-equivariant, and the proof of Theorem~B applies recipe by recipe in each market, with Lemma~\ref{ap:lem:mk1} instead of Theorem~1$'$. As $\Pi_s$ and $\Pi_t$ are $G$-symmetric, with the same orbits, masses, coordinations, and orbit means, and their profiles are different, they share an equilibrium. If $T_k$ contains a non-trivial orbit $O_T$, when passing from $s$ to $t$ the best human $b_d$ does not decrease in $O_T$ and $\bar L_k$ does not increase: the restrictions $y^i_{T_k}(t)=\hat y^{O(i)}_{T_k}+t\,\delta^i_{T_k}$ satisfy $\sum_{i\in O}\delta^i_{T_k}=0$, because $T_k$ is $G$-invariant, and the argument of Corollary~\ref{ap:cor:B2} applies to $L$ over the tasks of $T_k$. With $T_k=O_T=\{1,2\}$, the populations of Example~\ref{ap:ex:B1} are two levels of the same family: $(9,1)$ corresponds to $t=1$ and $(8,2)$ to $t=3/4$, with orbit mean $(5,5)$, and give different regimes.

(3) Recipes of markets $j\ne k$ do not use the tasks of $D_k$ and have the same output in both economies; so do recipes of market $k$ without humans. By monotonicity, a recipe with human inputs in market $k$ produces at most as much in $\Pi'$ as in $\Pi$. Let $\sigma'$ be a feasible industry in $\Pi'$. In $\Pi$, we construct a scaled-down version of each recipe of market $k$ that reproduces its output in $\Pi'$. For a positive-scale recipe $(m,v)$ with output $q'$ in $\Pi'$, let $\tilde m:=\min\{s\in[0,m]:F^{\Pi}_k(sv)=q'\}$, which exists by continuity, because $F^{\Pi}_k(0)=0$ and $F^{\Pi}_k(mv)\ge q'$; recipe $(\tilde m,v)$, at the same activity weight, produces $q'$ and uses a fraction $\tilde m/m\le1$ of the human and AI inputs of the original recipe. For an atomistic recipe, its intensity is multiplied by $b^{\Pi'}_{0,k}(v)/b^{\Pi}_{0,k}(v)\le1$. The resulting industry $\tilde\sigma$ yields the same output in each market as $\sigma'$ in $\Pi'$; each positive-scale recipe produces the same as before, so it fits; human caps are met because the use of each type does not increase; and its cost is at most that of $\sigma'$. Therefore, $\max_\Sigma W_\Pi\ge W_{\Pi'}(\sigma')$ for all $\sigma'$ feasible in $\Pi'$. An efficient industry $\sigma$ of $\Pi$, which does not employ humans in $k$, is feasible and has the same surplus in both, so it is efficient in $\Pi'$. Let $(p,w)$ be a supporting pair for $\sigma$ in $\Pi$. The support inequalities hold in $\Pi'$ for recipes that fit in the two markets (their outputs do not increase) and for atomistic firms. If recipe $(m,v)$ in market $k$ fits in $\Pi'$ but not in $\Pi$, define $\tilde m:=\min\{s\in[0,m]:F^{\Pi}_k(sv)=q'\}$, where $q'\le Q_k$ is its output in $\Pi'$; it exists by continuity, because $F^{\Pi}_k(0)=0$ and $F^{\Pi}_k(mv)\ge q'$. Recipe $(\tilde m,v)$ fits in $\Pi$, and the support condition at equilibrium wages gives $p_kq'\le\tilde m\,c_w(v)\le m\,c_w(v)$, with $c_w(v):=r\,v(\{y^M\})+\sum_iw_i\,v(\{y^i\})$. This is the support inequality for recipe $(m,v)$ in $\Pi'$. Equality for active recipes holds as before (the active recipes of $k$ are AI-only and those of the other markets do not change), and so does scarcity, because $\sigma$ and $w$ do not change. By Lemma~\ref{ap:lem:mk1}, $(\sigma,p,w)$ is an equilibrium of $\Pi'$. Lowering $b_d$ below $\theta_d$ in the exclusive tasks can move $C^k$ from 0 to 1 (e.g., from minimal AGI to supercompetent); $T_j$ with $j\ne k$ does not contain $D_k$ tasks, so $b_{T_j}$ and $\bar L_j$ do not change.

(4) The first claim follows from Definition~\ref{ap:def:regk}. For the bound, $|\hat E(r)-E(r)|\le H^{-1}\sum_kH_k|\ind\{\hat R_k=r\}-\ind\{R_k=r\}|\le H^{-1}\sum_kH_k\ind\{\hat R_k\ne R_k\}$; the expectation is taken with $H_k$ observed.
\end{proof}

\begin{remark}[Cross-market linkages]\label{ap:rem:mk}
Humans move between markets and wages are common, so the identification of a market regime is a property of the entire economy: an observationally equivalent pair has to share the tuple of all markets. This is the role of (G0) in (2) and the restriction to exclusive tasks in (3). If the tasks that separate the regimes of market $k$ are also used by another market that employs humans, changing profiles changes that other market, and the argument of (3) does not apply. In scenario~\#11 of the simulation study (three tasks, niches with tasks $\{1,2\}$ and $\{2,3\}$, deep market with the three), the coexistence of markets in different regimes within the same economy is verified numerically.
\end{remark}

\subsection{Proposition M: Regime Trajectories and Absorbing Thresholds}\label{ap:sec:M}

The results above refer to a single point in time. In practice, there is a sequence of periods. This section formalizes the assumption that the regime thresholds are absorbing: society can delay the crossing of a threshold, but once crossed there is no turning back. Under this assumption, what is identified at one point in time carries forward.

To study trajectories, let $\mathcal T=\{1,2,\dots\}$ be the set of periods and let $(E_t)_{t\in\mathcal T}$ be a sequence of economies with AI technologies $(\theta_t,z_{M,t})$ and human baselines $T_t=(\Lb^{\,t},\Zb^{\,t},b^t_1,\dots,b^t_n)$. Demands, the number and scale of markets, and the price of compute can vary freely with $t$. Let
\[
A_t:=\ind\{L_{M,t}\ge\Lb^{\,t},\ \Zb^{\,t}\le z_{M,t}\},\qquad C_t:=\ind\{\theta_{t,d}>b^t_d\ \forall d\},\qquad S_t:=\ind\{z_{M,t}>1\},
\]
with $L_{M,t}=L(\theta_t)$, and let $R_t$ be the regime of $E_t$. Let also
\[
A'_t:=\ind\{R_t\ne\text{pre-AGI}\}=\max\{C_t,\,S_t,\,A_t\ind\{z_{M,t}<1\}\}.
\]
The five regimes correspond to five values of $(C_t,S_t,A'_t)$: pre-AGI $(0,0,0)$, minimal AGI $(0,0,1)$, supercompetent $(1,0,1)$, supercooperative $(0,1,1)$ and ASI $(1,1,1)$. The product order on $\{0,1\}^3$ induces in the regimes the partial order pre-AGI $\prec$ minimal AGI $\prec$ supercompetent, supercooperative $\prec$ ASI, in which supercompetent and supercooperative are not comparable. For the markets of Section~\ref{ap:sec:mk} they are defined analogously: $C^k_t$, $A^k_t$, $A'^k_t$ and $R_{k,t}$.

Assumption (R), absorbing thresholds, states that $t\mapsto C_t$, $t\mapsto S_t$ and $t\mapsto A'_t$ are nondecreasing. In its market version, (R$_k$), $C^k_t$, $S_t$ and $A'^k_t$ are nondecreasing for each $k$.

(R) is an assumption about regimes, not about capabilities. Before crossing a threshold, the path is free: regulation, export controls, the price of compute, or human training can keep capabilities below the threshold or make them rise and fall. (R) only requires that, once crossed, a threshold is never uncrossed. The natural condition on primitives is the following, which implies (R) except in a boundary case.

Assumption (M) states that, for each $d$, $t\mapsto\theta_{t,d}$ is nondecreasing; $t\mapsto z_{M,t}$ is nondecreasing; $L$ is increasing in each argument; and $T_t=T$ does not change with $t$. (M) does not imply (R) in general: with fixed $A_t=1$ and $C_t=0$ the move from $z_{M,t}=0.9$ to $z_{M,t+1}=1$ leads from minimal AGI to pre-AGI, because Definition~\ref{ap:def:reg} classifies $z_M=1$ without dominance as pre-AGI. Proposition~M(0) shows that this is the only exception: (M) together with $z_{M,t}\neq1$ for every $t$ implies (R).

Information accumulates over time: $\mathcal I_t$ denotes the information available up to period $t$: the observables of periods $s\le t$ and, if available, (T) and the benchmarks of those periods. We say that $\mathcal I_s$ \emph{determines} a predicate if the predicate is a function of $\mathcal I_s$ on the set of economies considered.

\begin{propM} \;
\begin{enumerate}[label=(M\arabic*)]
\setcounter{enumi}{-1}
\item Under (M), $C_t$, $S_t$ and $A_t$ are nondecreasing, and so is $A'_t$, except in periods with $z_{M,t}=1$ exactly and $C_t=S_t=0$, which the convention of Definition~\ref{ap:def:reg} classifies as pre-AGI; after one of those periods, the regime cannot return to minimal AGI. In particular, (M) and $z_{M,t}\neq1$ for all $t$ imply (R).
\item Under (R), $t\mapsto R_t$ is nondecreasing in the previous partial order: each predicate changes at most once, from 0 to 1. It is impossible to go from supercompetent to supercooperative and vice versa, from ASI to any other regime, from supercompetent or supercooperative to minimal AGI or pre-AGI and from minimal AGI to pre-AGI. Intermediate regimes can be skipped (for example, from pre-AGI to supercompetent).
\item Under (R), if $\mathcal I_s$ identifies $S_s=1$, then $S_t=1$ for all $t\ge s$. If $\mathcal I_t$ identifies $S_t=0$, then $S_s=0$ for all $s\le t$. The same holds for $C$ and $A'$. Under (M), any lower bound on $z_{M,s}$ or $\theta_{s,d}$ identified at $s$ applies for all $t\ge s$, and any upper bound identified at $t$ applies for all $s\le t$. In particular, if a market-capped AI-only firm is observed in period $s$ and $L_{M,s}$ and $\phi $ are known (Lemma~D1), then $z_{M,t}>z_c(Q_s)$ for all $t\ge s$, so $z_{M,t}>\sup\{z_c(Q_s):s\le t,\ \text{with a market-capped AI-only firm at }s\}$.
\item Under (R), if $\mathcal I_s$ establishes $S_s=1$, then the regime at every $t\ge s$ is supercooperative or ASI. It is identified as soon as $\mathcal I_t$ establishes $C_t$, even if the data for period $t$ do not identify $S_t$. Symmetrically, if $\mathcal I_s$ determines $C_s=1$, for $t\ge s$ the regime is supercompetent or ASI, and is identified as soon as $\mathcal I_t$ determines $S_t$. If $\mathcal I_{s_1}$ establishes $C_{s_1}=1$ and $\mathcal I_{s_2}$ establishes $S_{s_2}=1$, the regime is ASI for all $t\ge\max\{s_1,s_2\}$.
\item Under (R), fix the true path $(S_s)_{s\in\mathcal T}$: the probabilities that follow are over measurement errors, conditional on it. Let $\hat S_s\in\{0,1\}$ be tests of $S_s$ with uniform error bounds: $P(\hat S_s=1)\le\alpha_s$ in every trajectory with $S_s=0$ (false positive) and $P(\hat S_s=0)\le\beta_s$ in every trajectory with $S_s=1$ (false negative), and let $\tilde S_t:=\max_{s\le t}\hat S_s$. If $S_t=0$, $P(\tilde S_t=1)\le\sum_{s\le t}\alpha_s$. If $S_t=1$ and $\tau:=\min\{s:S_s=1\}$, $P(\tilde S_t=0)\le\min_{\tau\le s\le t}\beta_s$, and if the errors are independent between periods conditionally on the trajectory, $P(\tilde S_t=0)\le\prod_{\tau\le s\le t}\beta_s$. Under a rule that locks in $S=1$ after $k$ consecutive positives, conditional independence of errors given the trajectory and $\alpha_s\le\alpha$ imply that the probability of false lock-in by $t$ is at most $(t-k+1)\,\alpha^k$ if $t\ge k$. If the trajectory is random, the same bounds hold conditional on it, and therefore also unconditionally, provided that $\alpha_s$ and $\beta_s$ bound the rates conditional on the complete trajectory. It is not enough to bound the rates conditional only on $S_s$, $P(\hat S_s=1\mid S_s=0)$: false positives in period $s$ can concentrate on trajectories that never cross, and then $P(\hat S_s=1\mid S_t=0)$ exceeds that rate. The same applies to $C$ and $A'$.
\item Under (R$_k$), the fixed-weight index $\Gamma^L_t=\sum_k\omega_kC^k_t$ is nondecreasing, and so is the fixed-weight share of markets in regimes $\succeq r$, for each regime $r$. The current-weight indicator $\Gamma_t=H_t^{-1}\sum_kH_{k,t}C^k_t$ and the distribution of employment $E_t$ need not be: they can go down even though no threshold is uncrossed.
\end{enumerate}
\end{propM}

\begin{proof}
(M0) If $C_s=1$, for $t\ge s$ and all $d$, $\theta_{t,d}\ge\theta_{s,d}>b_d$, because $b_d$ does not change; then $C_t=1$. If $S_s=1$, $z_{M,t}\ge z_{M,s}>1$. If $A_s=1$, $L_{M,t}=L(\theta_t)\ge L(\theta_s)\ge\Lb$ by the monotonicity of $L$, and $z_{M,t}\ge z_{M,s}\ge\Zb$. Thus, $A'_t$ can only fall if $C_t=S_t=0$, $A_t=1$ and $z_{M,t}$ passes from $<1$ to $=1$; then $z_{M,u}\ge1$ for every $u\ge t$ prevents it from returning to minimal AGI.

(M1) A step between regimes is possible under (R) if and only if no $(C,S,A')$ coordinate decreases. Supercompetent $\leftrightarrow$ supercooperative swaps $C$ and $S$; leaving ASI lowers $C$ or $S$; moving from supercompetent or supercooperative to minimal AGI or pre-AGI lowers $C$ or $S$; and going from minimal AGI to pre-AGI lowers $A'$. The other steps, including those that skip regimes, lower no coordinate.

(M2) If $S_s$ is a function of $\mathcal I_s$ with value 1, (R) gives $S_t=1$ for $t\ge s$; the case $S_t=0$ and those of $C$ and $A'$ are analogous. Under (M), a lower bound $z_{M,s}>\zeta$ implies $z_{M,t}\ge z_{M,s}>\zeta$ for $t\ge s$, and the argument is analogous for $\theta_{s,d}$ and for carrying upper bounds backward. By Proposition~A(2), in period $s$ an active AI-only firm is market-capped ($e>1$) if and only if $z_{M,s}>z_c(Q_s)$, where $z_c(Q_s)$ solves $L_{M,s}m^*(z)G(z)=Q_s$ and can be computed from $L_{M,s}$ and $\phi $; the above applies.

(M3) Consequence of Definition~\ref{ap:def:reg} and of (2): with $S_t=1$, the regime is ASI if $C_t=1$ and supercooperative if $C_t=0$; with $C_t=1$, ASI if $S_t=1$ and supercompetent if $S_t=0$.

(M4) All probabilities are computed conditional on the fixed path. If $S_t=0$, by (R) $S_s=0$ for all $s\le t$, so the bound $\alpha_s$ applies in each of those periods, and $\{\tilde S_t=1\}=\bigcup_{s\le t}\{\hat S_s=1\}$; the union bound gives $\sum_s\alpha_s$. If $S_t=1$, by (R) $S_s=1$ for $\tau\le s\le t$; the event $\{\tilde S_t=0\}$ is contained in $\{\hat S_s=0\}$ for each of these $s$, which gives the minimum, and, under conditional independence, the product. A false lock-in with a run of $k$ requires $\hat S_s=\dots=\hat S_{s+k-1}=1$ for some $s\le t-k+1$ with $S=0$ in those periods; under conditional independence, each of those events has probability at most $\alpha^k$. A union bound over the $t-k+1$ values of $s$ gives the result. With a random trajectory, the conditional bounds are integrated.

(M5) $\Gamma^L_t$ is a combination, with nonnegative fixed weights, of nondecreasing functions. By (1), $\ind\{R_{k,t}\succeq r\}$ is nondecreasing in $t$ for each $k$ and each $r$, and the same applies. For current weights, consider two markets with $C^1_t=1$ and $C^2_t=0$ for every $t$, and employment $H_{1,1}=H_{2,1}=1$ in period 1 and $H_{1,2}=0$, $H_{2,2}=2$ in period 2, as displaced workers move from market 1 to market 2. Then $\Gamma_1=1/2$ and $\Gamma_2=0$, although no predicate has changed.
\end{proof}

\begin{remark}[Scope of Proposition~M]\label{ap:rem:M}
(a) \emph{What (R) rules out.} A threshold crossing can be reversed if a capability deployed above the threshold is permanently withdrawn, or if the human baseline rises above AI after AI had exceeded it. Both cases violate (R). A temporary rollback of deployed capability (by regulation, export controls or costs) is compatible with (R) if it does not return the economy to an earlier regime; if it does, (1)--(5) no longer apply as stated. (R) does not restrict the trajectory before the crossing, which is where policies act. Nor does it always follow from increasing capabilities: by (0), coordination that reaches exactly one without dominance returns the economy to pre-AGI.
(b) \emph{What it does not solve.} The proposition carries earlier detections forward. It does not help identify the first period with $S=1$ when it is reached from the supercompetent regime, with humans already displaced, the case in which the market signal is weakest (Prop.~B$'$). Only persistence helps there, with the trade-off in (4) between delay and false lock-ins.
(c) \emph{The band of Proposition~A(2).} A market-capped firm never certifies $S=1$, because $z_c(Q)<1$: the cumulative bound in (2) approaches 1 as output grows, since $Q(1-z_c(Q))\to\phi e^\phi L_M$, but certifying $S=1$ requires Proposition~A(1), A(3), or D. A false positive in the band, if locked in, persists; that is why the $k$ -consecutive-positives rule in (4) is appropriate.
(d) \emph{Order of magnitude.} In the simulation study, with today's market data plus a relative benchmark and a $5\,\%$ error, $48\,\%$ of ASI economies are classified correctly and $51\,\%$ are classified as supercompetent, an error in $S$. If $S=1$ is known from an earlier period, for example because the economy has passed through the supercooperative regime, part (3) reclassifies those economies as ASI: $99\,\%$ would be classified correctly with the same data. This bound is conditional on knowing $S$ without error; the effect of false lock-ins depends on the rule in (4).
(e) \emph{Fixed weights and current weights.} Part (5) explains why a regular release should give both versions: fixed weights measure the advance of technology relative to humans and, under (R$_k$), can only rise; current weights measure where people work today and can fall as workers move to markets that have not yet been transformed.
\end{remark}
\par}

%======================================================================
\section{Simulation design}\label{ap:sim}
%======================================================================

\subsection{Solver}

The solver tackles IKL's surplus maximization problem in two stages. At the inner stage, it minimizes cost at a fixed output level $Q$ by solving a linear program over production recipes. Each recipe pairs a composition from a grid (masses of each human type and a number of AI copies) with a firm size. The size maximizes average product subject to the supply of human labor or, if a firm of that size would produce more than $Q$, is set to the size that fills the market. The decision variables are input masses by recipe. The constraints impose exact output and limit the employment of each human type to its supply. The upper bound required for a firm to fit in the market depends on $Q$, so the recipe set varies with $Q$ and the minimum-cost function $\mathcal C(Q)$ need not be convex. At the outer stage, the objective is to maximize $U(Q)-\mathcal C(Q)$, with quadratic $U$ because demand is linear. The solver searches a grid of 110 output levels and then performs bounded optimization around the best point. The composition grid is refined twice around the active recipes, and the search over $Q$ is repeated after each refinement. Wages and internal prices are the linear program's multipliers at the selected output. The procedure does not certify the global optimum over $Q$. Replication of IKL's example and the fine-grid scenario provide checks on numerical error. The solver accommodates $n$ tasks, $K$ human types, CES aggregators of any order $\rho<1$, and multiple markets. A deep market is evaluated in the infinite-scale limit using Lemma~P in Appendix~\ref{ap:dem}, except in scenario~\#5, where the market is solved at finite scale $N_D=1{,}000$. The solver reproduces the figures in IKL's example exactly, including the unit cost of 0.202112 in its minimal AGI regime.

When there are multiple optima, the solver uses three selection rules. It allocates identical firms between the niche and deep markets to minimize human employment in the niche, or maximize it in the robustness runs. It uses the midpoint of the internal-price interval in capped markets. For wages, it uses the minimum-rent and midpoint rule, with an equivariant selection when numerical tolerance alone causes the minimum-rent face to exclude the symmetric slice. The theorems hold independently of these choices. The simulated KPIs can depend on them, so the tables use both extreme allocations (Section~\ref{sec:robustez}).

\subsection{Scenarios}

Table~\ref{tab:escenarios} describes the 11 scenarios. Prices are expressed in units of the cost of one AI copy ($r=1$) throughout. Competencies range from 1 to 20, $z_M$ from 0.70 to 1.10, and the reservation wage $\wb/r$ from 0.2 to 1.2. Willingness to pay ranges from 0.15 to 0.6 except in scenario~\#1. We use SciPy's implementation of randomized Sobol sequences \citep{Owen1998} with a fixed seed and blocks of 2,048 points.

\begin{table}[!htbp]
\centering
\small
\caption{Simulation scenarios.}
\label{tab:escenarios}
\begin{tabularx}{\linewidth}{@{}c >{\raggedright\arraybackslash}p{3.2cm} >{\raggedright\arraybackslash}X >{\raggedright\arraybackslash}p{3.3cm} r@{}}
\toprule
No. & Scenario & Variation & Purpose & Equilibria \\
\midrule
1 & IKL example & IKL's population of 14 humans and demand; varying AI, reservation wage, and niche size from $N=1$ to $1{,}000$ & Baseline; ambiguity band in Proposition~A & 10,000 \\
2 & Symmetric populations & Mean skill (2--7), dispersion (0--0.9), coordination, and numbers of specialists and coordinators & Generality & 10,000 \\
3 & Uneven AI competence & $\theta_1/\theta_2$ between 1/4 and 4 & Relax AI symmetry & 10,000 \\
4 & Asymmetric populations & Specialists with different skills and population masses & Relax human symmetry & 10,000 \\
5 & Large finite market & Deep market with $N_D=1{,}000$ solved jointly & Test for a limiting artifact & 10,000 \\
6 & Functional form & $\phi \in[0.3;\,3]$, $\rho\in[-3;\,0.5]$, and the demand slope & Vary the example's parameters & 10,000 \\
7 & Test of Theorem~B & Pairs with the same mean and different dispersion; AI lies between the two population thresholds in half of the pairs & Test Theorem~B directly & 1,000 pairs \\
8 & Four human types & Three random specialist types and coordinators; uneven AI competence & Allow more human types & 3,000 \\
9 & Numerical precision & Scenario~\#2 points with a fine grid and two refinement steps & Quantify numerical error in KPIs & 500 \\
10 & Robustness & Scenario~\#7 pairs with both populations perturbed, $\delta$ from 0 to 0.1 & Test Proposition~R & $250\times5$ \\
11 & Market-specific tasks & Three tasks; one niche uses tasks 1 and 2, another uses 2 and 3, and the deep market uses all three; uneven AI competence ($\theta_d=\bar\theta f_d$, $f_d$ log-uniform on $[0.5;\,2]$); three specialist types and coordinators & Test Proposition~K and market-specific regimes & 1,536 \\
\bottomrule
\end{tabularx}
\end{table}

The design yields 67,286 equilibria (69,536 economies when both members of each pair are counted). In scenario~\#11, each niche market uses only its own tasks, and the solver computes each recipe's aggregate competence over the tasks used in its market. When all markets use all tasks, the solver agrees exactly with the one used in the other scenarios. We solve 24,703 additional instances for verification. These include the rescaled economies in Proposition~C(1) (520 economies at two values of $\lambda$), the neighborhoods in Proposition~R (40 pairs, six directions per population, and four perturbation sizes), the Theorem~B pairs under equivariant selection, and economies with indeterminate allocations under the opposite selection. Scenario~\#9 assesses numerical precision. Relative to scenario~\#2 at the same points, the median difference in the KPIs is 0 and the 99th percentile is at most 0.02.

\subsection{Indicators, noise, and classifiers}

We calculate the indicators in Table~\ref{tab:conjuntos} from the stored observable tuple for each equilibrium. We aggregate the indicators in the official statistics set by market, as in official releases. The information sets exclude indicators that leak the regime label, such as the analytical limit of the deep-market price, which equals zero if and only if $z_M>1$. They also exclude indicators that require a separate measurement, except in sets explicitly designed to include them. For example, elasticity enters only in ``(i) + elasticity'' and as its own family in the minimum-set search. Indicators that are constant by construction in some scenarios are also excluded.

For each continuous indicator $x$, we model measurement error of size $s$ with a standard normal perturbation $\varepsilon$. The noisy value is $x+s\varepsilon$ for logarithms and benchmarks, $x(1+s\varepsilon)$ for shares and other indicators in levels, and $(1+x)(1+s\varepsilon)-1$ for wage premia, so the perturbation applies to the underlying wage. Perturbations are independent across indicators and economies. We use a fixed seed for each error level across all family combinations, so an indicator shared by two combinations carries the same noise realization. Binary indicators are unperturbed. The information sets use $s=5\,\%$, the minimum-set search uses $s=2$ and $5\,\%$, and Table~\ref{tab:curva} varies error from 1\% to 10\%. Table~\ref{tab:paradoja} allows market indicators and benchmarks to have distinct error levels.

The classifiers are histogram-based gradient-boosted trees, with at most 300 iterations, a learning rate of 0.1, 31 leaves, 20 observations per leaf, and early stopping using a 10\% internal validation split. We generate out-of-sample predictions using four folds grouped by Sobol blocks, so neighboring economies never appear on opposite sides of the training--test split. Metrics are weighted so each economy contributes once.

For conformal prediction, we use the adaptive prediction sets of \citet{Romano2020}, calibrating on half the sample with $\alpha=0.1$ and one randomly selected version of each economy with an indeterminate allocation.

The minimum-set search groups indicators into the 15 families in Table~\ref{tab:familias} of Section~\ref{sec:datos}. A family contains the indicators that a single statistical program would produce, so a minimum set corresponds directly to a list of programs. We represent the coordination benchmark by noisy observations of $\log z_M$ and $\log(z_M/\Zb)$, the quantities obtained from the scaling experiment in the Coordination Benchmark Lemma.

For each combination of families, we fit the classifier using blocked cross-validation and calculate out-of-sample probabilities for the five regimes. For a given regime, the declaration threshold is the lowest threshold yielding precision of at least 95\% in the calibration half (even-numbered blocks). We evaluate it on the other half (odd-numbered blocks), and then reverse the roles. The distance from an economy to a different regime is the minimum of $\max_j|m_j|$ over subsets of margins $m_j$ whose sign reversal would change the regime. We evaluate the gray zone on a grid with spacing 0.005 and require a minimum weight of economies at every distance. The standard error of the full-set ceiling is estimated from 100 bootstrap replications at the Sobol-block level. We evaluate all combinations in increasing order of size, up to five families, for 4,943 combinations at each error level.

In scenario~\#11, we identify each niche's regime from its own market indicators and benchmarks: AI relative to the best human on the niche's tasks, $\log(L_{M,k}/\bar L_k)$, $\log z_M$, and $\log(z_M/\Zb)$. We use the same classifiers and declaration rule, with cross-validation grouped by economy so that both niches of an economy always belong to the same fold.

The Python scripts and simulated equilibria needed to reproduce the numerical results are available from the corresponding author upon request.

%======================================================================
\section{Complete Tables}\label{ap:tablas}
%======================================================================

\begin{table}[!htbp]
\centering
\small
\caption{Identification by frontier and regime for all information sets at 5\% measurement error. Columns are as in Table~\ref{tab:fronteras}. ``Allocation-invariant'' uses only indicators that do not depend on how firms are allocated across markets.}
\label{tab:completa}
\setlength{\tabcolsep}{3pt}
\footnotesize
\begin{tabular}{@{}l cc cc cc c c c@{}}
\toprule
& \multicolumn{2}{c}{Coordination} & \multicolumn{2}{c}{Average human} & \multicolumn{2}{c}{Best human} & Regime & \multicolumn{2}{c}{Conformal set} \\
\cmidrule(lr){2-3}\cmidrule(lr){4-5}\cmidrule(lr){6-7}\cmidrule(lr){9-10}
Set & overall & near & global & close & overall & near & Bal. acc. & Coverage & Size \\
\midrule
Official & 0.84 & 0.68 & 0.90 & 0.54 & 0.86 & 0.54 & 0.48 & 0.91 & 2.62 \\
(i) Allocation-invariant & 0.80 & 0.66 & 0.91 & 0.54 & 0.86 & 0.53 & 0.46 & 0.91 & 2.66 \\
(i) Current market data & 0.93 & 0.73 & 0.92 & 0.55 & 0.87 & 0.53 & 0.56 & 0.91 & 2.13 \\
(i) + elasticity & 0.95 & 0.74 & 0.92 & 0.55 & 0.88 & 0.53 & 0.60 & 0.90 & 2.10 \\
(ii) + count & 0.95 & 0.76 & 0.96 & 0.57 & 0.94 & 0.56 & 0.65 & 0.92 & 1.83 \\
(iii) + price & 0.95 & 0.76 & 0.96 & 0.58 & 0.97 & 0.60 & 0.71 & 0.92 & 1.68 \\
Absolute benchmark & 0.50 & 0.51 & 0.95 & 0.55 & 0.96 & 0.59 & 0.42 & 0.90 & 2.61 \\
Human measurement & 0.50 & 0.50 & 0.69 & 0.52 & 0.64 & 0.49 & 0.28 & 0.90 & 3.80 \\
B.\ absolute + human measurement & 0.50 & 0.51 & 1.00 & 0.84 & 1.00 & 0.86 & 0.52 & 0.90 & 2.03 \\
Relative benchmark & 0.50 & 0.50 & 1.00 & 0.89 & 1.00 & 0.89 & 0.53 & 0.90 & 2.03 \\
Official + human measurement & 0.84 & 0.68 & 0.95 & 0.57 & 0.89 & 0.54 & 0.51 & 0.91 & 2.46 \\
(i) + human measurement & 0.93 & 0.74 & 0.95 & 0.58 & 0.90 & 0.53 & 0.58 & 0.91 & 2.05 \\
(ii) + human measurement & 0.95 & 0.76 & 0.99 & 0.66 & 0.95 & 0.58 & 0.68 & 0.92 & 1.71 \\
(iii) + human measurement & 0.95 & 0.76 & 0.99 & 0.69 & 0.99 & 0.66 & 0.77 & 0.94 & 1.48 \\
Official + rel. benchmark & 0.87 & 0.70 & 1.00 & 0.89 & 1.00 & 0.88 & 0.64 & 0.93 & 1.57 \\
(i) + rel. benchmark & 0.95 & 0.76 & 1.00 & 0.88 & 1.00 & 0.88 & 0.76 & 0.94 & 1.40 \\
\bottomrule
\end{tabular}
\end{table}

\begin{table}[!htbp]
\centering
\small
\caption{AUC at the competence frontiers by log-distance band between AI and the threshold, at 5\% measurement error. Data are from Figure~\ref{fig:auc}. The counts by band are 1,853, 4,376, 12,588, 34,931, and 30,406 for the average-human frontier, and 1,563, 3,592, 10,364, 34,614, and 34,021 for the best-human frontier.}
\label{tab:bandas}
\setlength{\tabcolsep}{3.5pt}
\footnotesize
\begin{tabular}{@{}l ccccc ccccc@{}}
\toprule
& \multicolumn{5}{c}{Average-human frontier} & \multicolumn{5}{c}{Best-human frontier} \\
\cmidrule(lr){2-6}\cmidrule(lr){7-11}
Set & $<$3\% & 3--10 & 10--30 & 30--100 & $>$100 & $<$3\% & 3--10 & 10--30 & 30--100 & $>$100 \\
\midrule
Official & 0.50 & 0.56 & 0.67 & 0.91 & 1.00 & 0.53 & 0.54 & 0.60 & 0.81 & 0.98 \\
(i) Current market data & 0.51 & 0.57 & 0.69 & 0.93 & 1.00 & 0.49 & 0.54 & 0.60 & 0.82 & 0.99 \\
(ii) + count & 0.52 & 0.60 & 0.76 & 0.97 & 1.00 & 0.53 & 0.58 & 0.73 & 0.94 & 1.00 \\
(iii) + price & 0.51 & 0.61 & 0.78 & 0.97 & 1.00 & 0.57 & 0.61 & 0.81 & 0.98 & 1.00 \\
Relative benchmark & 0.66 & 0.95 & 1.00 & 1.00 & 1.00 & 0.70 & 0.96 & 1.00 & 1.00 & 1.00 \\
Official + rel. benchmark & 0.68 & 0.95 & 1.00 & 1.00 & 1.00 & 0.65 & 0.95 & 1.00 & 1.00 & 1.00 \\
(i) + rel. benchmark & 0.65 & 0.95 & 1.00 & 1.00 & 1.00 & 0.66 & 0.95 & 1.00 & 1.00 & 1.00 \\
(iii) + human measurement & 0.58 & 0.74 & 0.95 & 1.00 & 1.00 & 0.57 & 0.70 & 0.90 & 1.00 & 1.00 \\
\bottomrule
\end{tabular}
\end{table}

\begin{table}[!htbp]
\centering
\scriptsize
\caption{Minimum-size family combinations equivalent to the full-set ceiling, with gray zones in parentheses, by measurement error and availability of the coordination benchmark. If no combination qualifies, we report the ceiling and the best combination of up to five families. The ceiling is the gray zone attained with all 15 families.}
\label{tab:equivalentes}
\setlength{\tabcolsep}{3pt}
\begin{tabularx}{\linewidth}{@{}>{\raggedright\arraybackslash}p{2.0cm} >{\raggedright\arraybackslash}p{2.45cm} >{\raggedright\arraybackslash}X@{}}
\toprule
Error and Set & Regime & Equivalent combinations (gray zone) \\
\midrule
2\%, with coordination & Pre-AGI & agents, coordination, average human (0.000); absolute benchmark, coordination, average human (0.000); absolute benchmark, coordination, human measurement (0.000); coordination, average human, best human (0.000); coordination, average human, human measurement (0.000); coordination, best human, human measurement (0.000); coordination, average human, AI price (0.005); coordination, average human, workforce (0.005); and 2 more \\
 & Minimal AGI & coordination, average human, best human (0.005); absolute benchmark, coordination, human measurement (0.010) \\
 & Supercompetent & coordination, best human (0.000) \\
 & Supercooperative & coordination, best human (0.010) \\
 & ASI & coordination, best human, human measurement (0.005); agents, coordination, best human (0.010); absolute benchmark, coordination, human measurement (0.010); coordination, average human, best human (0.010); coordination, best human, elasticity (0.010); coordination, best human, AI price (0.010); coordination, best human, wages and employment (0.010) \\
\addlinespace
2\%, without coordination & Pre-AGI & agents, absolute benchmark, concentration, human measurement (0.000); agents, absolute benchmark, elasticity, human measurement (0.000); agents, absolute benchmark, human measurement, AI price (0.000); agents, average human concentration, human measurement (0.000); agents, average human elasticity, human measurement (0.000); agents, average human human measurement, wages and employment (0.000); agents, average human human measurement, AI price (0.000); agents, absolute benchmark, structure, human measurement (0.005); and 17 more \\
 & Minimal AGI & No combination of up to five families equals the ceiling (0.020); best: agents, absolute benchmark, elasticity, human measurement, price of AI (0.040) \\
 & Supercompetent & agents, best human, elasticity (0.000) \\
 & Supercooperative & agents, absolute benchmark, best human elasticity, price of AI (0.015) \\
 & ASI & Not identifiable with the fifteen families \\
\addlinespace
5\%, with coordination & Pre-AGI & agents, absolute benchmark, coordination, human measurement (0.000); agents, coordination, average human, best human (0.000); agents, coordination, average human, human measurement (0.000); coordination, average human, best human, workforce (0.000); absolute benchmark, coordination, human measurement, workforce (0.005); coordination, average human, human measurement, workforce (0.005); agents, coordination, best human, human measurement (0.010); absolute benchmark, coordination, AI cost, human measurement (0.010); and 4 more \\
 & Minimal AGI & No combination of up to five families equals the ceiling (0.030); best five: agents, coordination, average human, best human, concentration (0.045) \\
 & Supercompetent & coordination, best human (0.010) \\
 & Supercooperative & No combination of up to five families equals the ceiling (0.015); better: agents, absolute benchmark, coordination, best human, price of AI (0.030) \\
 & ASI & absolute benchmark, coordination, best human elasticity, price of AI (0.070; roof 0.060) \\
\addlinespace
5\%, without coordination & Pre-AGI & agents, absolute benchmark, structure, human measurement, AI price (0.005); agents, average human, best human, concentration, wages and employment (0.005); agents, average human structure, human measurement, AI price (0.005); agents, absolute benchmark, average human, best human, AI price (0.010); agents, absolute benchmark, average human human measurement, AI price (0.010); agents, absolute benchmark, best human human measurement, AI price (0.010); agents, absolute benchmark, concentration, structure, human measurement (0.010); agents, absolute benchmark, concentration, human measurement, wages and employment (0.010); and 23 more \\
 & Minimal AGI & No combination of up to five families equals the ceiling (0.070); better: agents, average human, best human, concentration, human measurement (0.155) \\
 & Supercompetent & agents, absolute benchmark, best human, AI price (0.025) \\
 & Supercooperative & No combination of up to five families equals the ceiling (0.060) \\
 & ASI & Not identifiable with the fifteen families \\
\bottomrule
\end{tabularx}
\end{table}


\begin{thebibliography}{99}

\bibitem[Acemoglu(2024)]{Acemoglu2024simple}
Acemoglu, D. (2024). The simple macroeconomics of AI. \emph{Economic Policy}, \emph{39}(120), 5--48. \url{https://doi.org/10.1093/epolic/eiae042}

\bibitem[Acemoglu and Restrepo(2018)]{AcemogluRestrepo2018}
Acemoglu, D., \& Restrepo, P. (2018). The race between man and machine: Implications of technology for growth, factor shares, and employment. \emph{American Economic Review}, \emph{108}(6), 1488--1542. \url{https://doi.org/10.1257/aer.20160696}

\bibitem[Angelopoulos and Bates(2023)]{AngelopoulosBates2023}
Angelopoulos, A.~N., \& Bates, S. (2023). Conformal prediction: A gentle introduction. \emph{Foundations and Trends in Machine Learning}, \emph{16}(4), 494--591. \url{https://doi.org/10.1561/2200000101}

\bibitem[ARC Prize Foundation(2026a)]{ARC2026}
ARC Prize Foundation. (2026a). \emph{ARC-AGI-3: A new challenge for frontier agentic intelligence} (arXiv:2603.24621). arXiv. \url{https://arxiv.org/abs/2603.24621}

\bibitem[ARC Prize Foundation(2026b)]{ARC2026human}
ARC Prize Foundation. (2026b). Measuring human performance on ARC-AGI-3. \emph{ARC Prize Blog}. \url{https://arcprize.org/blog/arc-agi-3-human-dataset}

\bibitem[ARC Prize Foundation(2026c)]{ARC2026results}
ARC Prize Foundation. (2026c). \emph{Results: Model performance across ARC-AGI benchmarks}. Retrieved December 7, 2026, from \url{https://arcprize.org/results}

\bibitem[Artificial Analysis(2026)]{AA2026index}
Artificial Analysis. (2026). \emph{Artificial Analysis Intelligence Index v5.0.1: Intelligence benchmarking methodology}. Retrieved December 7, 2026, from \url{https://artificialanalysis.ai/methodology/intelligence-benchmarking}

\bibitem[Bonney et~al.(2026)]{Bonney2026}
Bonney, K., Breaux, C., Dinlersoz, E., Foster, L., Haltiwanger, J., \& Pande, A. (2026). \emph{The microstructure of AI diffusion: Evidence from firms, business functions, and worker tasks} (CES Working Paper 26-25). U.S. Census Bureau. \url{https://www.census.gov/library/working-papers/2026/adrm/CES-WP-26-25.html}

\bibitem[Brynjolfsson et~al.(2026)]{Brynjolfsson2026canaries}
Brynjolfsson, E., Chandar, B., \& Chen, R. (2026). \emph{Canaries in the coal mine? Six facts about the recent employment effects of artificial intelligence} [Working paper, revised August 12, 2026]. Stanford Digital Economy Lab. \url{https://digitaleconomy.stanford.edu/publications/canaries-in-the-coal-mine/}

\bibitem[Brynjolfsson et~al.(2025)]{Brynjolfsson2025}
Brynjolfsson, E., Li, D., \& Raymond, L. (2025). Generative AI at work. \emph{The Quarterly Journal of Economics}, \emph{140}(2), 889--942. \url{https://doi.org/10.1093/qje/qjae044}

\bibitem[Brynjolfsson et~al.(2021)]{Brynjolfsson2021}
Brynjolfsson, E., Rock, D., \& Syverson, C. (2021). The productivity J-curve: How intangibles complement general purpose technologies. \emph{American Economic Journal: Macroeconomics}, \emph{13}(1), 333--372. \url{https://doi.org/10.1257/mac.20180386}

\bibitem[Burnell et~al.(2023)]{Burnell2023}
Burnell, R., Schellaert, W., Burden, J., Ullman, T.~D., Mart{\'i}nez-Plumed, F., Tenenbaum, J.~B., Rutar, D., Cheke, L.~G., Sohl-Dickstein, J., Mitchell, M., Kiela, D., Shanahan, M., Voorhees, E.~M., Cohn, A.~G., Leibo, J.~Z., \& Hern{\'a}ndez-Orallo, J. (2023). Rethink reporting of evaluation results in AI. \emph{Science}, \emph{380}(6641), 136--138. \url{https://doi.org/10.1126/science.adf6369}

\bibitem[Cemri et~al.(2025)]{Cemri2025}
Cemri, M., Pan, M.~Z., Yang, S., Agrawal, L.~A., Chopra, B., Tiwari, R., Keutzer, K., Parameswaran, A., Klein, D., Ramchandran, K., Zaharia, M., Gonzalez, J.~E., \& Stoica, I. (2025). \emph{Why do multi-agent LLM systems fail?} (arXiv:2503.13657). arXiv. \url{https://arxiv.org/abs/2503.13657}

\bibitem[Center for AI Safety(2026)]{CAIS2026rli}
Center for AI Safety. (2026, July 1). \emph{A significant increase in digital labor automation}. \url{https://safe.ai/blog/significant-increase-in-digital-labor-automation}

\bibitem[Center for AI Safety and Scale AI(2026)]{RLI2026board}
Center for AI Safety \& Scale AI. (2026). \emph{Remote Labor Index: Leaderboard}. Retrieved December 7, 2026, from \url{https://labs.scale.com/leaderboard/rli}

\bibitem[Center for AI Safety et~al.(2026)]{Phan2025hle}
Center for AI Safety, Scale AI, \& HLE Contributors Consortium. (2026). A benchmark of expert-level academic questions to assess AI capabilities. \emph{Nature}, \emph{649}(8099), 1139--1146. \url{https://doi.org/10.1038/s41586-025-09962-4}

\bibitem[CAISI(2026)]{CAISI2026}
Center for AI Standards and Innovation. (2026). \emph{CAISI evaluation of DeepSeek V4 Pro}. National Institute of Standards and Technology. \url{https://www.nist.gov/node/1911416}

\bibitem[Challenger, Gray \& Christmas(2026)]{Challenger2026}
Challenger, Gray \& Christmas. (2026). \emph{Job cut announcement reports} [Monthly reports, January--October 2026]. \url{https://www.challengergray.com/blog/}

\bibitem[Chen et~al.(2023)]{Chen2023capability}
Chen, J., Elliott, M., \& Koh, A. (2023). Capability accumulation and conglomeratization in the information age. \emph{Journal of Economic Theory}, \emph{210}, Article 105647. \url{https://doi.org/10.1016/j.jet.2023.105647}

\bibitem[Chollet et~al.(2025)]{Chollet2025arc2}
Chollet, F., Knoop, M., Kamradt, G., Landers, B., \& Pinkard, H. (2025). \emph{ARC-AGI-2: A new challenge for frontier AI reasoning systems} (arXiv:2505.11831). arXiv. \url{https://arxiv.org/abs/2505.11831}

\bibitem[Cline and Kaymak(2026)]{Cline2026}
Cline, A., \& Kaymak, B. (2026). \emph{Job finding and unemployment in the age of AI} (Economic Commentary 2026-26). Federal Reserve Bank of Cleveland. \url{https://doi.org/10.26509/frbc-ec-202626}

\bibitem[Coase(1937)]{Coase1937}
Coase, R.~H. (1937). The nature of the firm. \emph{Economica}, \emph{4}(16), 386--405. \url{https://doi.org/10.1111/j.1468-0335.1937.tb00002.x}

\bibitem[Deng et~al.(2025)]{Deng2025swepro}
Deng, X., Da, J., Pan, E., He, Y.~Y., Ide, C., Garg, K., Lauffer, N., Park, A., Pasari, N., Rane, C., Sampath, K., Krishnan, M., Kundurthy, S., Hendryx, S., Wang, Z., Bharadwaj, V., Holm, J., Aluri, R., Zhang, C.~B.~C., \ldots{} Kenstler, B. (2025). \emph{SWE-Bench Pro: Can AI agents solve long-horizon software engineering tasks?} (arXiv:2509.16941). arXiv. \url{https://arxiv.org/abs/2509.16941}

\bibitem[Eloundou et~al.(2024)]{Eloundou2024}
Eloundou, T., Manning, S., Mishkin, P., \& Rock, D. (2024). GPTs are GPTs: Labor market impact potential of LLMs. \emph{Science}, \emph{384}(6702), 1306--1308. \url{https://doi.org/10.1126/science.adj0998}

\bibitem[Emberson and Roodman(2026)]{Epoch2026price}
Emberson, L., \& Roodman, D. (2026, September 22). \emph{The plunging price of thought}. Epoch AI. \url{https://epoch.ai/publications/the-plunging-price-of-thought}

\bibitem[Epoch AI(2026)]{Epoch2026arc3}
Epoch AI. (2026, October 30). \emph{Benchmark review: ARC-AGI-3}. \url{https://epoch.ai/benchmarks/arc-agi-3/review}

\bibitem[Eurostat(2018)]{CodePractice2017}
Eurostat. (2018). \emph{European statistics code of practice: Revised edition 2017}. Publications Office of the European Union. \url{https://doi.org/10.2785/798269}

\bibitem[Eurostat(2025)]{Eurostat2025ai}
Eurostat. (2025, December 11). 20\,\% of EU enterprises use AI technologies. \emph{Eurostat News}. \url{https://ec.europa.eu/eurostat/web/products-eurostat-news/w/ddn-20251211-2}

\bibitem[Federal Reserve Bank of New York(2026)]{NYFed2026}
Federal Reserve Bank of New York. (2026). \emph{The labor market for recent college graduates} [2026 Q2 update]. \url{https://www.newyorkfed.org/research/college-labor-market}

\bibitem[Felten et~al.(2021)]{Felten2021}
Felten, E., Raj, M., \& Seamans, R. (2021). Occupational, industry, and geographic exposure to artificial intelligence: A novel dataset and its potential uses. \emph{Strategic Management Journal}, \emph{42}(12), 2195--2217. \url{https://doi.org/10.1002/smj.3286}

\bibitem[Fernald(2026)]{Fernald2026}
Fernald, J. (2026, November). \emph{How is AI showing up in the productivity statistics?} [Presentation slides]. Conversations on Central Banking, Federal Reserve Bank of Cleveland. \url{https://www.clevelandfed.org/-/media/project/clevelandfedtenant/clevelandfedsite/events/conversations-on-central-banking/2026/john-fernald-slides.pdf}

\bibitem[Friedman(2001)]{Friedman2001}
Friedman, J.~H. (2001). Greedy function approximation: A gradient boosting machine. \emph{The Annals of Statistics}, \emph{29}(5), 1189--1232. \url{https://doi.org/10.1214/aos/1013203451}

\bibitem[Garicano(2000)]{Garicano2000}
Garicano, L. (2000). Hierarchies and the organization of knowledge in production. \emph{Journal of Political Economy}, \emph{108}(5), 874--904. \url{https://doi.org/10.1086/317671}

\bibitem[Garicano and Rossi-Hansberg(2006)]{GaricanoRossiHansberg2006}
Garicano, L., \& Rossi-Hansberg, E. (2006). Organization and inequality in a knowledge economy. \emph{The Quarterly Journal of Economics}, \emph{121}(4), 1383--1435. \url{https://doi.org/10.1093/qje/121.4.1383}

\bibitem[Gor et~al.(2026)]{Gor2026wheel}
Gor, M., Sung, Y.~Y., Hou, Y., Fleisig, E., Ying, Z.~I., Zhou, T., \& Boyd-Graber, J.~L. (2026). AI, take the wheel: What drives delegation and trust in human--computer cooperative question answering? In \emph{Findings of the Association for Computational Linguistics: ACL 2026} (pp. 8664--8689). Association for Computational Linguistics. \url{https://doi.org/10.18653/v1/2026.findings-acl.422}

\bibitem[Guo et~al.(2025)]{Guo2025deepseek}
Guo, D., Yang, D., Zhang, H., Song, J., Wang, P., Zhu, Q., Xu, R., Zhang, R., Ma, S., Bi, X., Zhang, X., Yu, X., Wu, Y., Wu, Z.~F., Gou, Z., Shao, Z., Li, Z., Gao, Z., Liu, A., \ldots{} Zhang, Z. (2025). DeepSeek-R1 incentivizes reasoning in LLMs through reinforcement learning. \emph{Nature}, \emph{645}(8081), 633--638. \url{https://doi.org/10.1038/s41586-025-09422-z}

\bibitem[Hendrycks et~al.(2021)]{Hendrycks2021}
Hendrycks, D., Burns, C., Basart, S., Zou, A., Mazeika, M., Song, D., \& Steinhardt, J. (2021). Measuring massive multitask language understanding. In \emph{International Conference on Learning Representations}. \url{https://iclr.cc/virtual/2021/poster/2962}

\bibitem[Hern{\'a}ndez-Orallo(2017)]{HernandezOrallo2017}
Hern{\'a}ndez-Orallo, J. (2017). \emph{The measure of all minds: Evaluating natural and artificial intelligence}. Cambridge University Press. \url{https://doi.org/10.1017/9781316594179}

\bibitem[Hess(2026)]{Hess2026}
Hess, J. (2026, October 28). Así adoptan la IA las empresas españolas: ¿cómo ven el impacto actual y a futuro? [How Spanish firms adopt AI: How do they see its current and future impact?]. \emph{Blog del Banco de Espa{\~n}a}. \url{https://www.bde.es/wbe/es/noticias-eventos/blog/asi-adoptan-la-ia-las-empresas-espanolas-como-ven-el-impacto-actual-y-a-futuro.html}

\bibitem[Ho et~al.(2025)]{Ho2025rosetta}
Ho, A., Denain, J.-S., Atanasov, D., Albanie, S., \& Shah, R. (2025). \emph{A Rosetta Stone for AI benchmarks} (arXiv:2512.00193). arXiv. \url{https://arxiv.org/abs/2512.00193}

\bibitem[Hu et~al.(2026)]{Hu2026}
Hu, T., Jiang, Y., Li, H., Hern{\'a}ndez-Orallo, J., Xie, X., Collier, N., Stillwell, D., \& Sun, L. (2026). \emph{Multi-agent AI systems outperform human teams in creativity} (arXiv:2605.17885). arXiv. \url{https://arxiv.org/abs/2605.17885}

\bibitem[Ide and Talam{\`a}s(2025)]{IdeTalamas2025}
Ide, E., \& Talam{\`a}s, E. (2025). Artificial intelligence in the knowledge economy. \emph{Journal of Political Economy}, \emph{133}(12), 3762--3800. \url{https://doi.org/10.1086/737233}

\bibitem[Imas et~al.(2026)]{IKL}
Imas, A., Koh, A., \& Legg, S. (2026). \emph{Organizing intelligence} (arXiv:2611.05417). arXiv. \url{https://arxiv.org/abs/2611.05417}

\bibitem[INE(n.d.-a)]{INE2030}
Instituto Nacional de Estad{\'i}stica. (n.d.-a). \emph{Estrategia INE 2030} [INE 2030 strategy]. Retrieved December 5, 2026, from \url{https://ine.es/ine/Estrategia_INE_2030.pdf}

\bibitem[INE(n.d.-b)]{INE71042}
Instituto Nacional de Estad{\'i}stica. (n.d.-b). \emph{Gasto en TIC. Resultados por comunidades aut{\'o}nomas: Las TIC en las empresas con 10 o m{\'a}s empleados (primer trimestre de 2024) por sectores de actividad} [ICT expenditure. Results by autonomous community: ICT in enterprises with 10 or more employees (first quarter of 2024) by sector of activity] (Table 71042) [Data set]. Retrieved December 8, 2026, from \url{https://www.ine.es/jaxi/Tabla.htm?tpx=71042&L=0}

\bibitem[INE(n.d.-c)]{INE2025ipc}
Instituto Nacional de Estad{\'i}stica. (n.d.-c). \emph{{\'I}ndice de precios de consumo. Base 2025. Metodolog{\'i}a} [Consumer price index, base 2025: Methodology]. Retrieved December 5, 2026, from \url{https://ine.es/metodologia/t25/metodologia_IPC_base_2025.pdf}

\bibitem[INE(2025)]{INE2025eticce}
Instituto Nacional de Estad{\'i}stica. (2025). \emph{Encuesta sobre el uso de TIC y del comercio electr{\'o}nico en las empresas. A{\~n}o 2024 -- primer trimestre de 2025} [Survey on the use of ICT and e-commerce in enterprises, 2024 and first quarter of 2025] [Press release]. \url{https://www.ine.es/dyngs/Prensa/ETICCE20241T2025.htm}

\bibitem[INE(2026a)]{INE2026eticce}
Instituto Nacional de Estad{\'i}stica. (2026a, October 22). \emph{Encuesta sobre el uso de TIC y del comercio electr{\'o}nico en las empresas. A{\~n}o 2025 -- primer trimestre de 2026. Datos definitivos} [Survey on the use of ICT and e-commerce in enterprises, 2025 and first quarter of 2026: Final data] [Press release]. \url{https://ine.es/dyngs/Prensa/ETICCE20251T2026.pdf}

\bibitem[INE(2026b)]{INE2026eeeC}
Instituto Nacional de Estad{\'i}stica. (2026b). \emph{Estad{\'i}stica estructural de empresas: Sector construcci{\'o}n. A{\~n}o 2024} [Structural business statistics: Construction sector, 2024] [Press release]. \url{https://ine.es/dyngs/Prensa/EEESCONS2024.pdf}

\bibitem[INE(2026c)]{INE2026eeeI}
Instituto Nacional de Estad{\'i}stica. (2026c). \emph{Estad{\'i}stica estructural de empresas: Sector industrial. A{\~n}o 2024} [Structural business statistics: Industrial sector, 2024] [Press release]. \url{https://ine.es/dyngs/Prensa/EEESI2024.pdf}

\bibitem[INE(2026d)]{INE2026eeeS}
Instituto Nacional de Estad{\'i}stica. (2026d). \emph{Estad{\'i}stica estructural de empresas: Sector servicios. A{\~n}o 2024} [Structural business statistics: Services sector, 2024] [Press release]. \url{https://ine.es/dyngs/Prensa/EEESS2024.pdf}

\bibitem[Jimenez et~al.(2024)]{Jimenez2024swebench}
Jimenez, C.~E., Yang, J., Wettig, A., Yao, S., Pei, K., Press, O., \& Narasimhan, K. (2024). SWE-bench: Can language models resolve real-world GitHub issues? In \emph{International Conference on Learning Representations}. \url{https://iclr.cc/virtual/2024/oral/19757}

\bibitem[Keiper and Rampey(2024)]{NCES2024highlights}
Keiper, S., \& Rampey, B. (2024). \emph{Highlights of the 2023 U.S. PIAAC results}. National Center for Education Statistics. \url{https://ies.ed.gov/use-work/resource-library/report/first-look-ed-tab/highlights-2023-u-s-piaac-results}

\bibitem[Khatua et~al.(2026)]{Khatua2026cooperbench}
Khatua, A., Zhu, H., Tran, P., Prabhudesai, A., Sadrieh, F., Lieberwirth, J.~K., Yu, X., Fu, Y., Ryan, M.~J., Pei, J., \& Yang, D. (2026). \emph{CooperBench: Why coding agents cannot be your teammates yet} (arXiv:2601.13295). arXiv. \url{https://arxiv.org/abs/2601.13295}

\bibitem[Kim and Koning(2026)]{Kim2026native}
Kim, H., \& Koning, R. (2026). \emph{AI-native firms} [Working paper]. SSRN. \url{https://doi.org/10.2139/ssrn.6905079}

\bibitem[Kim, Heo, et~al.(2026)]{Kim2026overcooked}
Kim, J., Heo, D., Kim, K., Lee, J., \& Suh, B. (2026). Co-Overcooked: Cognitive constraints on partner modeling in human-AI team composition. \emph{Proceedings of the Annual Meeting of the Cognitive Science Society}, \emph{48}. \url{https://escholarship.org/uc/item/39n1g8g6}

\bibitem[Kim et~al.(2025)]{Kim2025scaling}
Kim, Y., Gu, K., Park, C., Park, C., Schmidgall, S., Heydari, A.~A., Yan, Y., Zhang, Z., Zhuang, Y., Liu, Y., Malhotra, M., Liang, P.~P., Park, H.~W., Yang, Y., Xu, X., Du, Y., Patel, S., Althoff, T., McDuff, D., \& Liu, X. (2025). \emph{Towards a science of scaling agent systems} (arXiv:2512.08296). arXiv. \url{https://arxiv.org/abs/2512.08296}

\bibitem[Kim, Gu, et~al.(2026)]{Kim2026nmi}
Kim, Y., Gu, K., Park, C., Park, C., Schmidgall, S., Heydari, A.~A., Yan, Y., Zhang, Z., Zhuang, Y., Liu, Y., Malhotra, M., Liang, P.~P., Park, H.~W., Yang, Y., Xu, X., Du, Y., Patel, S., Althoff, T., McDuff, D., \& Liu, X. (2026). Capable language models can outgrow the benefits of collaboration. \emph{Nature Machine Intelligence}, \emph{8}(7), 1157--1172. \url{https://doi.org/10.1038/s42256-026-01268-y}

\bibitem[Kolen and Brennan(2014)]{KolenBrennan2014}
Kolen, M.~J., \& Brennan, R.~L. (2014). \emph{Test equating, scaling, and linking: Methods and practices} (3rd ed.). Springer. \url{https://doi.org/10.1007/978-1-4939-0317-7}

\bibitem[Koopmans and Reiers{\o}l(1950)]{KoopmansReiersol1950}
Koopmans, T.~C., \& Reiers{\o}l, O. (1950). The identification of structural characteristics. \emph{The Annals of Mathematical Statistics}, \emph{21}(2), 165--181. \url{https://doi.org/10.1214/aoms/1177729837}

\bibitem[Korinek and Suh(2024)]{KorinekSuh2024}
Korinek, A., \& Suh, D. (2024). \emph{Scenarios for the transition to AGI} (NBER Working Paper 32255). National Bureau of Economic Research. \url{https://www.nber.org/papers/w32255}

\bibitem[Kravitz and Martin(1986)]{KravitzMartin1986}
Kravitz, D.~A., \& Martin, B. (1986). Ringelmann rediscovered: The original article. \emph{Journal of Personality and Social Psychology}, \emph{50}(5), 936--941. \url{https://doi.org/10.1037/0022-3514.50.5.936}

\bibitem[Lambert et~al.(2024)]{Lambert2024tulu}
Lambert, N., Morrison, J., Pyatkin, V., Huang, S., Ivison, H., Brahman, F., Miranda, L.~J.~V., Liu, A., Dziri, N., Lyu, S., Gu, Y., Malik, S., Graf, V., Hwang, J.~D., Yang, J., Le~Bras, R., Tafjord, O., Wilhelm, C., Soldaini, L., \ldots{} Hajishirzi, H. (2024). \emph{Tulu 3: Pushing frontiers in open language model post-training} (arXiv:2411.15124). arXiv. \url{https://arxiv.org/abs/2411.15124}

\bibitem[Legg and Hutter(2007)]{LeggHutter2007}
Legg, S., \& Hutter, M. (2007). Universal intelligence: A definition of machine intelligence. \emph{Minds and Machines}, \emph{17}(4), 391--444. \url{https://doi.org/10.1007/s11023-007-9079-x}

\bibitem[Lewbel(2019)]{Lewbel2019}
Lewbel, A. (2019). The identification zoo: Meanings of identification in econometrics. \emph{Journal of Economic Literature}, \emph{57}(4), 835--903. \url{https://doi.org/10.1257/jel.20181361}

\bibitem[{Ley 12/1989}(1989)]{Ley12_1989}
Ley 12/1989, de 9 de mayo, de la Funci{\'o}n Estad{\'i}stica P{\'u}blica [Law 12/1989 of 9 May on Public Statistics]. \emph{Bolet{\'i}n Oficial del Estado}, 112, May 11, 1989. \url{https://www.boe.es/eli/es/l/1989/05/09/12/con}

\bibitem[Liu et~al.(2024)]{Liu2024lost}
Liu, N.~F., Lin, K., Hewitt, J., Paranjape, A., Bevilacqua, M., Petroni, F., \& Liang, P. (2024). Lost in the middle: How language models use long contexts. \emph{Transactions of the Association for Computational Linguistics}, \emph{12}, 157--173. \url{https://doi.org/10.1162/tacl_a_00638}

\bibitem[Lucas(1978)]{Lucas1978}
Lucas, R.~E. (1978). On the size distribution of business firms. \emph{The Bell Journal of Economics}, \emph{9}(2), 508--523. \url{https://doi.org/10.2307/3003596}

\bibitem[Luo et~al.(2025)]{Luo2025centaur}
Luo, H., Ni, C., Wen, J., Huang, Z., Wang, Y., Liao, B., Chung, S., Jin, Y., Li, X., Xu, W., Wang, X., \& Salam, H. (2025). \emph{CentaurEval: Benchmarking human-in-the-loop value in agentic coding} (arXiv:2512.04111). arXiv. \url{https://arxiv.org/abs/2512.04111}

\bibitem[Manski(2003)]{Manski2003}
Manski, C.~F. (2003). \emph{Partial identification of probability distributions}. Springer. \url{https://doi.org/10.1007/b97478}

\bibitem[Mart{\'i}nez-Plumed et~al.(2019)]{MartinezPlumed2019}
Mart{\'i}nez-Plumed, F., Prud{\^e}ncio, R.~B.~C., Mart{\'i}nez-Us{\'o}, A., \& Hern{\'a}ndez-Orallo, J. (2019). Item response theory in AI: Analysing machine learning classifiers at the instance level. \emph{Artificial Intelligence}, \emph{271}, 18--42. \url{https://doi.org/10.1016/j.artint.2018.09.004}

\bibitem[Mazeika et~al.(2025)]{Mazeika2025rli}
Mazeika, M., Gatti, A., Menghini, C., Sehwag, U.~M., Singhal, S., Orlovskiy, Y., Basart, S., Sharma, M., Peskoff, D., Lau, E., Lim, J., Carroll, L., Blair, A., Sivakumar, V., Basu, S., Kenstler, B., Ma, Y., Michael, J., Li, X., \ldots{} Hendrycks, D. (2025). \emph{Remote Labor Index: Measuring AI automation of remote work} (arXiv:2510.26787). arXiv. \url{https://arxiv.org/abs/2510.26787}

\bibitem[METR(2026)]{METR2026q4}
METR. (2026, November 20). \emph{AI R\&D-relevant model capabilities are improving rapidly and are getting harder to measure}. \url{https://metr.org/blog/2026-11-20-q4-2026-capability-update/}

\bibitem[Ministerio de Educaci{\'o}n, Formaci{\'o}n Profesional y Deportes(2024)]{MEFPD2024piaac}
Ministerio de Educaci{\'o}n, Formaci{\'o}n Profesional y Deportes. (2024). \emph{PIAAC 2023. Programa para la Evaluaci{\'o}n Internacional de las Competencias de la Poblaci{\'o}n Adulta. Informe espa{\~n}ol} [PIAAC 2023: Programme for the International Assessment of Adult Competencies. Spanish report] [Infographic]. \url{https://educacionfpydeportes.gob.es/dam/jcr:72ab7a8b-abc2-471e-87a1-9368b861f294/infograf-nacion.pdf}

\bibitem[Morris et~al.(2024)]{Morris2024}
Morris, M.~R., Sohl-Dickstein, J., Fiedel, N., Warkentin, T., Dafoe, A., Faust, A., Farabet, C., \& Legg, S. (2024). Position: Levels of AGI for operationalizing progress on the path to AGI. In \emph{Proceedings of the 41st International Conference on Machine Learning} (Vol.~235). PMLR. \url{https://proceedings.mlr.press/v235/morris24b.html}

\bibitem[National Center for Education Statistics(2024)]{NCES2024piaac}
National Center for Education Statistics. (2024, December 10). \emph{U.S. adults score on par with international average in literacy skills, below international average in numeracy and problem-solving skills in Survey of Adult Skills} [Press release]. \url{https://ies.ed.gov/learn/press-release/u-s-adults-score-par-international-average-literacy-skills-below-international-average-numeracy-and}

\bibitem[Nunn(2026)]{Nunn2026}
Nunn, R. (2026, May 7). \emph{AI is probably not (yet) the reason for labor market weakening}. The Budget Lab at Yale. \url{https://budgetlab.yale.edu/research/ai-probably-not-yet-reason-labor-market-weakening}

\bibitem[OECD(2023a)]{OECD2023race}
OECD. (2023a). \emph{Is education losing the race with technology? AI's progress in maths and reading}. OECD Publishing. \url{https://doi.org/10.1787/73105f99-en}

\bibitem[OECD(2023b)]{OECD2023pisa}
OECD. (2023b). \emph{PISA 2022 results (Volume I): The state of learning and equity in education}. OECD Publishing. \url{https://doi.org/10.1787/53f23881-en}

\bibitem[OECD(2024)]{OECD2024piaac}
OECD. (2024). \emph{Do adults have the skills they need to thrive in a changing world? Survey of Adult Skills 2023}. OECD Publishing. \url{https://doi.org/10.1787/b263dc5d-en}

\bibitem[OECD(2025)]{OECD2025ai}
OECD. (2025). \emph{Introducing the OECD AI Capability Indicators}. OECD Publishing. \url{https://doi.org/10.1787/be745f04-en}

\bibitem[OpenAI(2026a)]{OpenAI2026swe}
OpenAI. (2026a, February 23). \emph{Why SWE-bench Verified no longer measures frontier coding capabilities}. \url{https://openai.com/index/why-we-no-longer-evaluate-swe-bench-verified/}

\bibitem[OpenAI(2026b)]{OpenAI2026gpt55}
OpenAI. (2026b, April 23). \emph{Introducing GPT-5.5}. \url{https://openai.com/index/introducing-gpt-5-5/}

\bibitem[Ord(2026)]{Ord2026}
Ord, T. (2026, September). Swarm scaling. \emph{LessWrong}. \url{https://www.lesswrong.com/posts/6cb7qd3RSkgnviCpf/swarm-scaling}

\bibitem[Ott et~al.(2022)]{Ott2022}
Ott, S., Barbosa-Silva, A., Blagec, K., Brauner, J., \& Samwald, M. (2022). Mapping global dynamics of benchmark creation and saturation in artificial intelligence. \emph{Nature Communications}, \emph{13}(1), Article 6793. \url{https://doi.org/10.1038/s41467-022-34591-0}

\bibitem[Owen(1998)]{Owen1998}
Owen, A.~B. (1998). Scrambling Sobol' and Niederreiter--Xing points. \emph{Journal of Complexity}, \emph{14}(4), 466--489. \url{https://doi.org/10.1006/jcom.1998.0487}

\bibitem[Pappu et~al.(2026)]{Pappu2026}
Pappu, A., El, B., Cao, H., Di Nolfo, C., Sun, Y., Cao, M., \& Zou, J. (2026). Multi-agent teams hold experts back. In \emph{Proceedings of the 43rd International Conference on Machine Learning} (Vol.~306, pp. 96478--96515). PMLR. \url{https://proceedings.mlr.press/v306/pappu26a.html}

\bibitem[Patwardhan et~al.(2025)]{GDPval2025}
Patwardhan, T., Dias, R., Proehl, E., Kim, G., Wang, M., Watkins, O., Posada Fishman, S., Aljubeh, M., Thacker, P., Fauconnet, L., Kim, N.~S., Chao, P., Miserendino, S., Chabot, G., Li, D., Sharman, M., Barr, A., Glaese, A., \& Tworek, J. (2025). \emph{GDPval: Evaluating AI model performance on real-world economically valuable tasks} (arXiv:2510.04374). arXiv. \url{https://arxiv.org/abs/2510.04374}

\bibitem[Poelitz et~al.(2026)]{Poelitz2026}
Poelitz, C., Doshi-Velez, F., \& Lindley, S. (2026). \emph{A benchmark to assess common ground in human-AI collaboration} (arXiv:2602.21337). arXiv. \url{https://arxiv.org/abs/2602.21337}

\bibitem[Raji et~al.(2021)]{Raji2021}
Raji, I.~D., Bender, E.~M., Paullada, A., Denton, E., \& Hanna, A. (2021). AI and the everything in the whole wide world benchmark. In \emph{Proceedings of the Neural Information Processing Systems Track on Datasets and Benchmarks} (Vol.~1). \url{https://arxiv.org/abs/2111.15366}

\bibitem[Ramp(2026)]{Ramp2026}
Ramp. (2026). \emph{Ramp AI Index} [October 2026 data]. Ramp Economics Lab. \url{https://ramp.com/data/ai-index}

\bibitem[{Real Decreto 729/2023}(2023)]{RD729_2023}
Real Decreto 729/2023, de 22 de agosto, por el que se aprueba el Estatuto de la Agencia Espa{\~n}ola de Supervisi{\'o}n de Inteligencia Artificial [Royal Decree 729/2023 of 22 August approving the Statute of the Spanish Agency for the Supervision of Artificial Intelligence]. \emph{Bolet{\'i}n Oficial del Estado}, 210, September 2, 2023. \url{https://www.boe.es/eli/es/rd/2023/08/22/729}

\bibitem[{Regulation (EU) 2019/2152}(2019)]{Reg2019_2152}
Regulation (EU) 2019/2152 of the European Parliament and of the Council of 27 November 2019 on European business statistics. \emph{Official Journal of the European Union}, L 327, December 17, 2019. \url{http://data.europa.eu/eli/reg/2019/2152/oj}

\bibitem[{Regulation (EU) 2024/1689}(2024)]{AIAct2024}
Regulation (EU) 2024/1689 of the European Parliament and of the Council of 13 June 2024 laying down harmonised rules on artificial intelligence. \emph{Official Journal of the European Union}, L 2024/1689, July 12, 2024. \url{http://data.europa.eu/eli/reg/2024/1689/oj}

\bibitem[Riedl and Weidmann(2026)]{Riedl2026}
Riedl, C., \& Weidmann, B. (2026). \emph{Quantifying human-AI synergy} (arXiv:2611.36154). arXiv. \url{https://arxiv.org/abs/2611.36154}

\bibitem[Rivi{\`e}re and Denain(2026)]{Epoch2026robots}
Rivi{\`e}re, Y., \& Denain, J.-S. (2026, February 10). \emph{Where autonomy works: Evaluating robot capabilities in 2026}. Epoch AI. \url{https://epoch.ai/publications/where-autonomy-works-evaluating-robot-capabilities-in-2026}

\bibitem[Robitzsch and L{\"u}dtke(2023)]{RobitzschLudtke2023}
Robitzsch, A., \& L{\"u}dtke, O. (2023). Comparing different trend estimation approaches in country means and standard deviations in international large-scale assessment studies. \emph{Large-scale Assessments in Education}, \emph{11}, Article 26. \url{https://doi.org/10.1186/s40536-023-00176-6}

\bibitem[Romano et~al.(2020)]{Romano2020}
Romano, Y., Sesia, M., \& Cand{\`e}s, E.~J. (2020). Classification with valid and adaptive coverage. \emph{Advances in Neural Information Processing Systems}, \emph{33}. \url{https://arxiv.org/abs/2006.02544}

\bibitem[Rothenberg(1971)]{Rothenberg1971}
Rothenberg, T.~J. (1971). Identification in parametric models. \emph{Econometrica}, \emph{39}(3), 577--591. \url{https://doi.org/10.2307/1913267}

\bibitem[Ruiz(2026)]{Neuron2026}
Ruiz, E.~G. (2026, September 17). When AI predicts better than people, who sets the rules? \emph{The Neuron}. \url{https://www.theneuron.ai/news/when-ai-predicts-better-than-people-who-sets-the-rules/}

\bibitem[Schleicher and Mitchell(2025)]{Schleicher2025}
Schleicher, A., \& Mitchell, S. (2025, June 3). From PISA to AI: How the OECD is measuring what AI can do. \emph{OECD.AI Policy Observatory}. \url{https://oecd.ai/en/wonk/from-pisa-to-ai-how-the-oecd-is-measuring-what-ai-can-do}

\bibitem[Shu et~al.(2026)]{Shu2026agentworld}
Shu, R., Zhang, Y., Cho, Y.~M., Yang, J.~M., Yuan, Y., Zheng, W., Guntuku, S.~C., Ungar, L., Yu, Z., \& Zhang, R. (2026). \emph{AgentWorld: Benchmarking long-horizon collaboration of multi-agent LLMs} (arXiv:2609.31590). arXiv. \url{https://arxiv.org/abs/2609.31590}

\bibitem[Stanford HAI(2026)]{HAI2026index}
Stanford HAI. (2026). \emph{Artificial Intelligence Index report 2026}. Stanford Institute for Human-Centered Artificial Intelligence. \url{https://hai.stanford.edu/ai-index/2026-ai-index-report}

\bibitem[Tamer(2010)]{Tamer2010}
Tamer, E. (2010). Partial identification in econometrics. \emph{Annual Review of Economics}, \emph{2}(1), 167--195. \url{https://doi.org/10.1146/annurev.economics.050708.143401}

\bibitem[TechCrunch(2026)]{TechCrunch2026riemann}
TechCrunch. (2026, November 20). AI claimed a solution to the 167-year-old Riemann hypothesis---and a human did, too. \emph{TechCrunch}. \url{https://techcrunch.com/2026/11/20/ai-claimed-a-solution-to-the-167-year-old-riemann-hypothesis-and-a-human-did-too/}

\bibitem[Tessera et~al.(2026)]{Tessera2026alem}
Tessera, K.~A., Szecsenyi, A., Barker, C., Rutherford, A., Paglieri, D., Scannell, A., Gouk, H., Crowley, E.~J., Rockt{\"a}schel, T., \& Storkey, A. (2026). \emph{Benchmarking open-ended multi-agent coordination in language agents} (arXiv:2606.08340). arXiv. \url{https://arxiv.org/abs/2606.08340}

\bibitem[U.S. Census Bureau(2026a)]{Census2026btos}
U.S. Census Bureau. (2026a, May). Large firms with at least 20 employees biggest AI users. \emph{America Counts: Stories}. \url{https://census.gov/library/stories/2026/05/ai-use-businesses.html}

\bibitem[U.S. Census Bureau(2026b)]{Census2026btosoct}
U.S. Census Bureau. (2026b). \emph{Business Trends and Outlook Survey: National estimates} [Data set, October 2026 waves]. \url{https://www.census.gov/hfp/btos/data}

\bibitem[Vaccaro et~al.(2024)]{Vaccaro2024}
Vaccaro, M., Almaatouq, A., \& Malone, T. (2024). When combinations of humans and AI are useful: A systematic review and meta-analysis. \emph{Nature Human Behaviour}, \emph{8}(12), 2293--2303. \url{https://doi.org/10.1038/s41562-024-02024-1}

\bibitem[Vaccaro et~al.(2026)]{Vaccaro2026auto}
Vaccaro, M., Almaatouq, A., \& Malone, T.~W. (2026). \emph{AutoAnalysis: An automated, self-updating meta-analysis of human-AI collaboration} (arXiv:2610.42001). arXiv. \url{https://arxiv.org/abs/2610.42001}

\bibitem[Vovk et~al.(2005)]{Vovk2005}
Vovk, V., Gammerman, A., \& Shafer, G. (2005). \emph{Algorithmic learning in a random world}. Springer. \url{https://doi.org/10.1007/b106715}

\bibitem[J.~Wang et~al.(2026)]{Wang2026teams}
Wang, J., Chen, H., Li, A., Chalamala, R., \& Liu, Z. (2026). \emph{Test-time compute scales better with parallel agent teams} (arXiv:2611.09798). arXiv. \url{https://arxiv.org/abs/2611.09798}

\bibitem[Y.~Wang et~al.(2024)]{Wang2024mmlupro}
Wang, Y., Ma, X., Zhang, G., Ni, Y., Chandra, A., Guo, S., Ren, W., Arulraj, A., He, X., Jiang, Z., Li, T., Ku, M., Wang, K., Zhuang, A., Fan, R., Yue, X., \& Chen, W. (2024). MMLU-Pro: A more robust and challenging multi-task language understanding benchmark. \emph{Advances in Neural Information Processing Systems}, \emph{37}. \url{https://arxiv.org/abs/2406.01574}

\bibitem[Z.~Z.~Wang et~al.(2026)]{Wang2026agents}
Wang, Z.~Z., Vijayvargiya, S., Chen, A., Zhang, H., Arangarajan, V.~A., Chen, J., Chen, V., Yang, D., Fried, D., \& Neubig, G. (2026). \emph{How well does agent development reflect real-world work?} (arXiv:2603.01203). arXiv. \url{https://arxiv.org/abs/2603.01203}

\bibitem[We Must Act Now(2026)]{WeMustActNow2026}
We Must Act Now. (2026, July). \emph{We Must Act Now: A statement on AI's transformation of the economy} [Collective public statement]. \url{https://wemustactnow.ai/}

\bibitem[Wilson(2026)]{Metaculus2026}
Wilson, B. (2026, December 1). FutureEval Summer 2026 results: Pros beat bots, gap remains small. \emph{LessWrong}. \url{https://www.lesswrong.com/posts/aE2tGcQ3gxgWRjkvf/futureeval-summer-2026-results-pros-beat-bots-gap-remains}

\bibitem[Wolff(2026)]{Jitterbit2026}
Wolff, A. (2026, March 10). \emph{The state of agentic AI \& automation: 1,500+ businesses tell all}. Jitterbit. \url{https://www.jitterbit.com/blog/the-state-of-agentic-ai-automation-1500-businesses-tell-all/}

\bibitem[Wu et~al.(2026)]{Wu2026collab}
Wu, S., Pappu, A., Zou, J., Kim, Y., Mao, Y., Zhou, H., Yu, J., Chen, J., \& Zou, J. (2026). \emph{Measuring AI agents as teammates with collaborative intelligence} (arXiv:2611.02633). arXiv. \url{https://arxiv.org/abs/2611.02633}

\bibitem[Xiong et~al.(2026)]{Xiong2026clawarena}
Xiong, K., Ji, H., Qiu, S., Zheng, Z., Xie, C., Ye, X., \& Yao, H. (2026). \emph{ClawArena-Team: Benchmarking subagent orchestration and dynamic workflows in language-model agents} (arXiv:2606.31174). arXiv. \url{https://arxiv.org/abs/2606.31174}

\bibitem[Zanichelli and Leech(2026)]{Zanichelli2026}
Zanichelli, N., \& Leech, G. (2026, November 24). \emph{Swarms do not yet raise the roof}. Paradigm 3. \url{https://www.paradigm3.org/research/swarms}

\bibitem[Zhu et~al.(2025)]{Zhu2025multiagentbench}
Zhu, K., Du, H., Hong, Z., Yang, X., Guo, S., Wang, Z., Wang, Z., Qian, C., Tang, X., Ji, H., \& You, J. (2025). MultiAgentBench: Evaluating the collaboration and competition of LLM agents. In \emph{Proceedings of the 63rd Annual Meeting of the Association for Computational Linguistics (Volume 1: Long Papers)} (pp. 8580--8622). Association for Computational Linguistics. \url{https://doi.org/10.18653/v1/2025.acl-long.421}

\end{thebibliography}
\end{document}